\documentclass[aps,prd,nofootinbib,preprintnumbers,superscriptaddress,showpacs,showkeys,floatfix,amsmath,amssymb,amsfonts,twocolumn]{revtex4-2}
\usepackage{graphicx}
\usepackage{bm}
\usepackage{array}
\usepackage{multirow}
\usepackage{amsmath} 
\usepackage{amssymb}
\usepackage{amsfonts}
\usepackage{float}
\usepackage{dsfont}  
\usepackage{slashed}  
\usepackage{booktabs}
\usepackage{multirow} 
\usepackage{makecell}
\usepackage[sort&compress]{natbib}
\usepackage{ulem}
\usepackage{tikz}
\usepackage{empheq}
\usepackage{color}
\usepackage{siunitx}
\usepackage{placeins}
\usepackage[svgnames,x11names,table]{xcolor}
\usepackage[colorlinks=true,linkcolor=MediumBlue,citecolor=MediumBlue,urlcolor=MediumBlue]{hyperref}

\usepackage{appendix}

\newcommand{\gev}{\,\mathrm{GeV}}

\newcommand{\tins}{t_{\text{ins}}}
\newcommand{\tcut}{t_{\text{cut}}}

\begin{document}

\title{Nucleon Helicity  Generalized Form Factors from Lattice QCD at Physical Pion Mass}

\author{Constantia Alexandrou} 
\affiliation{Department of Physics, University of Cyprus, P.O. Box 20537, 1678 Nicosia, Cyprus}\affiliation{Computation-based Science and Technology Research Center, The Cyprus Institute, 20 Kavafi Str., Nicosia 2121, Cyprus}

\author{Simone Bacchio}
\affiliation{Computation-based Science and Technology Research Center, The Cyprus Institute, 20 Kavafi Str., Nicosia 2121, Cyprus}

\author{Priyajit Jana}
\affiliation{Department of Physics, University of Cyprus, P.O. Box 20537, 1678 Nicosia, Cyprus}
\affiliation{Computation-based Science and Technology Research Center, The Cyprus Institute, 20 Kavafi Str., Nicosia 2121, Cyprus}

\author{Giannis Koutsou}
\affiliation{Computation-based Science and Technology Research Center, The Cyprus Institute, 20 Kavafi Str., Nicosia 2121, Cyprus}

\author{Yan Li}
\affiliation{Computation-based Science and Technology Research Center, The Cyprus Institute, 20 Kavafi Str., Nicosia 2121, Cyprus}

\author{Gregoris Spanoudes}
\affiliation{Department of Physics, University of Cyprus, P.O. Box 20537, 1678 Nicosia, Cyprus}

\begin{abstract}
  \par\vspace{0.3em} {\centering\includegraphics[width=0.25\linewidth]{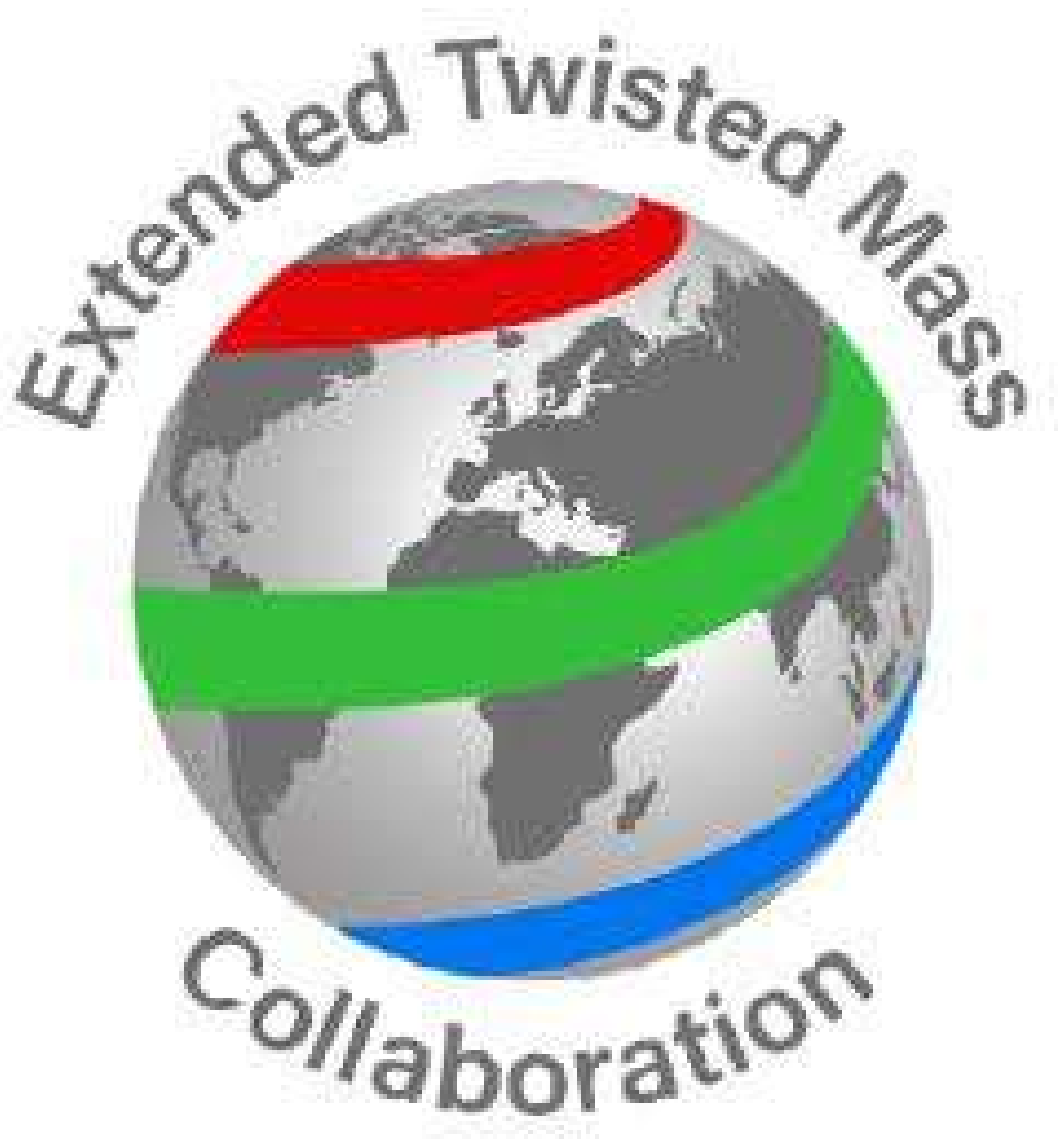}\par}
  We compute the nucleon helicity generalized form factors using lattice QCD, in the isovector and isoscalar channels as well as the individual flavor contributions, including strange and charm quarks. We analyse four gauge ensembles with $N_f=2+1+1$ twisted mass clover-improved fermions with quark masses tuned to approximately their physical values. The four ensembles have lattice spacings $a\sim 0.05 \,\text{fm}, 0.06 \,\text{fm}, 0.07 \,\text{fm}, 0.08 \,\text{fm}$ that allow us to obtain results at the continuum limit directly at the physical pion mass. The $Q^2$-dependence of the generalized form factors is fitted using both the dipole form and the model-independent $z$-expansion.  The matrix elements are renormalized non-perturbatively and converted to the $\overline{\rm MS}$ scheme at 2~GeV, and our final results include systematic uncertainties due to excited-state effects and the choice of the $Q^2$ fit range, with the uncertainty of the continuum extrapolation estimated through model averaging.  These results provide benchmarks for computations of the helicity distributions through non-local operators, as well as input for phenomenological analyses of the spin structure of the nucleon.
\end{abstract}

\maketitle

\section{Introduction}
\label{sec:intro}

Understanding how the spin of the nucleon arises from the spins and orbital
motion of its quark and gluon constituents remains one of the central open
problems in quantum chromodynamics (QCD). The helicity parton distribution
functions (PDFs), $\Delta q(x)$, describe the distribution of the longitudinal
momentum fraction $x$ carried by quarks whose helicity is aligned, minus anti-aligned,
with that of the nucleon. Their first moment,
\begin{equation}
  \Delta\Sigma = \int_0^1 \! dx \sum_q \left[\Delta q(x) + \Delta\bar q(x)\right],
\end{equation}
gives the total nucleon intrinsic spin. Within Ji's
gauge-invariant decomposition~\cite{Ji:1996ek}, the intrinsic spin $\Delta \Sigma$ contributes to the total angular momentum of the nucleon as 
\begin{equation}
  \frac{1}{2} = \frac{1}{2}\Delta\Sigma + \sum_q L_q + J_g ,
\end{equation}
where $L_q$ is the quark orbital angular momentum and $J_g$ the total gluon
angular momentum. Since the total quark angular momentum $J_q$ is accessible
through the gravitational or generalized unpolarized form factors (GFFs), combining it with $\Delta\Sigma$
provides information on $L_q$. The second moment of the helicity PDF,
$\int dx\, x\,\Delta q(x)$, is in turn related to the quark spin--orbit
correlation~\cite{Lorce:2014mxa, Rajan:2017cpx, Rodekamp:2023wpe}, which offers
further insight into the spin structure of the nucleon.

Despite significant theoretical and experimental efforts over the last decades,
the phenomenological determination of the polarized PDFs remains considerably
less precise than that of the unpolarized ones, owing to the smaller body of
available data and its limited kinematic coverage, in particular at small
Bjorken-$x$ \cite{Cruz-Martinez:2025ahf,Cocuzza:2025qvf,Borsa:2024mss,Bertone:2024taw}.

Lattice QCD provides a systematically improvable, non-perturbative approach
to compute non-perturbative quantities. However, because PDFs are defined through light-cone
correlations, they cannot be accessed directly in Euclidean space. For many years, lattice calculations were therefore restricted to computing low Mellin moments,
obtained from matrix elements of local operators. More recently, methods that
give access to the full $x$-dependence have been developed, notably the
large-momentum effective theory (LaMET) or quasi-distribution approach~\cite{Ji:2013dva, Ji:2020ect}, 
as well as  the pseudo-distribution or short distance factorization (SDF) approach \cite{Radyushkin:2017cyf}, 
see Refs.~\cite{Constantinou:2026wii,Cichy:2026xrh} for recent status. Still, these approaches are mostly used for isovector quantities and without accounting for a number of lattice systematics. Since they involve large momentum boosts, they are also prone to large statistical errors. Thus, computing low Mellin moments through local operators provides a valuable complementary approach.

Generalized parton distributions (GPDs)~\cite{Muller:1994ses, Ji:1996nm, Radyushkin:1996nd}
extend the information encoded in parton distribution functions (PDFs) and form factors,
providing access to the three-dimensional structure of the nucleon.
At leading twist, the quark sector is described by four chiral-even GPDs:
the unpolarized $H$ and $E$, and the helicity GPDs $\tilde H$ and $\tilde E$.
They depend on the average longitudinal momentum fraction $x$, the skewness
$\xi$, and the squared momentum transfer $t=-Q^2$ between the initial and final
nucleon states.
The helicity GPDs describe the distribution of quark helicity in the nucleon.
In the forward limit, $\xi\to0$ and $t\to0$, $\tilde H$ reduces to the helicity
PDF $\Delta q(x)$, while $\tilde E$ has no PDF counterpart.
Away from the forward limit, the Mellin moments of $\tilde H$ and $\tilde E$ in
$x$ yield the helicity generalized form factors (GFFs) of the nucleon, and
polynomiality constrains their $(n-1)$-th moment to be a polynomial in $\xi$
of degree at most $n-1$.
The lowest moments give the axial and induced pseudoscalar form factors,
$G_A(t)$ and $G_P(t)$, the former of which yields the intrinsic quark spin
contribution to the nucleon spin, $\frac{1}{2}\Delta\Sigma$, at $t=0$, while the second
moments give the GFFs $\tilde A_{20}(t)$ and $\tilde B_{20}(t)$, with
$\tilde A_{20}(0)=\langle x\rangle_{\Delta q}$ the helicity momentum fraction.
At $\xi=0$, the Fourier transform of $\tilde H$ with respect to the transverse
momentum transfer gives the distribution of quark helicity in the transverse
plane as a function of $x$~\cite{Burkardt:2000za}, providing a tomographic
picture of the spin structure of the nucleon.
Experimentally, the helicity GPDs are accessed through hard exclusive processes:
$\tilde H$ through spin asymmetries in deeply virtual Compton scattering on
longitudinally polarized targets, and $\tilde H$ and $\tilde E$ through deeply
virtual production of pseudoscalar mesons. These processes are being measured
at Jefferson Lab and will be studied with high precision at the Electron-Ion
Collider (EIC)~\cite{Dudek:2012vr,AbdulKhalek:2021gbh}.
These
experimental advances provide a strong motivation to compute them
from first principles in lattice QCD.

The  helicity GPDs  $\tilde{H}(x,\xi,q^2)$ and $\tilde{E}(x,\xi, q^2)$  are defined as the light-cone matrix elements of the  non-local axial vector  operator

\begin{widetext}
   \begin{equation}
        \int \frac{d\eta}{2\pi}e^{i\eta x}\langle N(p',s')|\bar{\psi}(-\frac{\eta}{2}n)\gamma^\mu\gamma_5\mathcal{U}_{[-\frac{\eta}{2}n, \frac{\eta}{2}n]} \psi(\frac{\eta}{2}n)|N(p,s)\rangle = \bar{u}_{N}(p',s')\left[\Tilde{H}{(x,\xi,q^2)}\gamma^\mu\gamma_5+\Tilde{E}(x,\xi,q^2)\frac{q^\mu\gamma_5}{2m_N}\right]u_{N}(p,s),
        \label{eq:gpd_decomp}
    \end{equation}
\end{widetext}
where $n$ is a light-cone vector, $\psi$ denotes a quark field and $\mathcal{U}_{[-\frac{\eta}{2}n, \frac{\eta}{2}n]}$ is the path ordered exponential of the gluon field ensuring gauge invariance of the operator. The helicity GPD $\Tilde{H}{(x,\xi,q^2)}$ contains the nucleon spin structure and reduces to the helicity PDF in the forward limit. As noted above, GPDs can be computed using, for example, non-local operators within LaMET~\cite{Ji:2013dva} or SDF~\cite{Radyushkin:2017cyf, Braun:2007wv,Orginos:2017kos,Ma:2014jla}, but  require matrix elements with large boosts and have a number of systematics that are still under study. 

In this work, we instead  use the operator product expansion to write the non-local operator  of Eq.~(\ref{eq:gpd_decomp}) in terms of local operators. The   Mellin moments in the forward limit and the GFFs are then determined from  the matrix elements of these local operators.
Specifically, we compute the second Mellin moments of the nucleon polarized PDF and GFFs from the nucleon matrix element of the local one-derivative axial vector operator.
Their computation is performed using four ensembles of twisted mass clover-improved fermions generated by the Extended Twisted Mass Collaboration (ETMC)~\cite{Frezzotti:2000nk,Frezzotti:2003ni}. These four ensembles are simulated with two mass-degenerate up and down quarks (light quarks), and the strange and charm quarks with masses tuned to approximately their physical values and at four different lattice spacings, enabling us to take, for the first time for these moments, the continuum limit without the need for a chiral extrapolation.

The rest of the paper is organized as follows: In Sec.~\ref{sec:matrix_elements}, we introduce the nucleon matrix elements of the axial-vector one-derivative operator. In Sec.~\ref{sec:methodology}, we discuss our lattice setup, the nucleon two- and three-point correlation functions and their statistics. In Sec.~\ref{sec:excited}, we discuss the excited state analysis to extract the ground state matrix elements. In addition, we present the Akaike information criterion (AIC) for taking averages over different fitting  models  used in subsequent sections. In Sec.~\ref{sec:renormalization}, we describe the non-perturbative procedure to compute the renormalization functions. In Sec.~\ref{sec:results}, we compare various procedures to determine the GFFs   and explain how we take int  systematic uncertainties. In Sec.~\ref{sec:final_results} and Sec.~\ref{sec:conclusion}, we present our final results and conclusions, respectively. The second moments of the nucleon helicity PDFs, together with a discussion of their impact, are presented in the companion letter~\cite{PRL-paper}.

\section{Nucleon matrix elements}\label{sec:matrix_elements}

We consider the nucleon matrix elements of the axial vector one-derivative operator defined as
\begin{equation}
    \mathcal{O}_{A}^{\mu \nu} = \bar{\psi}\gamma_5\gamma^{\{\mu}\overleftrightarrow{D}^{\nu\}}\psi,
    \label{eq:operator}
\end{equation}
where we suppress the flavour indices. $\overleftrightarrow{D}$ is the covariant derivative, and the curly bracket denotes  symmetrization over the indices with trace subtraction defined as
\begin{equation}
\gamma^{\{\mu} \overleftrightarrow{D}^{\nu\}} \equiv \frac{1}{2}\left(\gamma^{\mu}\overleftrightarrow{D}^{\nu} + \gamma^{\nu}\overleftrightarrow{D}^{\mu}\right) - \frac{1}{4}\delta_{\mu\nu}\gamma^\rho\overleftrightarrow{D}^\rho.
\end{equation}
The symmetric covariant derivative is given by
\begin{equation}
\overleftrightarrow{D}_\mu = \frac{1}{2}\left(\overrightarrow{D}_\mu - \overleftarrow{D}_\mu\right), \quad D_\mu = \frac{1}{2}\left(\nabla_\mu + \nabla_\mu^*\right),
\end{equation}
where $\nabla_\mu$, and $\nabla_\mu^*$ are the forward and backward derivatives, respectively.

The nucleon matrix element written in terms of the GFFs  in Minkowski space is~\cite{Hagler:2009ni} 
    \begin{align}
        \langle N(p',s')|\mathcal{O}_{A}^{\mu\nu}|N(p&,s)\rangle = \bar{u}_{N}(p',s')\bigg[\Tilde{A}_{20}(q^2)\gamma^{\{\mu}P^{\nu\}}\gamma_5\nonumber\\&+\Tilde{B}_{20}(q^2)\frac{q^{\{\mu}P^{\nu\}}}{2m_N}\gamma_5\bigg]u_{N}(p,s),
        \label{eq:matrix_elements_decomp}
    \end{align}
where $u_N(p,s)$ and $\bar{u}_N(p',s')$ are  nucleon spinors, $s,p$ ($s',p'$)  the initial (final) spin and momentum of the nucleon, $q^2\equiv q_\mu q^\mu$ is the momentum transfer squared with $q_\mu=p'_\mu-p_\mu$, $P=(p+p')/2$, and $m_N$ is the nucleon mass. 
$\tilde{A}_{20}(q^2)$ and $\tilde{B}_{20}(q^2)$ are the Lorentz invariant helicity GFFs.

The generalized form factors are related to the moments of the helicity GPDs $\tilde{H}(x,\xi,q^2)$ and $\tilde{E}(x,\xi,q^2)$ via~\cite{Hagler:2009ni} 

\begin{eqnarray}
    \int_{-1}^{1} dx\, x\tilde{H}(x,\xi,q^2) &= \tilde{A}_{20}(q^2)\\
    \int_{-1}^{1} dx\, x\tilde{E}(x,\xi,q^2) &= \tilde{B}_{20}(q^2),
\end{eqnarray}
where $\xi$ is the skewness parameter, and $x$ is the fraction of the momentum of the nucleon carried by quarks. In the forward limit, $\tilde{H}(x,0,0)=\Delta q(x) $, the helicity PDF. The second moment of the helicity PDF   is then given by
\begin{equation}
        \int_{-1}^1 dx\,x \Delta q(x)=\langle x \rangle_{\Delta q}.
\end{equation}
In the forward limit, the kinematic factor in front of $\tilde{B}_{20}(q^2)$  vanishes in Eq.~(\ref{eq:matrix_elements_decomp}), allowing us to obtain the second moment of the helicity PDF from the matrix element directly, as

    \begin{equation}
        \langle N(p,s)|\mathcal{O}_{A}^{\mu\nu}|N(p,s)\rangle = \Tilde{A}_{20}(0)\bar{u}_{N}(p,s)\gamma^{\{\mu}P^{\nu\}}\gamma^5u_{N}(p,s),
    \end{equation}
with $\tilde{A}_{20}(0)=\langle x \rangle_{\Delta q}$.

\begin{table*}
\caption{Parameters of the four ensembles analyzed in this work. From left to right, the columns give the ensemble name, the lattice volume, $\beta=6/g^2$ with $g$ the bare coupling constant, the lattice spacing $a$, the pion mass $m_\pi$, $m_\pi L$, the nucleon mass $m_N$, and the ratio $m_N/m_\pi$. All values are taken from Ref.~\cite{ExtendedTwistedMass:2026nbv}.}
\begin{tabular}{cccccccc}
\hline\hline
Ensemble name &
  $\left(\frac{L}{a}\right)^3\times \left(\frac{T}{a}\right)$ &
  $\beta$ &
  \begin{tabular}[c]{@{}c@{}}$a$ $[\text{fm}]$\end{tabular} &
  \begin{tabular}[c]{@{}c@{}}$m_\pi$ $[\text{MeV}]$\end{tabular} &
  $m_\pi L$ & $m_N$ $[\text{MeV}]$ & $m_N/m_\pi$\\ \hline
cB211.072.64 (B64) & $64^3 \times 128$  & 1.778 & 0.07968(13) & 140.2(2) & 3.62 & 943.3(3.6) & 6.73(3) \\
cC211.060.80 (C80)  & $80^3 \times 160$  & 1.836 & 0.06801(13) & 136.7(2) & 3.78 & 945.3(3.5) & 6.92(3) \\
cD211.054.96 (D96)  & $96^3 \times 192$  & 1.900 & 0.05690(13) & 140.8(2) & 3.90 & 945.7(3.8) & 6.72(3) \\
cE211.044.112 (E112) & $112^3 \times 224$ & 1.960 & 0.048809(75) & 136.5(2) & 3.79 & 944.4(4.3) & 6.92(3) \\ \hline\hline
\end{tabular}
\label{tab:Ensembles}
\end{table*}

\section{Lattice setup}\label{sec:methodology}
\subsection{Gauge Ensembles}
We analyse gauge ensembles generated by the Extended Twisted Mass Collaboration (ETMC) using the twisted-mass fermion action~\cite{Frezzotti:2000nk,Frezzotti:2003ni} with an added clover term~\cite{Sheikholeslami:1985ij}. The twisted mass fermion setup provides automatic $\mathcal{O}(a)$ improvement for physical observables~\cite{Frezzotti:2003ni}, and the clover term is included to reduce $\mathcal{O}(a^2)$ isospin-breaking effects. 

The bare light-quark mass $\mu_l$ is tuned to give approximately the physical pion mass. In the simulations, the bare strange and charm quark masses, $\mu_s$ and $\mu_c$, are tuned using the kaon and $D_s$-meson masses, and a charm-to-strange mass ratio, following the tuning procedure in Refs.~\cite{Alexandrou:2018egz,Finkenrath:2022eon}. The simulation parameters and lattice spacings are given in Table~\ref{tab:Ensembles}, taking values from Ref.~\cite{ExtendedTwistedMass:2026nbv}.

\subsection{Correlation Functions}
To extract the matrix elements within the lattice QCD framework, we use nucleon two- and three-point correlation functions. The nucleon two-point function reads
\begin{equation}
\begin{split}
    C(\Gamma_0,\vec{p};t_s,t_0)=\sum_{\vec{x_s}}e^{-i(\vec{x_s}-\vec{x_0})\cdot\vec{p}}\times\\\operatorname{Tr}\left[\Gamma_0\langle\chi_N(\vec{x_s}, t_s)\bar{\chi}_N(\vec{x_0},t_0)\rangle\right], 
\end{split}
\label{eq:two-point}
\end{equation}
where $(\vec{x_0}, t_0)$,  \textit{the source position} are the coordinates  where the nucleon is created and $(\vec{x_s}, t_s)$, \textit{the sink} where it is annihilated. $\chi_N(\vec{x},t)$ is the standard nucleon interpolating operator defined as 
\begin{equation}
\chi_N(\vec{x},t)=\epsilon^{abc}u^a(x)\left(u^{bT}(x)\, C\gamma_5\, d^c(x)\right),
\end{equation}
where $C=\gamma_0\gamma_2$ is the charge conjugation matrix. The nucleon three-point correlation function is given by
\begin{equation}
    \begin{split}
        C^{\mu \nu}(\Gamma_\alpha;\vec{q},\vec{p}';t_s, t_{\text{ins}})=\sum_{\vec{x_s},\vec{x}_{\text{ins}}}e^{i(\vec{x}_{\text{ins}}-\vec{x_0})\cdot \vec{q}}e^{-i(\vec{x}_s-\vec{x}_0)\cdot\vec{p}'} \times \\
        \operatorname{Tr}\left[\Gamma_\alpha\langle\chi_N(\vec{x_s}, t_s-t_0)\mathcal{O}^{\mu\nu}(\vec{x}_{\text{ins}}, t_{\text{ins}}-t_0)\bar{\chi}_N(\vec{x_0},t_0)\rangle\right],
    \end{split}
    \label{eq:three_point}
\end{equation}
where the operator $\mathcal{O}^{\mu\nu}$ couples to the quarks at the lattice site $x_{\text{ins}}\equiv(\vec{x}_{\text{ins}},t_{\text{ins}})$. The matrix $\Gamma_\alpha$ acts as a projector in  Dirac space, where $\Gamma_0=\frac{1}{2}(1+\gamma_0)$ is the unpolarized, positive-parity projector and $\Gamma_k = i\gamma_5\gamma_k\Gamma_0$ is the polarized projector. Without loss of generality, we take  $x_0=(\vec{0},0)$ in what follows.

The two-point functions are computed using quark propagators from a given source position.  Multiple randomly chosen source positions are used per gauge configuration to increase statistics. These forward up and down quark propagators are then used for the construction of the two-point functions and as input for the three-point functions. 
The operator insertion in the three-point function of Eq.~(\ref{eq:three_point}) yields two types of diagrams: connected contributions, where the operator couples to valence quarks, and disconnected contributions, where it couples to sea quarks. We compute both the connected and disconnected three-point functions.  The disconnected contribution for the nonsinglet flavor combinations $(u-d, u+d-2s, u+d+s-3c)$ is zero in the continuum limit, but it is non-zero for the singlet case $u+d+s+c$.

\subsubsection{Connected contributions}
\label{sec:conn3pt}

We compute the connected three-point functions using the \textit{fixed-sink} method. The sink momentum is set to $\vec{p}\,'=0$, so the initial nucleon carries momentum $\vec{p}=-\vec{q}$. A sequential propagator is obtained by inverting through the sink. A separate sequential inversion is required for each source-sink separation $t_s$ and each projector $\Gamma_\alpha$. 
\begin{table}[!ht]
    \centering
    \caption{Statistics for the computation of the nucleon three-point and two-point (2pt) correlation functions on the four ensembles analysed. For each ensemble, we give the number of gauge configurations $N_{\text{cfg}}$ and list the source-sink time separations $t_s$ in lattice and physical units together with the number of source positions per configuration $n_{\text{src}}$. For the E112 gauge ensemble, the connected three-point functions with $t_s/a<29$ are computed on a subset of 225 configurations, while for $t_s/a=29$ we use 501 configurations.}
    \label{tab:statistics}
    \begin{tabular}{ccc @{\hspace{3em}} ccc}
        \toprule\toprule
        \multicolumn{3}{c}{\textbf{cB211.072.64}} & \multicolumn{3}{c}{\textbf{cC211.060.80}} \\
        \multicolumn{3}{c}{$N_{\text{cfg}}=725$} & \multicolumn{3}{c}{$N_{\text{cfg}}=400$} \\
        \cmidrule(r{3em}){1-3} \cmidrule{4-6}
        $t_s/a$ & $t_s\,\mathrm{[fm]}$ & $n_{\text{src}}$ & $t_s/a$ & $t_s\,\mathrm{[fm]}$ & $n_{\text{src}}$ \\
        \midrule
        8  & 0.64 & 1   & 8  & 0.54 & 2   \\
        10 & 0.80 & 2   & 10 & 0.68 & 4   \\
        12 & 0.96 & 5   & 12 & 0.82 & 10  \\
        14 & 1.12 & 10  & 14 & 0.95 & 22  \\
        16 & 1.27 & 32  & 16 & 1.09 & 48  \\
        18 & 1.43 & 112 & 18 & 1.22 & 45  \\
        20 & 1.59 & 128 & 20 & 1.36 & 116 \\
           &      &     & 22 & 1.50 & 246 \\
        \midrule
        \multicolumn{2}{l}{Nucleon 2pt} & 349 & \multicolumn{2}{l}{Nucleon 2pt} & 650 \\
        \addlinespace[1.5em]
        \multicolumn{3}{c}{\textbf{cD211.054.96}} & \multicolumn{3}{c}{\textbf{cE211.044.112}} \\
        \multicolumn{3}{c}{$N_{\text{cfg}}=493$} & \multicolumn{3}{c}{$N_{\text{cfg}}=501$} \\
        \cmidrule(r{3em}){1-3} \cmidrule{4-6}
        $t_s/a$ & $t_s\,\mathrm{[fm]}$ & $n_{\text{src}}$ & $t_s/a$ & $t_s\,\mathrm{[fm]}$ & $n_{\text{src}}$ \\
        \midrule
        8  & 0.46 & 1  & 8  & 0.39 & 1   \\
        10 & 0.57 & 2  & 11 & 0.54 & 2   \\
        12 & 0.68 & 4  & 14 & 0.68 & 4   \\
        14 & 0.80 & 8  & 17 & 0.83 & 8   \\
        16 & 0.91 & 16 & 20 & 0.98 & 16  \\
        18 & 1.02 & 32 & 23 & 1.12 & 32  \\
        20 & 1.14 & 64 & 26 & 1.27 & 64  \\
        22 & 1.25 & 16 & 29 & 1.42 & 128 \\
        24 & 1.37 & 32 &    &      &     \\
        26 & 1.48 & 64 &    &      &     \\
        \midrule
        \multicolumn{2}{l}{Nucleon 2pt} & 368 & \multicolumn{2}{l}{Nucleon 2pt} & 311 \\
        \bottomrule\bottomrule
    \end{tabular}
\end{table}

To extract the nucleon matrix elements, we need to eliminate contributions from excited states as discussed in Sec.~\ref{sec:excited}. For such an analysis, we compute the connected three-point functions for multiple source-sink time separations, ranging from $t_s\approx0.4$ to $1.6$~fm. Since the signal-to-noise ratio decays exponentially with $t_s$, we use multiple randomly chosen source positions per configuration and increase their number as we increase  $t_s$ to keep the errors approximately constant. The resulting statistics are listed in Table~\ref{tab:statistics}, together with those of the nucleon two-point functions.

\subsubsection{Disconnected contributions}
\label{sec:disc3pt}

The disconnected three-point functions are obtained by correlating the quark loop with the nucleon two-point function. For a quark flavor $f$, the quark loop of the helicity operator is
\begin{equation}
    L_f(\tins,\vec{q}) = \sum_{\vec{x}_{\text{ins}}}\operatorname{Tr}\left[D^{-1}_f(x_{\text{ins}};x_{\text{ins}})\,\gamma_5\gamma_{\{\mu}\overleftrightarrow{D}_{\nu\}}\right]e^{-i\vec{q}\cdot \vec{x}_{\text{ins}}},
    \label{eq:loop}
\end{equation}
where $D^{-1}_f$ is the quark propagator of flavor $f$.

The nucleon two-point functions are available for every sink momentum $\vec{p}\,'$ and every sink time. Combining them with the loops gives the disconnected three-point functions for several sink momenta and for all combinations of $\tins$ and $t_s$, without any additional inversions. However, the range that can be used in practice is determined by the statistical noise, which increases with both $t_s$ and $|\vec{p}\,'|$.

Computing $L_f$ exactly would require an inversion of every lattice site, which is not feasible. We therefore estimate the loop stochastically. We use $N_r$ noise vectors $\xi_r$ that satisfy
\begin{equation}
    \frac{1}{N_r}\sum_{r=1}^{N_r}\xi_r = \mathcal{O}\left(\frac{1}{\sqrt{N_r}}\right), \qquad
    \frac{1}{N_r}\sum_{r=1}^{N_r}\xi_r\xi_r^\dagger = \mathbb{I}+\mathcal{O}\left(\frac{1}{\sqrt{N_r}}\right).
\end{equation}
With the solution vectors $\phi_r = D^{-1}\xi_r$, the all-to-all propagator is then estimated as
\begin{equation}
    D^{-1} = \frac{1}{N_r}\sum_{r=1}^{N_r}\phi_r\xi^\dagger_r +\mathcal{O}\left(\frac{1}{\sqrt{N_r}}\right).
\end{equation}

For the light quarks, we use the generalized one-end trick~\cite{McNeile:2006bz,Abdel-Rehim:2016pjw}, which exploits the following property of the twisted mass Dirac matrices $D_u$ and $D_d$, with twisted mass $+\mu_l$ and $-\mu_l$, respectively:
\begin{equation}
    D_u^{-1}+D_d^{-1} =2 \gamma_5D_W\left(D_u^\dagger D_u\right)^{-1}\gamma_5,
\end{equation}
where $D_W$ is the Wilson--Dirac operator including the clover term. Taking $\phi_r = D_u^{-1}\xi_r$, so that $\left(D_u^\dagger D_u\right)^{-1}\approx\frac{1}{N_r}\sum_r\phi_r\phi_r^\dagger$, the isoscalar light-quark loop with insertion $X$ becomes
\begin{equation}
\operatorname{Tr}\left[\left(D_u^{-1}+D_d^{-1}\right)X\right] = \frac{2}{N_r}\sum_{r=1}^{N_r}\phi_r^\dagger\,\gamma_5 X\gamma_5\,D_W\,\phi_r +\mathcal{O}\left(\frac{1}{\sqrt{N_r}}\right),
\end{equation}
where $X$ is the one-derivative helicity operator. For strange and charm quarks, we use Osterwalder--Seiler quarks~\cite{Osterwalder:1977pc}.  Their masses are tuned using $\Omega$ for the strange and $\Lambda_c$ for the charm. Their values are given in Table~\ref{tab:loop_statistics}
 The corresponding loop has the same structure as the light-quark isoscalar loop. It can therefore be evaluated with the generalized one-end trick in the same way~\cite{Alexandrou:2017hac}.

To reduce stochastic noise, we combine hierarchical probing~\cite{Stathopoulos:2013aci} with a full spin-color dilution. For the light quarks, we additionally either deflate the low-lying modes of the Dirac operator~\cite{Gambhir:2016uwp}, as done for the B64, C80 and E112, or use more stochastic sources as done for D96\footnote{When the quarks loops were computed for the D96 ensemble, memory constrains did not allow us to do deflation. After improving our implementation, we were able to compute them for the E112 ensemble.}. The application of these techniques to twisted-mass fermions is described in Ref.~\cite{Abdel-Rehim:2016pjw}. Table~\ref{tab:loop_statistics} lists, for each ensemble and flavor, the number of deflated modes and the number of vectors inverted per configuration.

\begin{table}[ht!]
\centering
\caption{Statistics for the disconnected quark loops. For each ensemble, we give the twisted mass parameter, the number of deflated low modes $N_{\text{def}}$ and the number of vectors $n_{\text{vec}}=N_{\text{sc}}\times N_{\text{Had}}\times N_r$ inverted per configuration for each flavor. Here $N_{\text{sc}}=12$ comes from the spin-color dilution, $N_{\text{Had}}$ is the number of Hadamard vectors used in hierarchical probing, and $N_r$ is the number of stochastic noise vectors.}
\label{tab:loop_statistics}
\begin{tabular}{l | ccc | ccc}
\toprule\toprule
 & \multicolumn{3}{c|}{B64} & \multicolumn{3}{c}{C80} \\
Flavor & $a\mu$ & $N_{\text{def}}$ & $n_{\text{vec}}$ & $a\mu$ & $N_{\text{def}}$ & $n_{\text{vec}}$ \\
\midrule
light & 0.00072 & 200 & $12 \times 512 \times 1$ & 0.00060 & 450 & $12 \times 512 \times 1$ \\
s     & 0.01860 & 0   & $12 \times 512 \times 2$ & 0.01615 & 0   & $12 \times 512 \times 4$ \\
c     & 0.24900 & 0   & $12 \times 32 \times 12$ & 0.20600 & 0   & $12 \times 512 \times 1$ \\
\midrule\midrule
 & \multicolumn{3}{c|}{D96} & \multicolumn{3}{c}{E112} \\
Flavor & $a\mu$ & $N_{\text{def}}$ & $n_{\text{vec}}$ & $a\mu$ & $N_{\text{def}}$ & $n_{\text{vec}}$ \\
\midrule
light & 0.00054 & 0   & $12 \times 512 \times 8$ & 0.00044 & 530 & $12 \times 512 \times 1$ \\
s     & 0.01360 & 0   & $12 \times 512 \times 4$ & 0.01176 & 0   & $12 \times 512 \times 2$ \\
c     & 0.16600 & 0   & $12 \times 512 \times 1$ & 0.14150 & 0   & $12 \times 512 \times 1$ \\
\bottomrule\bottomrule
\end{tabular}
\end{table}

\section{Excited State Analysis}\label{sec:excited}
By inserting a complete set of eigenstates in Eqs.~(\ref {eq:two-point}) and (\ref{eq:three_point}), we obtain the spectral decomposition of the two-point and three-point correlation functions, respectively:
\begin{equation}
    C(\Gamma_0,\vec{p};t_s)=\sum_{n}c_n e^{-E_n(\vec{p})t_s},
    \label{eq:spectra_two-point}
\end{equation}
\begin{equation}
\begin{split}
    &C^{\mu\nu}(\Gamma,\vec{q},\vec{p}';t_s,\tins)=\\ 
    &\sum_{n,m}\mathcal{A}^{\mu\nu}_{n,m}(\Gamma,\vec{q},\vec{p}')e^{-E_n(\vec{p}')(t_s-\tins)-E_m(\vec{q})\tins},
\end{split}
\label{eq:spectra_three}
\end{equation}
where the coefficients $c_n$ in the two-point functions are overlap terms between the interpolating field and the intermediate state $|n\rangle$, given by
\begin{equation}
    c_n(\vec{p}) = \sum_{s}\operatorname{Tr}\left[\Gamma_0\langle \chi_N|n,\vec{p},s\rangle \langle n,\vec{p},s|\bar{\chi}_N\rangle\right].
\end{equation}
They are positive definite for the same interpolating field at the source and sink.
The coefficients $\mathcal{A}^{\mu\nu}_{n,m}(\Gamma,\vec{q},\vec{p}')$ in the three-point function are  given by
\begin{equation}
    \begin{split}
    &\mathcal{A}^{\mu\nu}_{n,m}(\Gamma_k,\vec{q},\vec{p}')=\\&\sum_{s,s'}\operatorname{Tr}\left[\Gamma_k\langle\chi_N|n,\vec{p}',s'\rangle\langle n,\vec{p}',s'|\mathcal{O}^{\mu\nu}|m,\vec{p},s\rangle\langle m,\vec{p},s|\bar{\chi}_N\rangle\right],
    \end{split}
\end{equation}
where $\langle n,\vec{p}',s'|\mathcal{O}^{\mu\nu}|m,\vec{p},s\rangle$ gives the desired matrix element for $m=0, n=0$. To cancel   unknown overlap terms between the interpolating field and the nucleon state, we form an appropriate ratio of three-point  to two-point functions as follows~\cite{Alexandrou:2006ru,Alexandrou:2011db,Maiani:1987by} 
\begin{eqnarray}
    & &R^{\mu\nu}(\Gamma_k,\vec{p},\vec{p}';t_s,\tins)=\frac{C^{\mu\nu}(\Gamma_k,\vec{p},\vec{p}';t_s,\tins)}{C(\Gamma_0,\vec{p}';t_s)} \nonumber \\
        & &\hspace*{-0.3cm} \times\sqrt{\frac{C(\Gamma_0,\vec{p};t_s-\tins)C(\Gamma_0,\vec{p}';\tins)C(\Gamma_0,\vec{p}';t_s)}{C(\Gamma_0,\vec{p}';t_s-\tins)C(\Gamma_0,\vec{p};\tins)C(\Gamma_0,\vec{p};t_s)}}.
    \label{eq:ratio}
\end{eqnarray}
In the limit of large time separations, namely when $(t_s-\tins)\Delta E \gg 1$ and $\tins \Delta E \gg 1$, with $\Delta E$  the energy gap between the first excited state and the nucleon energy, the ground state dominates, and the ratio in Eq.~(\ref{eq:ratio}) becomes time-independent, yielding the   nucleon matrix element 
\begin{equation}
    R^{\mu\nu}(\Gamma_k,\vec{p},\vec{p}';t_s,\tins)\xrightarrow[\tins \Delta E \gg 1]{(t_s-\tins)\Delta E\gg 1} \Pi^{\mu\nu}(\Gamma_k,\vec{p}',\vec{p}).
    \label{eq:asymptotic}
\end{equation}
 Since in our setup, we work in the rest frame of the nucleon   $\vec{p}^\prime=\vec{0}$ and  $\vec{p}=-\vec{q}$. The continuum decomposition of the $\Pi^{\mu\nu}(\Gamma_k,\vec{p}',\vec{p})$ is given in  Appendix~\ref{app:A}. 
 
 In what follows, we give all the expressions in Euclidean time. In the forward limit, we have $\vec{q}=0$ and the expression of Appendix~\ref{app:A} simplifies to 
\begin{equation}
    \Pi^{j0}(\Gamma_k)=-\frac{i m_N}{2}\delta_{jk}\langle x\rangle_{\Delta f},
    \label{eq:helicity_matrix_element}
\end{equation}
with $j,k=1,2,3$.

The generalized form factors $\Tilde{A}_{20}(Q^2)$ and $\Tilde{B}_{20}(Q^2)$ are  functions of the Euclidean momentum transfer squared $(Q^2=-q^2)$, while the ratio $\Pi^{\mu\nu}(\Gamma_k,\vec{q})$  depends on specific spatial orientations of $\vec{q}$. This results in an overdetermined system of equations, and to extract the GFFs, we use the Singular Value Decomposition (SVD) method~\cite{Alexandrou:2020sml}. In summary, for a given $Q^2$, we have the following
\begin{equation}\Pi^{\mu\nu}(\Gamma_k,\vec{q})=\mathcal{G}^{\mu\nu}(\Gamma_k,\vec{q})F(Q^2),
\label{eq:SVD}
\end{equation}
where  $\mathcal{G}$ is the array of the kinematic factors given in Appendix~\ref{app:A} and $F(Q^2)$ is the vector of GFFs. In our case, $F^\intercal(Q^2) = \left(\Tilde{A}_{20}(Q^2), \Tilde{B}_{20}(Q^2)\right)$, and $\mathcal{G}$ is an  $N\times 2$ matrix of kinematic prefactors, where $N$ is the number of equations that contribute to the same $Q^2$, as provided in Appendix~\ref{app:A}.
To extract the ground-state matrix element, the excited-state contributions must be sufficiently suppressed. While increasing the source-sink time separation $t_s$ would naturally reduce the excited-state contamination, the exponential decay of the signal-to-noise ratio prevents us from taking $\tins$, and $t_s-\tins$ arbitrarily large to satisfy Eq.~(\ref{eq:asymptotic}). We employ three different methods to eliminate excited states and extract the desired matrix elements, as explained in the next subsections.
\subsection{Plateau Method}\label{sec:plateau}
Expanding  Eq.~(\ref{eq:ratio}) yields
\begin{equation}
    \Pi^{\mu\nu}(\Gamma_k,\vec{p}',\vec{p})+\mathcal{O}\left(e^{-\Delta E(t_s-\tins)}\right)+\mathcal{O}\left(e^{-\Delta E\tins}\right)+\cdots.
\end{equation}
 To isolate the desired matrix element we identify a time region in $t_{\rm ins}$ where the ratio of Eq.~(\ref{eq:ratio}) is time-independent (plateau region) and fit it to a constant. We then seek convergence of the extracted plateau values as we increase $t_s$, thus ensuring that excited states are suppressed and the desired matrix element is extracted. 

\subsection{Two-state method}\label{sec:two-state}
In this method, we include in the spectral decomposition terms up to the first excited state in the effective energy and in the ratio of Eq.~(\ref{eq:ratio}). The  expressions for the two- and three-point functions become

\begin{equation}
C\left(\vec{q}, t_s\right)=c_0(\vec{q}) e^{-E_0(\vec{q}) t_s}+c_1(\vec{q}) e^{-E_1(\vec{q}) t_s},
\label{eq:spectra_two}
\end{equation}

\begin{equation}
\begin{aligned}
C^{\mu \nu}\left(\Gamma_k ; \vec{q} ; t_s, t_{\mathrm{ins}}\right) & =\mathcal{A}_{00}^{\mu \nu}(\Gamma_k, \vec{q}) e^{-E_0\left(t_s-t_{\mathrm{ins}}\right)-E_0(\vec{q}) t_{\mathrm{ins}}} \\
& +\mathcal{A}_{01}^{\mu \nu}(\Gamma_k, \vec{q}) e^{-E_0\left(t_s-t_{\mathrm{ins}}\right)-E_1(\vec{q}) t_{\mathrm{ins}}} \\
& +\mathcal{A}_{10}^{\mu \nu}(\Gamma_k, \vec{q}) e^{-E_1\left(t_s-t_{\mathrm{ins}}\right)-E_0(\vec{q}) t_{\mathrm{ins}}} \\
& +\mathcal{A}_{11}^{\mu \nu}(\Gamma_k, \vec{q}) e^{-E_1\left(t_s-t_{\mathrm{ins}}\right)-E_1(\vec{q}) t_{\mathrm{ins}}}
\end{aligned}
\label{eq:spectra_Three}
\end{equation}
where $E_0$ and $E_1$ are the ground-state and first excited state energies at a given momentum $\vec{q}$. 
To extract the nucleon mass and first excited state energy, we fit the effective energy
\begin{equation}
    aE_{\rm eff}(\vec{q},t_s) = \log\frac{C(\vec{q},t_s)}{C(\vec{q},t_s+a)},
    \label{eq:Eeff}
\end{equation}
which, using Eq.~(\ref{eq:spectra_two}), takes the form
\begin{equation}
    aE_{\rm eff}(\vec{q},t_s) = aE_0(\vec{q}) + \log\frac{1 + \tilde{c}_1(\vec{q})\,e^{-\Delta E(\vec{q})\,t_s}}{1 + \tilde{c}_1(\vec{q})\,e^{-\Delta E(\vec{q})\,(t_s+a)}},
    \label{eq:Eeff_2state}\vspace*{0.1cm}
\end{equation}
with $\tilde{c}_1(\vec{q}) = c_1(\vec{q})/c_0(\vec{q})$ and $\Delta E(\vec{q}) = E_1(\vec{q})-E_0(\vec{q})$. Inserting Eqs.~(\ref{eq:spectra_two}) and (\ref{eq:spectra_Three}) into the ratio of Eq.~(\ref{eq:ratio}), we find
\begin{widetext}
\begin{equation}
\begin{aligned}
    R^{\mu\nu}(\Gamma_k,\vec{q};t_s,\tins) = {}& \mathcal{M}^{\mu\nu}_{00}\,
    \frac{1 + \alpha_{10}\,e^{-\Delta E(\vec{0})(t_s-\tins)} + \alpha_{01}\,e^{-\Delta E(\vec{q})\,\tins} + \alpha_{11}\,e^{-\Delta E(\vec{0})(t_s-\tins)-\Delta E(\vec{q})\,\tins}}{1 + \tilde{c}_1(\vec{0})\,e^{-\Delta E(\vec{0})\,t_s}} \\
    & \times \sqrt{\frac{\left[1+\tilde{c}_1(\vec{q})\,e^{-\Delta E(\vec{q})(t_s-\tins)}\right]\left[1+\tilde{c}_1(0)\,e^{-\Delta E(0)\tins}\right]\left[1+\tilde{c}_1(0)\,e^{-\Delta E(\vec{0})\,t_s}\right]}{\left[1+\tilde{c}_1(0)\,e^{-\Delta E(0)(t_s-\tins)}\right]\left[1+\tilde{c}_1(\vec{q})\,e^{-\Delta E(\vec{q})\,\tins}\right]\left[1+\tilde{c}_1(\vec{q})\,e^{-\Delta E(\vec{q})\,t_s}\right]}},
\end{aligned}
\label{eq:ratio_2state}
\end{equation}
\end{widetext}
where $\alpha_{ij} = \mathcal{A}^{\mu\nu}_{ij}/\mathcal{A}^{\mu\nu}_{00}$ and
    $\mathcal{M}_{00}^{\mu\nu} = \frac{\mathcal{A}^{\mu\nu}_{00}}{\sqrt{c_0(\vec{0})\,c_0(\vec{q})}}$ is the desired ground state matrix element.

To extract the parameters in Eqs.~(\ref{eq:spectra_two}), and (\ref{eq:spectra_Three}), we proceed as follows:  
\begin{enumerate}
    \item First, we fit the effective mass of Eq.~(\ref{eq:Eeff_2state}) at zero momentum $\vec{q}=0$ to extract the nucleon mass together with $\Delta E(0)$ and $\tilde{c}_1(0)$.
    \item We fit Eq.~(\ref{eq:Eeff_2state}) for finite $\vec{q}$ to extract $\tilde{c}_1(\vec{q})$ and $\Delta E(\vec{q})$. In Fig.~\ref{fig:dispersion_relaition}, we compare the ground state energy $E_0(\vec{q})$ extracted directly from fitting the effective mass  and to that using the dispersion relation. As can be seen, the ground state energy $E_0(\vec{q})$ is well described by the dispersion relation for all the momenta used in this study. Thus, for subsequent analyses, we fix the ground-state energy using the dispersion relation $E_0(\vec{q}) = \sqrt{m_N^2+q^2}$.
    \begin{figure}[!ht]
        \centering
        \includegraphics[width=\linewidth]{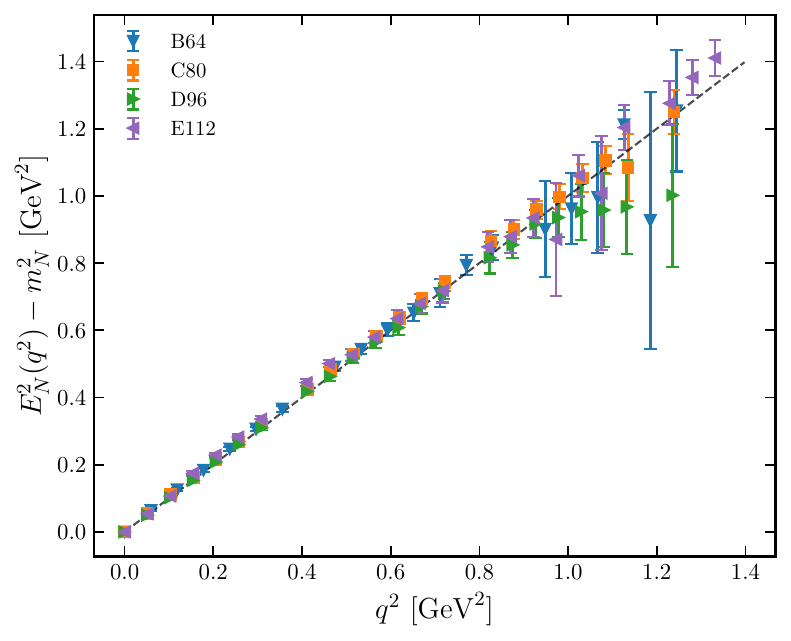}
        \caption{Blue, orange, green, and purple points show the effective energy extracted directly from analyzing the two-point function at zero and finite momentum transfer. The black dashed line is the continuum dispersion relation $E_N^2(q^2)-m_N^2=q^2$}
        \label{fig:dispersion_relaition}
        \vspace{0.3cm}
        \includegraphics[width=\linewidth]{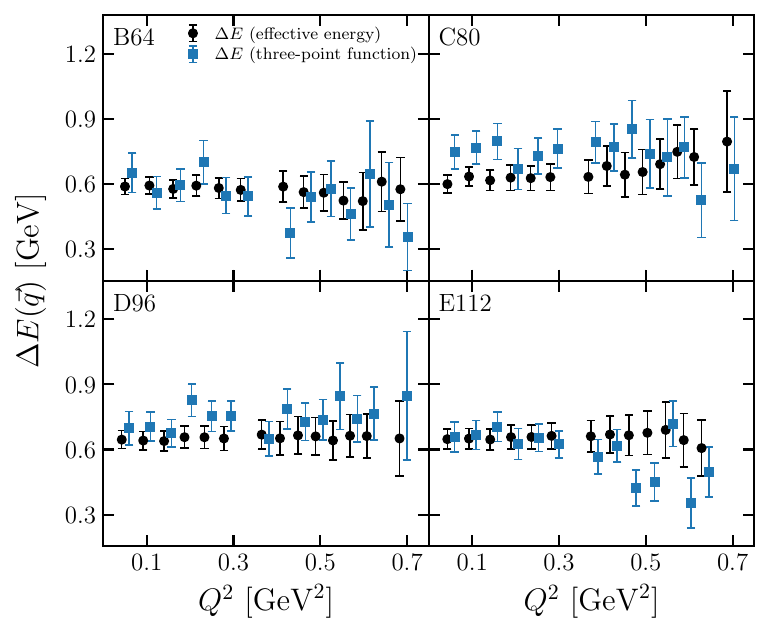}
        \caption{Comparison of $\Delta E(\vec{q})$ extracted from fitting the effective energy (black circles) and from fitting the ratio with $\Delta E$ as a fit parameter in the three-point function (blue squares), for the four ensembles.}
        \label{fig:comparison_delE}
    \end{figure}
    
    \item We fit Eq.~(\ref{eq:ratio_2state}) either leaving the excited state energy in the three-point function free or using the one determined from the effective energy. In Fig.~\ref{fig:comparison_delE} we compare $\Delta E$ determined from the effective energy and by fitting the ratio with the excited state in the three-point function taken as free fit parameter. As can be seen, the values are compatible across the range of  $Q^2$ considered. We thus proceed using as input the $\Delta E$ extracted from fits to the effective energy and fit the ratio for the four parameters $\mathcal{M}^{\mu\nu}_{00}, \alpha_{01}, \alpha_{10},$ and $\alpha_{11},$ i.e, $\Delta E(\vec{q}), \Delta E(0), \tilde{c}_1(\vec{q}),$ and $\tilde{c}_1(0)$ are fixed from the effective energy fits.

\end{enumerate}

\subsection{Summation method}\label{sec:summation}
Summing over $\tins$ the ratio of  the Eq.~(\ref{eq:ratio})  yields \cite{Maiani:1987by,Capitani:2012gj}
\begin{equation}
\begin{aligned}
    S^{\mu\nu}({\Gamma_k,\vec{q};t_s})&=\sum_{\tcut}^{t_s-\tcut}R^{\mu\nu}(\Gamma_k,\vec{q};t_s,\tins)\\
    &=c+\Pi^{\mu\nu}(\Gamma_k, \vec{q})\cdot \tau(t_s)+\mathcal{O}(e^{-\Delta Et_s}),
    \label{eq:summation_linear}
\end{aligned}
\end{equation}
where $\tcut$ is the number of points excluded to suppress excited states near the source and sink, and $\tau(t_s)=t_s-2\tcut+1$. The desired ground state matrix element $\Pi^{\mu\nu}(\Gamma_k,\vec{q})$ is then extracted from the slope of the linear fit with respect to $t_s$. As with the plateau method, we seek convergence as we increase $t_s$. The primary advantage of the summation method is its superior asymptotic suppression of the excited states compared to the plateau method.

We also employ the summation method including  the first excited state, leading to the  following  expression 
\begin{equation}
\begin{aligned}
    S^{\mu\nu}({\Gamma_k,\vec{q};t_s})&=\sum_{\tcut}^{t_s-\tcut}R^{\mu\nu}(\Gamma_k,\vec{q};t_s,\tins)\\
    &=c+\Pi^{\mu\nu}(\Gamma_k, \vec{q})\cdot \tau(t_s)+d \cdot e^{-\Delta E(\vec{q})\,\tau(t_s)},
    \label{eq:summation_excited}
\end{aligned}
\end{equation}
where we fix $\Delta E(\vec{q})$ from the effective fit and thus have an extra fitting parameter $d$.

For all three methods, to extract $\Pi^{\mu\nu}(\Gamma_k,\vec{q})$, we perform correlated least-squares fits by minimizing the standard $\chi^2$ function,
\begin{equation}
\chi^2(\mathbf{c}) = \sum_{i,j} \left[ y_i - f(x_i; \mathbf{c}) \right] \mathcal{C}^{-1}_{ij} \left[ y_j - f(x_j; \mathbf{c}) \right],
\label{eq:Chisq_function}
\end{equation}
where $y_i$ represents the lattice data, $f(x_i; \mathbf{c})$ is the corresponding model prediction, and $\mathcal{C}_{ij}$ is the covariance matrix. The covariance matrix is estimated using jackknife samples.

To extract the matrix element at zero momentum is straightforward, namely, we  minimize Eq.~(\ref{eq:Chisq_function}). However, for finite momentum transfer, the GFFs are entangled, and to isolate $\Tilde{A}_{20}(Q^2)$ and $\tilde{B}_{20}(Q^2)$, we minimize 
\begin{equation}
  \hspace*{-0.3cm}  \chi^2 = \sum_{\mu,\nu,\vec{q}\in Q^2}\left[\frac{\mathcal{G}^{\mu\nu}(\Gamma_k,\vec{q})F(Q^2;t_s,\tins)-R^{\mu\nu}(\Gamma_k, \vec{q};t_s,\tins)}{w^{\mu\nu}(\Gamma_k, \vec{q};t_s,\tins)}\right]^2,
    \label{eq:second_minimization}
\end{equation}
where $R^{\mu\nu}(\Gamma_k, \vec{q};t_s,\tins)$ is the ratio defined in Eq.~(\ref{eq:ratio}), and $w$ is the statistical error of $R^{\mu\nu}$. The dependence on $t_s$ and $\tins$ is due to excited-state contributions and will be analyzed by the three methods discussed above. The minimization of $\chi^2$ in Eq.~(\ref{eq:second_minimization}) can equivalently be written as 
\begin{equation}
    F = V\Sigma^{-1}U^\dagger\tilde{R},
\end{equation}
where 
\begin{equation}
    \begin{aligned}
        \tilde{R}^{\mu\nu}(\Gamma_k,\vec{q}) &= \left[w^{\mu\nu}(\Gamma_k,\vec{q})\right]^{-1}R^{\mu\nu}(\Gamma_k,\vec{q}),\\
        \tilde{\mathcal{G}}^{\mu\nu}(\Gamma_k,\vec{q}) &= \left[w^{\mu\nu}(\Gamma_k,\vec{q})\right]^{-1}\mathcal{G}^{\mu\nu}(\Gamma_k,\vec{q}),\\
        \tilde{\mathcal{G}} &=  U\Sigma V^\dagger.
    \end{aligned}
\end{equation}
In the last line of Eq.~(\ref{eq:second_minimization}), we perform the singular value decomposition of $\tilde{\mathcal{G}}$. $U$ is an $N\times N$ unitary matrix with N  the number of combinations of $\Gamma_k, \mu, \nu$ and the momentum components $\vec{q}$ contributing to the same $Q^2$ value, $V$ is $M\times M$ unitary matrix with $M$  the number of GFFs, in our case $M=2$, and $\Sigma$ is a pseudodiagonal matrix of dimension $N\times M$ that holds the singular values of $\tilde{\mathcal{G}}$.

\subsection{Extraction of Ground State Matrix Elements}
\subsubsection{Zero momentum transfer}
At zero momentum transfer, the nucleon matrix elements give the isovector and isoscalar helicity moments, $\langle x\rangle_{\Delta u-\Delta d}$ and $\langle x\rangle_{\Delta u+\Delta d}$, as well as the strange and charm moments. Disconnected contributions entering the isoscalar three-point functions are analyzed separately from the connected ones. This is because we can use more time separations $t_s$ in the case of disconnected contributions to improve statistics.
\begin{figure}[!ht]
    \includegraphics[width=\linewidth]{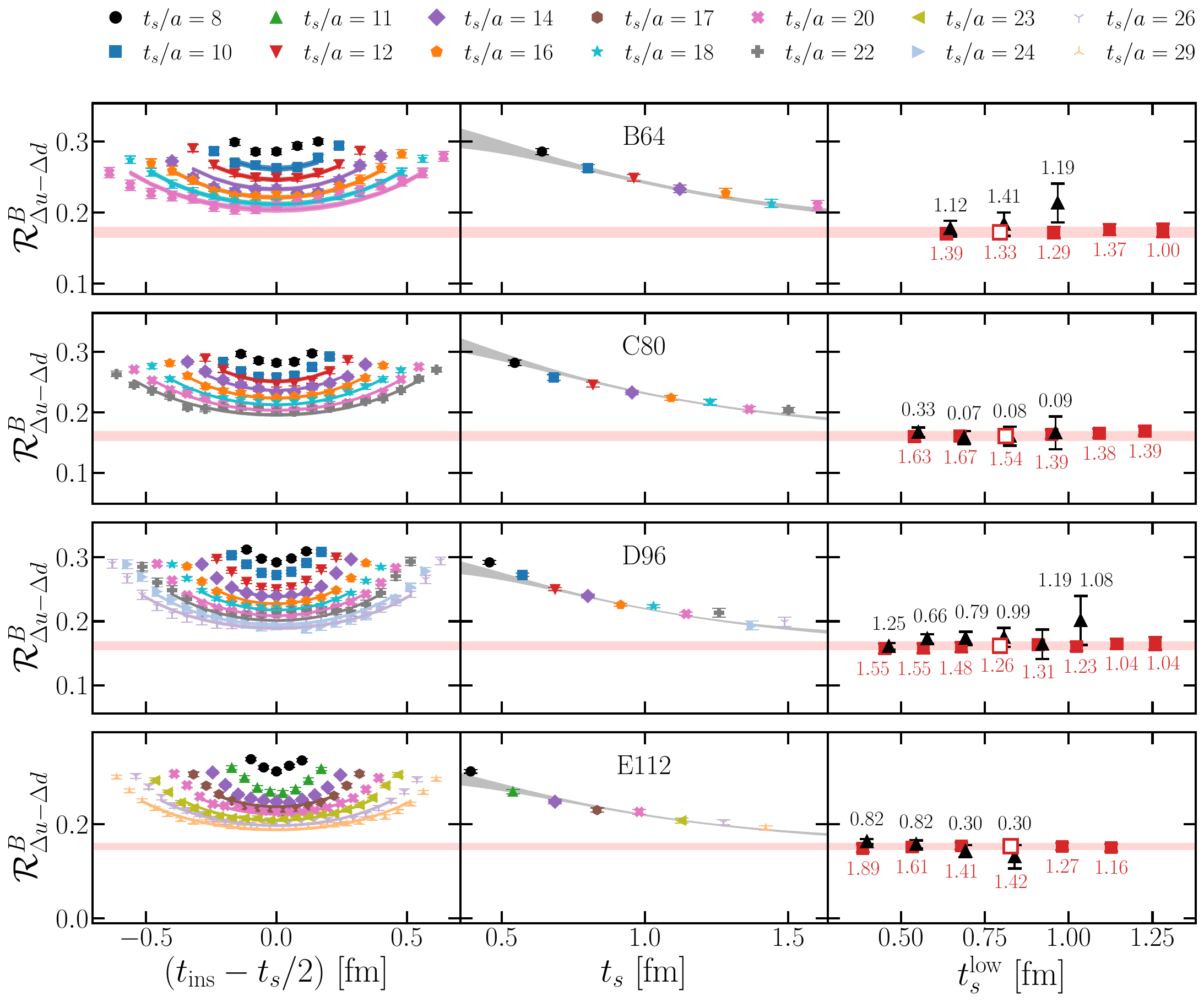}
    \caption{From top to bottom, we show results for the bare isovector ratio at $Q^2=0$ for the B64, C80, D96 and E112 ensembles. In the left panel, we show the ratios of Eq. (\ref{eq:ratio}) for different $t_s$ values against  $t_{\rm ins}-t_s/2$. The bands are from the selected two-state fit. In the middle panel, we show the midpoint of the ratios for each $t_s$, and the band is the result when reconstructing the ratio using the parameters from the two-state fit. In the right panel, we show results from the two-state fit (red square) and the summation method when an excited state is included (black triangle) as a function of the lowest source-sink separation $t_s^{\text{low}}$ used in the fit. The $\chi^2$ values of the fit are given either above or below the points. The open red square is the selected two-state value, with the red band spanning across all three panels being the statistical error. Here, the superscript B denotes bare ratios.}
   \label{fig:isovector_forward}
\end{figure}
\begin{figure}[!ht]
    \centering
    \includegraphics[width=\linewidth]{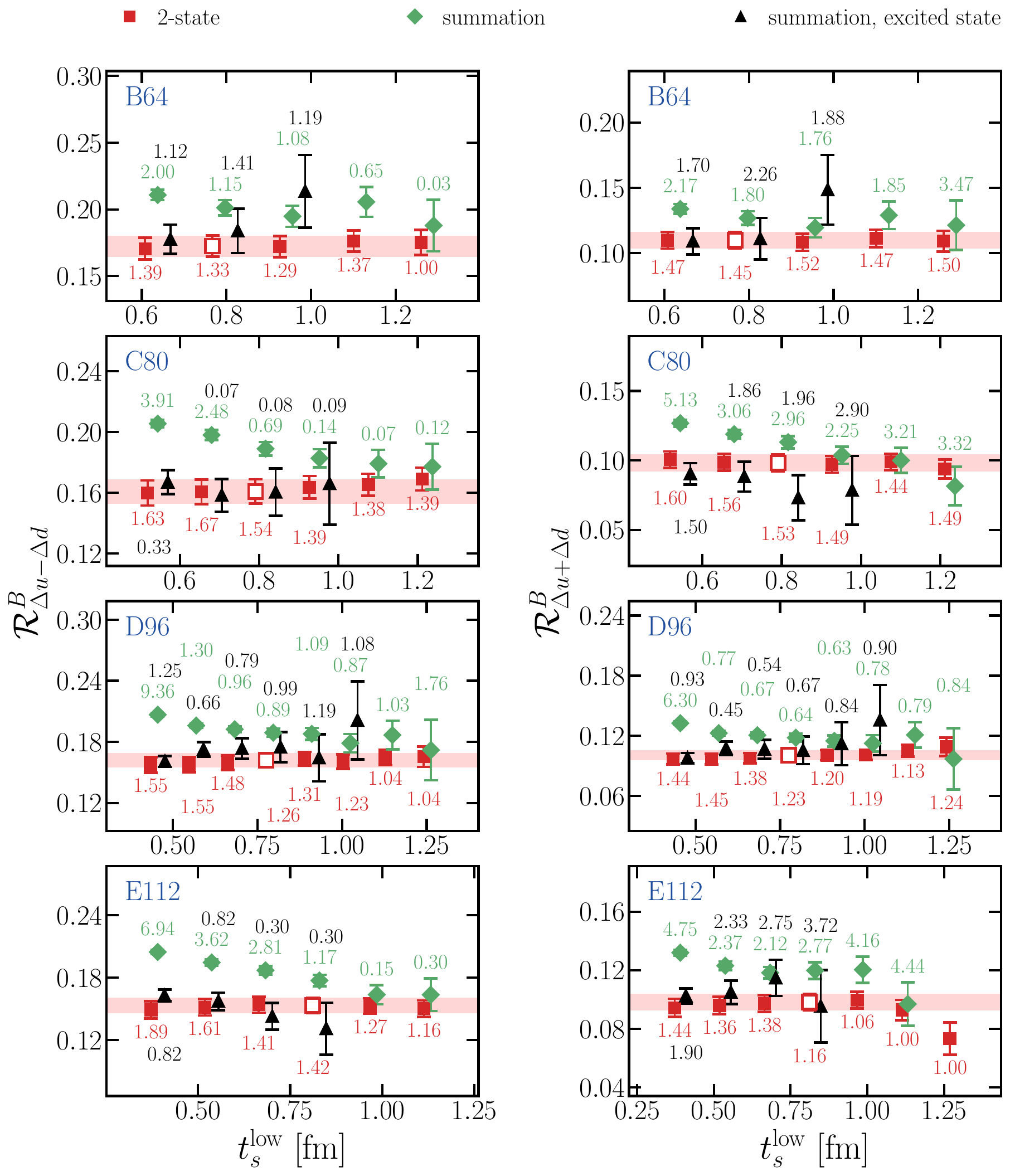}
    \caption{Comparison of the convergence of one-state (green diamonds), and two-state summation (black triangles). The red squares are results using two-state fits.}
    \label{fig:comparison_one_two_state_summation}
\end{figure}

\begin{figure}[!ht]
    \includegraphics[width=\linewidth]{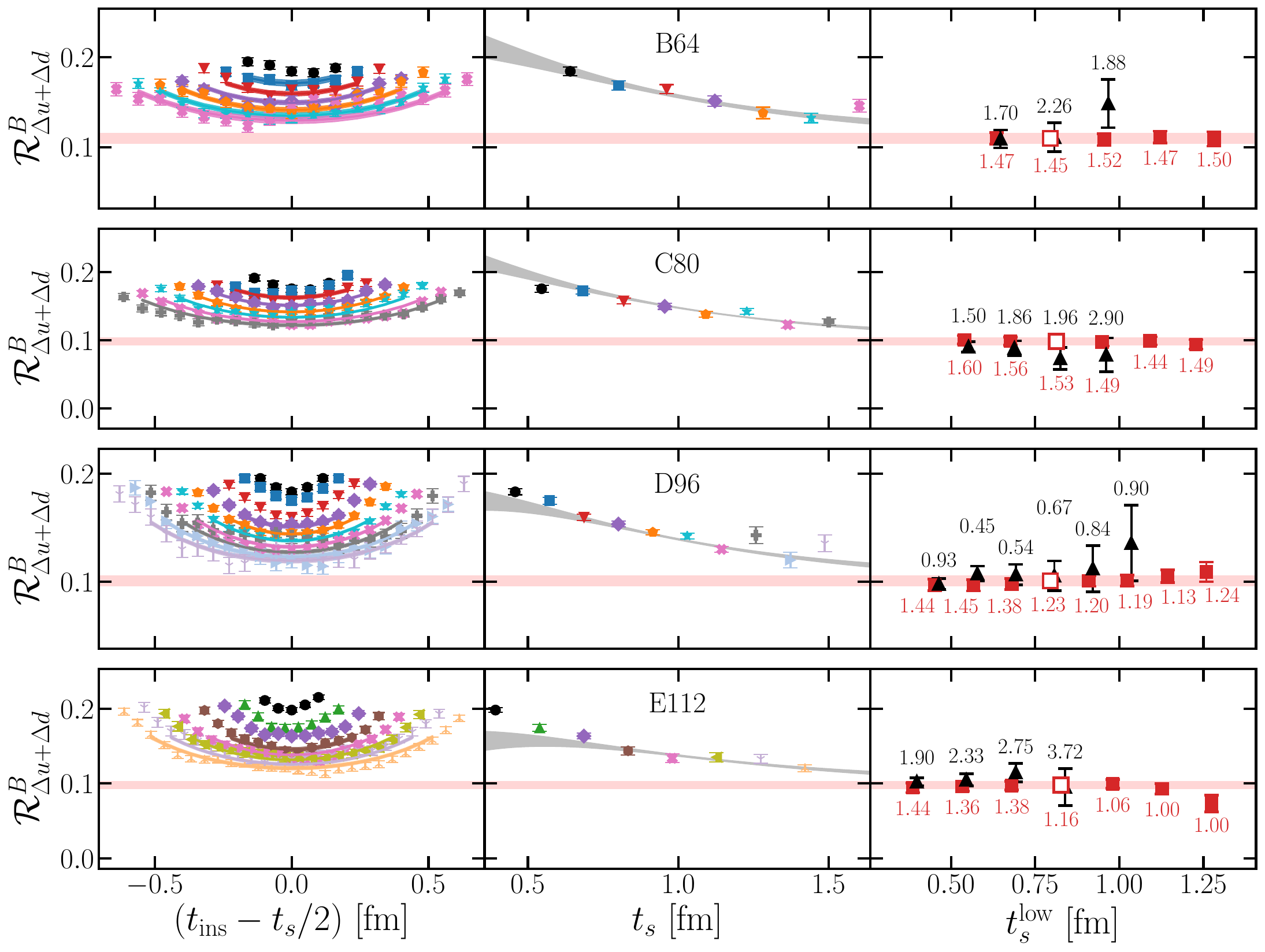}
    \caption{As in Fig.~\ref{fig:isovector_forward}, but for the bare isoscalar helicity moments.}
    \label{fig:isoscalar_forward}
\end{figure}

 \begin{figure}[h!]
    \centering
    \includegraphics[width=\linewidth]{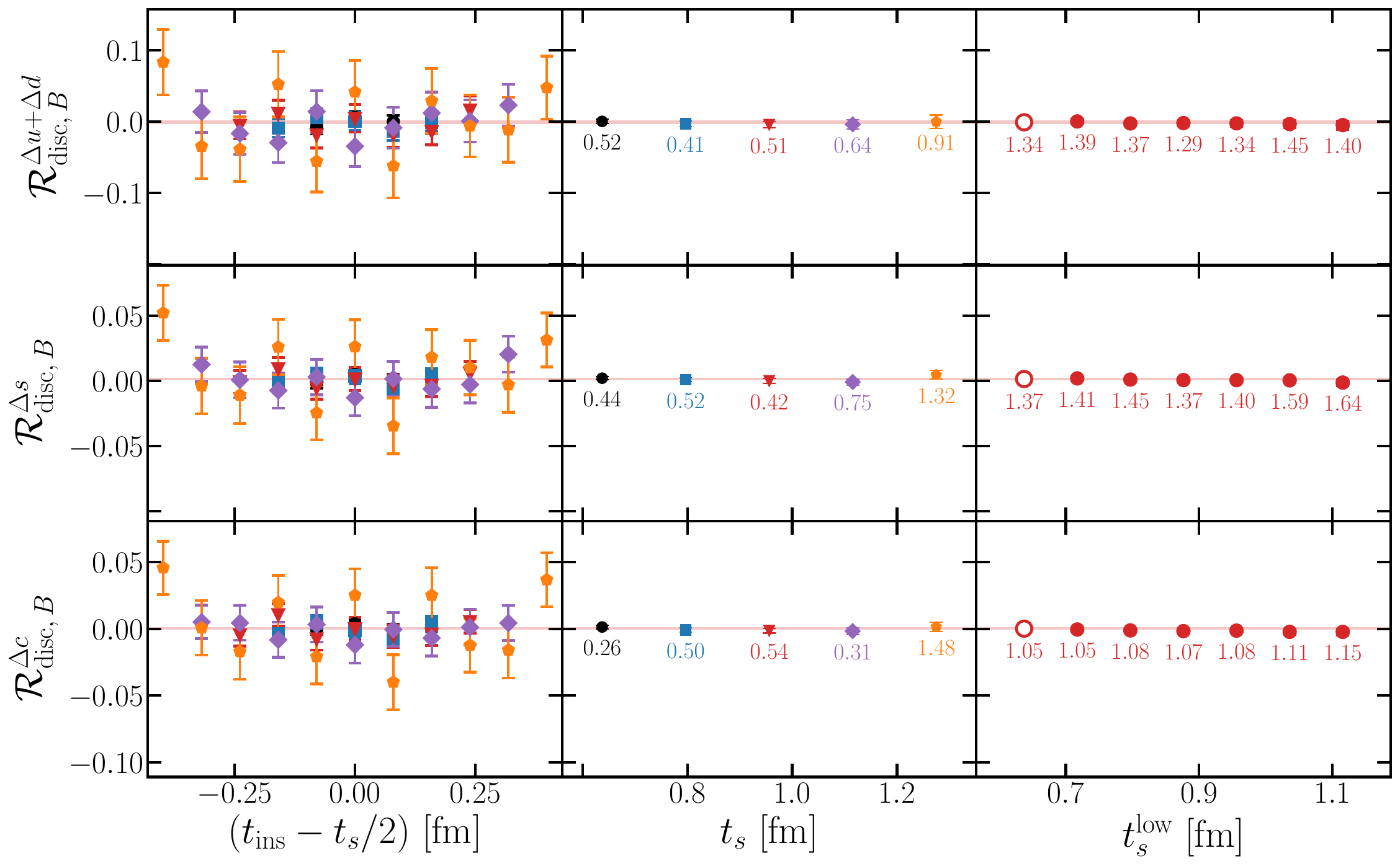}
    \caption{Results for the disconnected contributions to the isoscalar (top row), strange (middle row), and charm (bottom row) moments for the B64 ensemble. The left panel shows the ratio as a function of the insertion time for the even source-sink separations. The colors and symbols are the same as those used in Fig.~\ref{fig:isovector_forward}. The middle panel presents the results of the plateau fits performed independently for each source-sink separation, $t_s$. The right panel shows the results of the correlated plateau fit as a function of $t_s^{\mathrm{low}}$, where all source--sink separations satisfying $t_s \geq t_s^{\mathrm{low}}$ are included in the fit. The final selected value is indicated by the open red symbol, while the red band represents its statistical uncertainty. The corresponding reduced chi-square value is shown below each data point.}
    \label{fig:disc_B}
\end{figure}

\begin{figure}
    \centering
    \includegraphics[width=\linewidth]{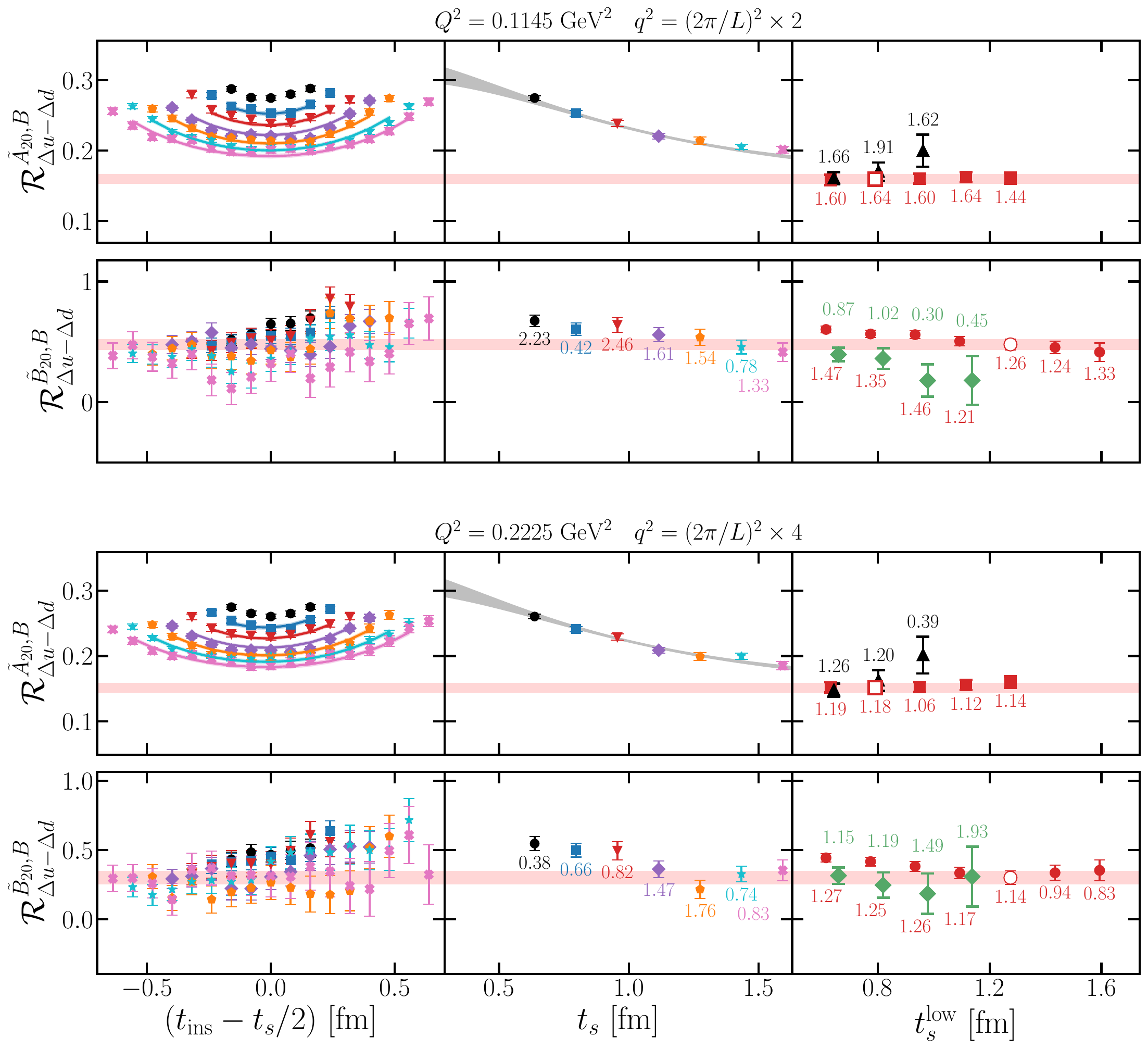}
    \vspace{0.3cm}
    \includegraphics[width=\linewidth]{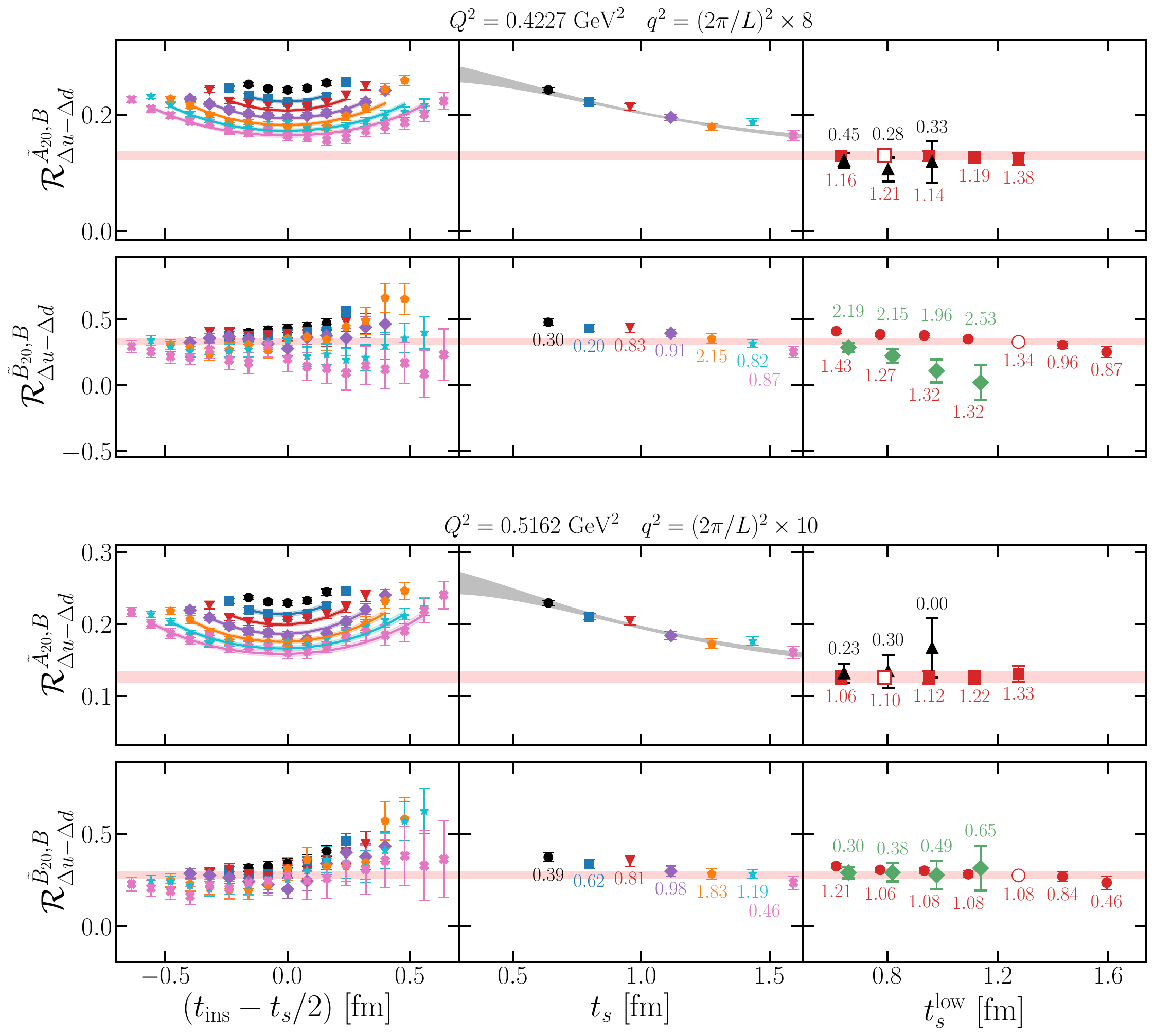}
    \caption{Results for the isovector  GFFs of the axial vector derivative operator, $\Tilde{A}_{20}(Q^2)$, $\Tilde{B}_{20}(Q^2)$ at four representative values of momentum transfer squared $Q^2=0.1145\,\gev^2, 0.2225\,\gev^2, 0.4227\,\gev^2, 0.5162\,\gev^2$ for the B64 ensemble. For $\tilde{A}_{20}(Q^2)$ the notation is the same as that of Fig.~\ref{fig:isovector_forward}. For $\tilde{B}_{20}(Q^2)$, the middle panel shows the values extracted from a plateau fit to each source-sink separation independently. The right panel shows the plateau fit to all the source-sink separations together satisfying $t_s \geq t_s^\text{low} $. The green diamonds show the results from the one-state summation method.}
    \label{fig:isovector_finite_B}
\end{figure}

\begin{figure}
    \centering
    \includegraphics[width=\linewidth]{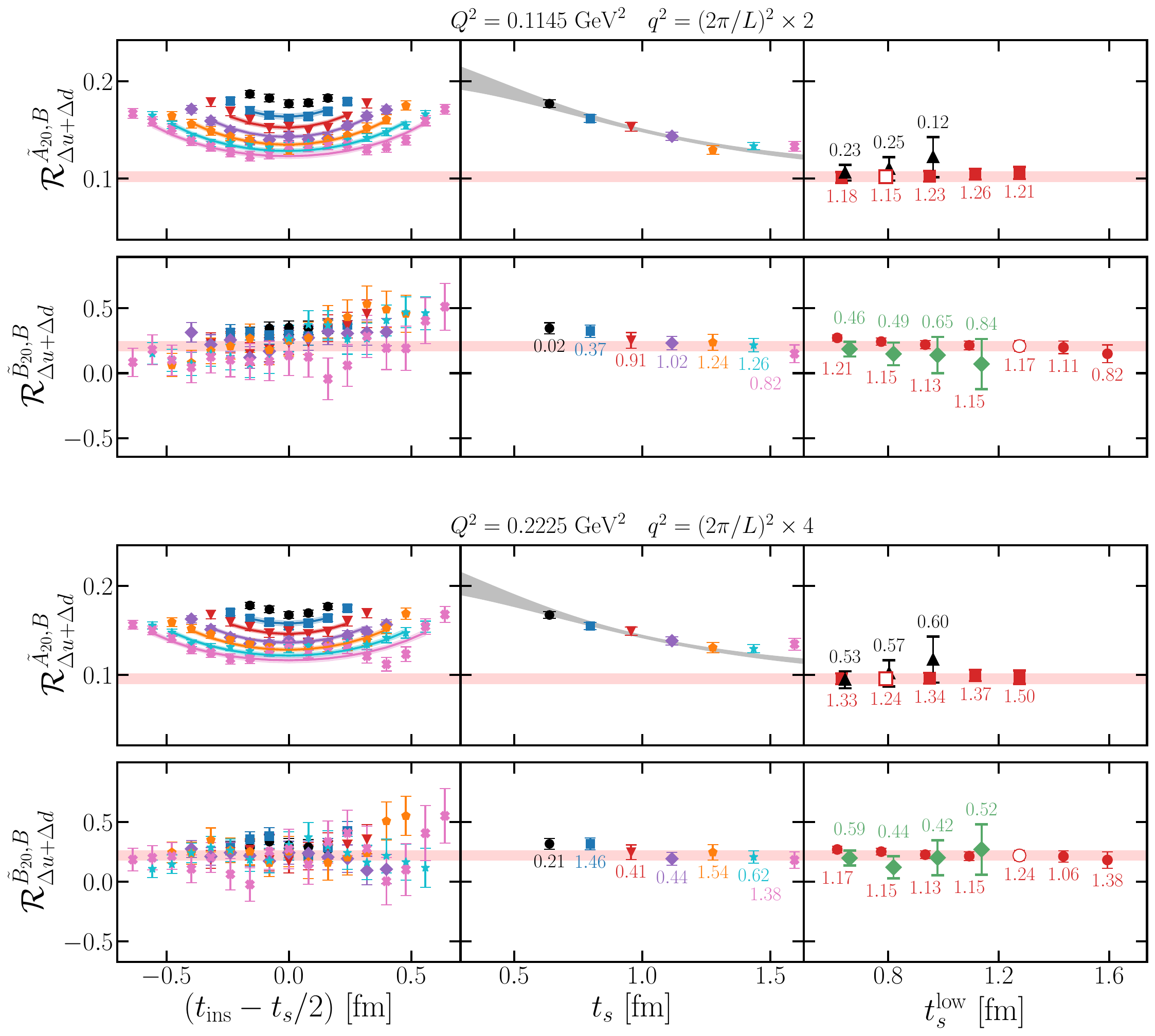}
    \vspace{0.3cm}
    \includegraphics[width=\linewidth]{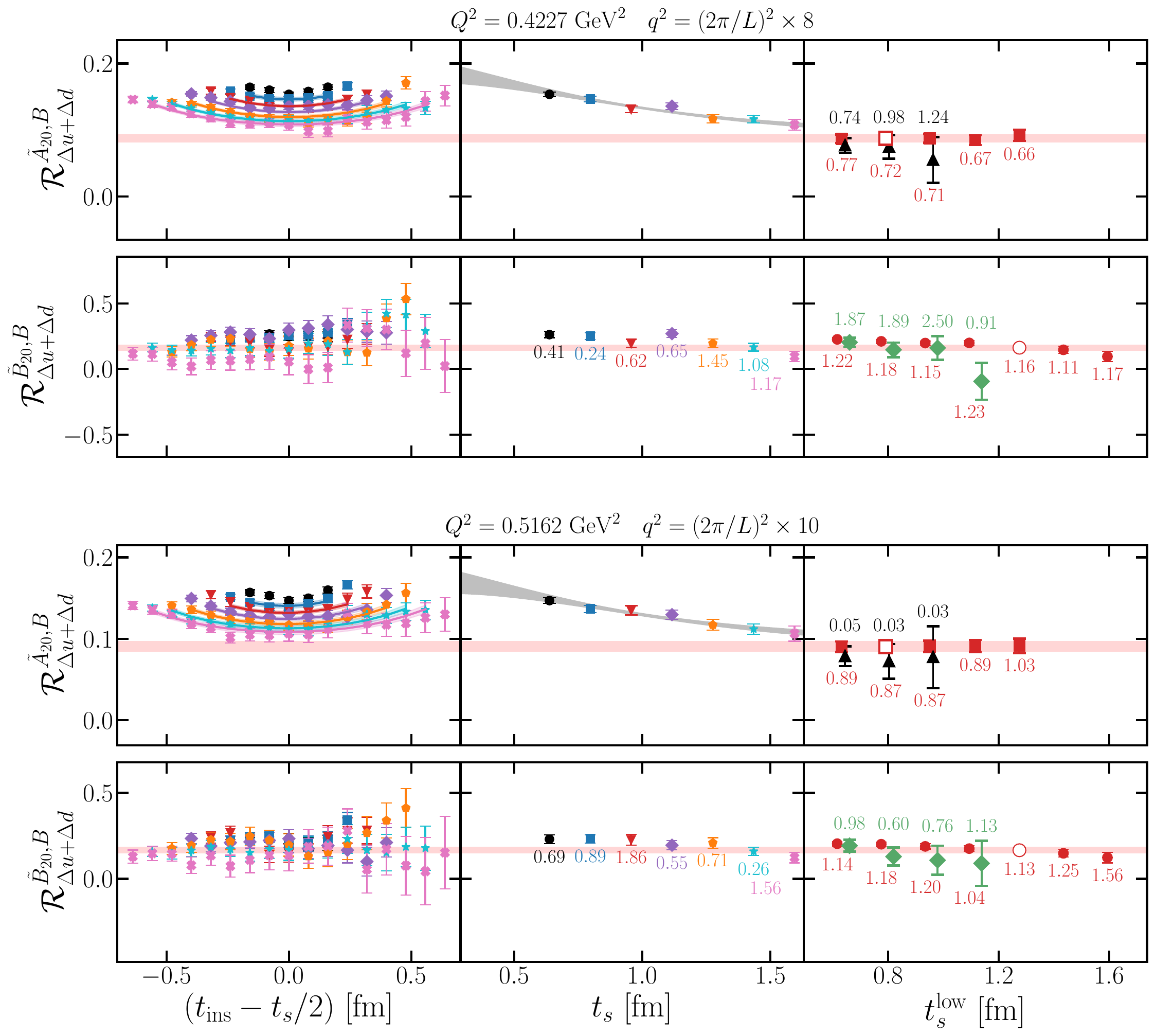}
    \caption{Same as Fig.~\ref{fig:isovector_finite_B} but in the isoscalar channel.}
    \label{fig:isoscalar_finite_B}
\end{figure}

 To preserve statistical correlations between the numerator and the denominator, the ratio in Eq.~(\ref{eq:ratio}) for all connected contributions is constructed using the same source positions for the two- and three-point functions.
 
 We first consider the bare isovector ratio for which only the connected contributions enter at ${\cal {O}}(a^2)$.
 The time dependence of the ratio, shown in Fig.~\ref{fig:isovector_forward}, exhibits  non-negligible  excited-state contributions, thus requiring  a careful analysis 
 As discussed in Sec.~\ref{sec:excited}, we use   $E(\vec{q}), \, \Delta E(\vec{q})$, and the overlap ratio $c_1(\vec{q})/c_0(\vec{q})$ extracted from the effective mass as input to the ratio of Eq.~(\ref{eq:ratio_2state}). We perform simultaneous two-state fits to the ratio over all available separations $t_s\geq t_s^{\text{low}}$ with $\tins$ in the range $\tins\in\left[\tcut,\, t_s-\tcut\right]$. We vary  $t_s^{\text{low}}$ to seek convergence of the extracted value. 
  We set $\tcut$ to be approximately the same for all ensembles in physical units, namely, we take $\tcut\,\approx\,0.2\, \text{fm}$. 
  
  We perform the same analysis using the two-state summation method, excluding two lattice points from the source and sink, i.e., we set $t_\text{cut}=2a$ and vary $t_s^{\text{low}}$ included in the linear fit in $\tau$.  
In Fig.~\ref{fig:comparison_one_two_state_summation}, we show that including only the ground state in the summation method does not show clear convergence with $t_s^{\rm low}$, whereas including the first excited state leads to faster convergence already at small $t_s^{\rm low}$.

The convergence of the asymptotic value extracted from the two-state fits to the ratio as well as from the two-state summation, as a function of  $t_s^\text{low}$ is shown in   Fig.~\ref{fig:isovector_forward}.  The reduced $\chi^2$ values of the fits,  shown in the figure, vary from $1-2$ for most cases.   We note that the time dependence of the values at $t_s/2$ reveals that convergence is reached at  $\approx 2 \, \text{fm}$. The largest value of $t_s$ available are $t_s^{\rm max} = 1.6,1.5, 1.48,\,\text{and} \, 1.42$~fm for B64, C80, D96, and E112 ensembles, respectively. We note that if we were to increase $t_s$ beyond $2$ fm to eliminate the excited state, we would require $\mathcal{O}(100)$ more statistics to get a reasonably good signal, which is currently not feasible given the computational resources. 
Performing a two-state fit enables us to obtain stable results for all values of $t_s^{\text{low}}$. The correctness of the asymptotic value is corroborated by the two-state summation method, where for $t_s^{\text{low}}\,\approx\,0.8\,\text{fm}$ we find agreement.  Therefore, we  take the two-state fit result at $t_s^{\text{low}}\,\approx\,0.8\,\text{fm}$  as our final reference value.

The bare ratios for the isoscalar connected contributions 
are shown in Fig.~\ref{fig:isoscalar_forward} and follow a similar behaviour to that in the isovector case.
Therefore, we carry out a similar analysis as for the isovector, taking the two-state analysis as our reference one.

In Fig.~\ref{fig:disc_B}, we show results for the disconnected ratios of the isoscalar, strange and charm contributions, for the B64 ensemble at $Q^2=0$.  We do not observe any time dependence within our uncertainties.  We therefore perform plateau fits, following two approaches:  i) we fit each source-sink time separation separately and probe convergence as we increase $t_s$ or ii) we perform a simultaneous fit to all available data for $t_s\geq t_s^{\text{low}}$, where  $t_s^{\text{low}}$ is the smallest value of $t_s$ where convergence is seen when fitting separately. In both cases, the fits are carried out using both even and odd source-sink time separations. In   Fig.~\ref{fig:disc_B}, we only show results for even source-sink time separations for better visibility. As can be seen in Fig.~\ref{fig:disc_B}, the results obtained from the fits performed separately for each $t_s$ are consistent in the $t_s$ range considered. They are also consistent with the results when we fit simultaneously for different $t_s^{\text{low}}$ values.  Results are similar for the C80, D96 and E112 ensembles and are thus not shown here. The selected reference value is taken from the simultaneous fit for $t_s^{\text{low}}\approx 0.6 \,\text{fm}$ for all ensembles. As for the B64 ensemble, we find final values that are consistent with zero.

\subsubsection{Finite momentum transfer}\label{sec:excited_state_finite}
Disconnected contributions become noisier as $Q^2$ increases and remain consistent with zero, as for the $Q^2=0$ case.
Thus, for our analysis at finite momentum transfer, we take into account only connected contributions.

We extract the generalised form factors (GFFs) $\tilde{A}_{20}(Q^2)$ and $\tilde{B}_{20}(Q^2)$ for both the isovector and isoscalar channels using the SVD method. In Figs.~\ref{fig:isovector_finite_B}, and \ref{fig:isoscalar_finite_B}, we present the results for the ratios from which  $\tilde{A}_{20}(Q^2)$, and $\tilde{B}_{20}(Q^2)$  are determined in the isovector and isoscalar channels, respectively. At finite momentum transfer, the ratio is no longer symmetric under $\tins\to t_s-\tins$, since the initial and final nucleons carry different momentum, and excited-state contamination can differ near the source and the sink. We first check that using an asymmetric $t_\text{cut}$ leaves the extracted matrix elements consistent. Given this agreement, we then use symmetric $t_\text{cut}\approx 0.2$~fm for all momentum transfers. Results are shown for four representative momentum transfers $Q^2=0.1145\,\gev^2, 0.2225\,\gev^2, 0.4227\,\gev^2, 0.5162\,\gev^2$ for  the B64 ensemble.  Results for the other three ensembles are similar and are shown in Appendix~\ref{app:B}.

The ratio for $\tilde{A}_{20}(Q^2)$ has a good signal-to-noise ratio and shows clear contamination from the excited state. We therefore follow the same procedure as for extracting $A_{20}(0)$ from the forward matrix element. Namely, we perform two-state simultaneous fits to the ratio over all $t_s\geq t_s^{\rm low}$, and compare with the two-state summation method. The two-state fit results are stable as $t_s^{\rm low}$ is increased and agree with the summation method. As for $Q^2=0$, we select as our reference value the two-state fit result at $t_s^{\rm low}\approx0.8$~fm for all four ensembles.

The ratios for $\tilde{B}_{20}(Q^2)$ are noisier and show no clear evidence of excited-state effects with the current statistical errors. Two-state fits are thus unable and cannot  constrain the  fit parameters. We therefore extract $\tilde{B}_{20}(Q^2)$ using plateau fits. For the plateau fits, we follow the same procedure as for the disconnected contributions at $Q^2=0$. Namely, we first fit each source-sink separation independently to probe the $t_s$ dependence, and then perform simultaneous plateau fits to all $t_s\geq t_s^{\rm low}$. The simultaneous fits converge for $t_s^{\rm low}\approx1.2$~fm and agree with those when each $t_s$ is fitted independently. We take the value from the simultaneous plateau fit for $t_s\geq t_s^{\rm low}\approx1.2$~fm as our reference value. We also perform a one-state summation fit as a cross-check. We find results that are compatible with the plateau fits.

\subsection{AIC Model Averaging}{\label{sec:model_average}}
In subsequent sections, when taking the continuum limit or removing residual cutoff effects in the renormalization functions, we will use different fit procedures. We will model the average over these different fitting procedures using the Akaike Information Criterion~\cite{Jay:2020jkz, Neil:2022joj} to take into account systematic errors due to the choice of the model. This will be done as follows:

For each candidate model $i$, we will assign a statistical weight $w_i$ defined by its $\chi^2$ and degrees of freedom $N_{\text{dof},i}$:
\begin{equation}
    \log(w_i) = -\frac{\chi_i^2}{2} + N_{\text{dof},i}.
\end{equation}
These weights will be normalized to determine the probability of each model, $p_i = w_i / \sum_j w_j$. 

If a specific model $i$ produces a central value $\bar{\mathcal{O}}_i$ and statistical error $\sigma_i$ for a quantity $\mathcal{O}$, the final model-averaged central value $\langle\mathcal{O}\rangle_{MA}$ and its total variance $\sigma^2_{MA}$ will be given by:
\begin{equation}
    \langle\mathcal{O}\rangle_{MA} = \sum_i p_i \bar{\mathcal{O}}_i, \quad\quad \sigma^2_{MA} = \sum_i p_i (\sigma_i^2 + \bar{\mathcal{O}}_i^2) - \langle\mathcal{O}\rangle_{MA}^2.
\end{equation}

\section{Renormalization}\label{sec:renormalization}
The matrix elements of the one-derivative axial vector operator $\mathcal{O}^{\mu\nu}_A$ are renormalized nonperturbatively in the RI$'$-MOM scheme~\cite{Martinelli:1994ty}, followed by a perturbative conversion to the $\overline{\rm MS}$ scheme at the reference scale $\bar{\mu} = 2$ GeV. We consider the flavor nonsinglet ($ns$) operators $\mathcal{O}^{\mu\nu}_{A, ns} \in \{(\mathcal{O}^{\mu\nu}_A)_{u-d}$, $(\mathcal{O}^{\mu\nu}_A)_{u+d-2s}$, $(\mathcal{O}^{\mu\nu}_A)_{u+d+s-3c}\}$, as well as the singlet ($s$) operators $\mathcal{O}^{\mu\nu}_{A, s} \equiv (\mathcal{O}^{\mu\nu}_A)_{u+d+s+c}$. Both types are renormalized multiplicatively~\cite{Bennett:1998sr,Blumlein:2021enk,Blumlein:2021ryt}. As in the unpolarized case~\cite{Gockeler:1996mu}, operators with $\mu = \nu$ and $\mu \neq \nu$ have distinct renormalization factors on the lattice, since they belong to different irreducible representations of the hypercubic group $H(4)$. Thus, in our analysis we compute four different renormalization factors $Z_{A, ns}^{\mu=\nu}$, $Z_{A, s}^{\mu=\nu}$, $Z_{A, ns}^{\mu\neq\nu}$, $Z_{A, s}^{\mu\neq\nu}$, corresponding to nonsinglet and singlet operators with $\mu=\nu$ and $\mu\neq\nu$ indices, respectively. We follow the procedure outlined in, e.g., Refs.~\cite{Alexandrou:2026nsl,Alexandrou:2026oks}.

\begin{table}[h!]
\centering
\caption{$N_f=4$ ensembles and their parameters used for the renormalization: $\beta=2N/g^2$, lattice volume $(L/a)^3\times(T/a)$, twisted-mass parameter $a\mu_{\rm sea}$, hopping parameter $\kappa$, and clover coefficient $c_{\rm SW}$.}
\renewcommand{\arraystretch}{1.15}
\setlength{\tabcolsep}{3pt}
\resizebox{\columnwidth}{!}{%
\begin{tabular}{c c c c c c}
\hline\hline
Ensemble & $\beta$ & $(L/a)^3 \times T/a$ & $a\mu_{\rm sea}$ & $\kappa$ & $c_{\rm SW}$ \\
\hline
cB4.060.24 & 1.778 & $24^3 \times 48$ & 0.0060 & 0.139305 & 1.6900 \\
cB4.075.24 & 1.778 & $24^3 \times 48$ & 0.0075 & 0.139308 & 1.6900 \\
cB4.088.24 & 1.778 & $24^3 \times 48$ & 0.0088 & 0.139310 & 1.6900 \\
cB4.100.24 & 1.778 & $24^3 \times 48$ & 0.0100 & 0.139312 & 1.6900 \\
cB4.115.24 & 1.778 & $24^3 \times 48$ & 0.0115 & 0.139315 & 1.6900 \\
\hline
cC4.050.32 & 1.836 & $32^3 \times 64$ & 0.0050 & 0.1386735 & 1.6452 \\
cC4.065.32 & 1.836 & $32^3 \times 64$ & 0.0065 & 0.1386740 & 1.6452 \\
cC4.080.32 & 1.836 & $32^3 \times 64$ & 0.0080 & 0.1386745 & 1.6452 \\
cC4.095.32 & 1.836 & $32^3 \times 64$ & 0.0095 & 0.1386760 & 1.6452 \\
\hline
cD4.040.48 & 1.900 & $48^3 \times 96$ & 0.0040 & 0.13793128 & 1.6112 \\
cD4.050.48 & 1.900 & $48^3 \times 96$ & 0.0050 & 0.13793128 & 1.6112 \\
cD4.065.48 & 1.900 & $48^3 \times 96$ & 0.0065 & 0.13793128 & 1.6112 \\
cD4.080.48 & 1.900 & $48^3 \times 96$ & 0.0080 & 0.13793128 & 1.6112 \\
\hline
cE4.035.48 & 1.960 & $48^3 \times 96$ & 0.0035 & 0.13738600 & 1.5792 \\
cE4.043.48 & 1.960 & $48^3 \times 96$ & 0.0043 & 0.13738600 & 1.5792 \\
cE4.056.48 & 1.960 & $48^3 \times 96$ & 0.0056 & 0.13738600 & 1.5792 \\
cE4.070.48 & 1.960 & $48^3 \times 96$ & 0.0070 & 0.13738600 & 1.5792 \\
\hline\hline
\end{tabular}%
}
\label{tab:Nf=4 ensembles}
\end{table}
 \begin{figure*}[!hbt]
\centering
\includegraphics[width=0.49\textwidth]{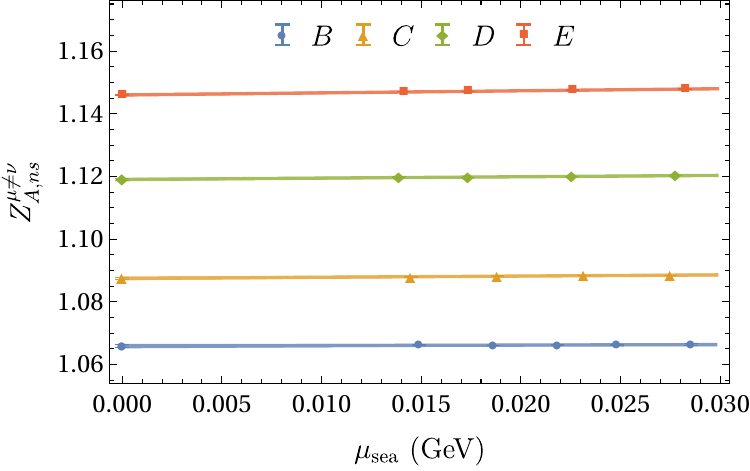} \,
\includegraphics[width=0.49\textwidth]{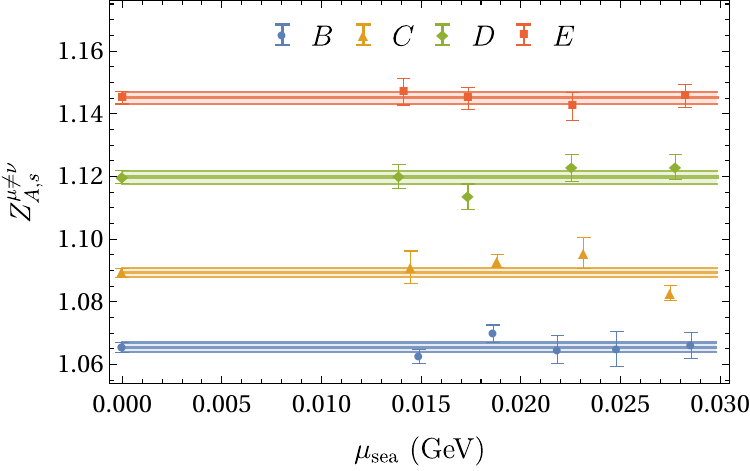} \\
\includegraphics[width=0.49\textwidth]{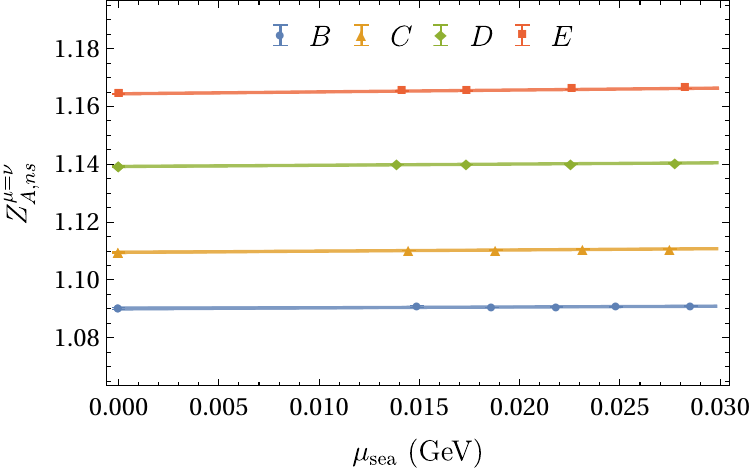} \,
\includegraphics[width=0.49\textwidth]{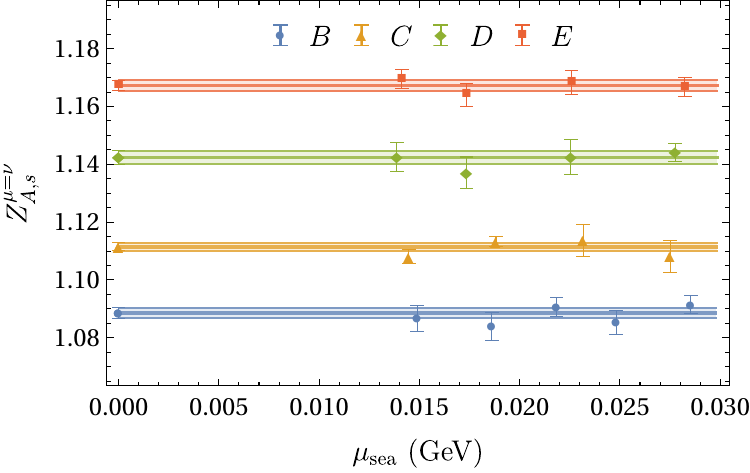}
    \caption{
    Results for the renormalization factors $Z_{A, ns}^{\mu\neq\nu}$ (top, left), $Z_{A, s}^{\mu\neq\nu}$ (top, right), $Z_{A, ns}^{\mu=\nu}$ (bottom, left), $Z_{A, s}^{\mu=\nu}$ (bottom, right) in the RI$'$-MOM scheme at the scale ${\mu_0}^2 \simeq 21$ GeV$^2$, as a function of $\mu_{\rm sea}$. Blue circles, yellow triangles, green diamonds and red squares show, respectively, results for the B, C, D and E gauge ensembles, accompanied by the same-colored band showing the chiral fits. Constant or linear fits in $\mu_{\rm sea}$ are employed, as explained in the text. The extrapolated values in the chiral limit are given at $\mu_{\rm sea} = 0$.}
    \label{fig:chiral_extr}
\end{figure*}
\begin{figure*}[!hbt]
\centering
\includegraphics[width=0.49\textwidth]{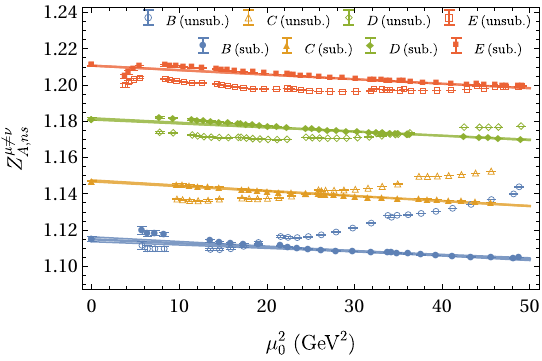} \,
\includegraphics[width=0.49\textwidth]{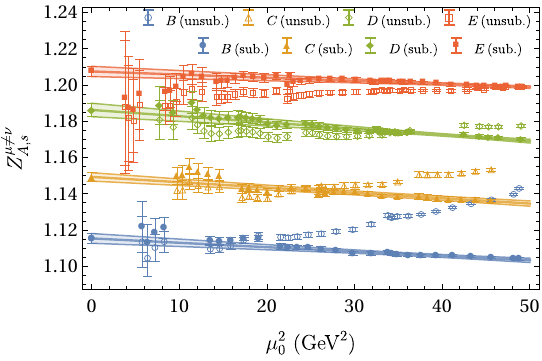} \\
\includegraphics[width=0.49\textwidth]{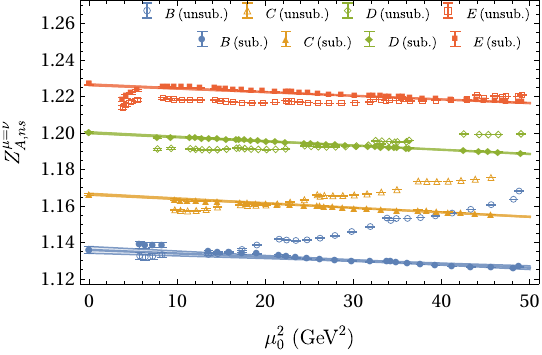} \,
\includegraphics[width=0.49\textwidth]{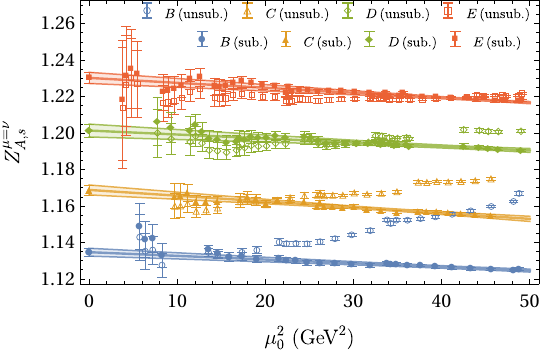} 
    \caption{Results for the renormalization factors $Z_{A, ns}^{\mu\neq\nu}$ (top, left), $Z_{A, s}^{\mu\neq\nu}$ (top, right), $Z_{A, ns}^{\mu=\nu}$ (bottom, left), $Z_{A, s}^{\mu=\nu}$ (bottom, right) in the $\overline{\rm MS}$ scheme at the scale $\bar{\mu} = 2$ GeV, as a function of $\mu_0^2$. Blue circles, yellow triangles, green diamonds and red squares show, respectively, results for the B, C, D and E gauge ensembles, accompanied by the same-colored band showing the AIC-average value. Open and filled markers correspond to results before (unsub.) and after (sub.) subtracting one-loop artifacts, respectively. A linear fit $c_0 + c_1 \mu_0^2$ is employed in the subtracted data and the extrapolated values $c_0$, for each ensemble, are given at $\mu_0^2 = 0$.}
    \label{fig:Zfactors}
\end{figure*}
The RI$'$-MOM scheme is defined on amputated vertex functions of the operators under study with external offshell quark states in Landau gauge,
\begin{equation}
    \Lambda^{\mu\nu}_{A, ns(s)} (p) = \frac{a^{12}}{V} \sum_{x,y,z} e^{-i p (x-y)} \langle q (x) \, \mathcal{O}^{\mu\nu}_{A, ns(s)} (z) \, \bar{q} (y) \rangle_{\rm amp.}. 
\end{equation}
Following our analysis for the unpolarized operators~\cite{Alexandrou:2026oks}, we impose the following conditions to extract the four renormalization factors,
\begin{align}
{(Z_{A, ns (s)}^{\mu \neq \nu})}^{{\rm RI}'} {(Z_q^{{\rm RI}'})}^{-1} \frac{1}{72} \sum_{\mu<\nu} {\rm Tr} [\Lambda_{A, ns(s)}^{\mu\nu} \, \mathcal{P}^{\mu\neq\nu}] \Big|_{p^2 = \mu_0^2} &= 1, \quad \ \ \\
{(Z_{A, ns(s)}^{\mu = \nu})}^{{\rm RI}'} {(Z_q^{{\rm RI}'})}^{-1} \frac{1}{48} \sum_{\mu} {\rm Tr} [\Lambda_{A, ns(s)}^{\mu\mu} \, \mathcal{P}^{\mu=\nu}] \Big|_{p^2 = \mu_0^2} &= 1,
\end{align}
where
\begin{align}
   \mathcal{P}^{\mu\neq\nu} &=  -i\,\frac{2 (\slashed{\tilde{p}}^\mu + \slashed{\tilde{p}}^\nu) - \slashed{\tilde{p}}}{\tilde{p}^\mu \tilde{p}^\nu} \gamma_5, \\
   \mathcal{P}^{\mu=\nu} &=  -i\,\frac{4\gamma^\mu}{3\tilde{p}^\mu} \gamma_5,
\end{align}
and $\tilde{p}^\mu \equiv \sin(a p^\mu)$, $\slashed{\tilde{p}}^\mu \equiv \gamma^\mu \tilde{p}^\mu$ (no sum), $\slashed{\tilde{p}} = \sum_\mu \slashed{\tilde{p}}^\mu$. $\tilde{p}^\mu$, and $\tilde{p}^\nu$ are nonzero. $\mu_0$ represents the RI$'$-MOM scale. $Z_q^{{\rm RI}'}$ is the renormalization factor of the quark field defined by~\cite{ExtendedTwistedMass:2021gbo}
\begin{equation}
     Z_q^{{\rm RI}'} = \frac{1}{12} \sum_{\mu} {\rm Tr} \left[S^{-1} (p) \cdot \frac{-i \ \gamma_\mu}{4 {\tilde{p}}_\mu}\right] \Big|_{p^2 = \mu_0^2},
\end{equation}
where $S(p)$ is the quark propagator in momentum space.  

The vertex function $\Lambda^{\mu\nu}_{A, ns(s)} (p)$ and quark propagator $S(p)$ are calculated using Landau gauge fixed momentum sources~\cite{Gockeler:1998ye}, which leads to high statistical accuracy using only 10-30 configurations. The singlet vertex function $\Lambda^{\mu\nu}_{A, s} (p)$ has an additional disconnected contribution, which is calculated using the stochastic methods described in Sec.~\ref{sec:disc3pt}.

We employ gauge ensembles specifically simulated for our renormalization program~\cite{Alexandrou:2024ozj} with $N_f=4$ mass-degenerate twisted-mass clover-improved fermions at the same four lattice spacings as the $N_f=2+1+1$ physical-point ensembles analyzed for the matrix elements. For each lattice spacing, we employ four or five ensembles of different twisted-mass parameters $\mu_{\rm sea}$, which are used to take the chiral limit. The simulation parameters for these ensembles are summarized in Table~\ref{tab:Nf=4 ensembles}. The dependence on $\mu_{\rm sea}$ is found to be mild, similar to the unpolarized case~\cite{ExtendedTwistedMass:2024kjf}. We perform the chiral extrapolation by implementing a constant or linear fit in $\mu_{\rm sea}$. A typical example is illustrated in Fig.~\ref{fig:chiral_extr} at $\mu_0^2 \simeq 21$ GeV$^2$, for the four renormalization factors. For the nonsinglet cases, a linear fit is employed, while for the singlet cases, the larger errors allow for a weighted average over $\mu_{\rm sea}$.

We consider 25-40 momenta in the range $5 \leq p^2 \leq 50$ GeV$^2$. To minimize rotational $O(4)$ breaking lattice effects, we choose momenta close to the body-diagonal direction by imposing $\sum_{\mu} p_\mu^4/(\sum_\mu p_\mu^2)^2 < 0.3$. Additionally, we improve our nonperturbative estimates by subtracting one-loop lattice artifacts from both $Z_q$ and $\Lambda^{\mu\nu}_{A, ns(s)}$. The artifacts are computed in lattice perturbation theory to all orders in the lattice spacing following the procedure described in, e.g., Ref.~\cite{ExtendedTwistedMass:2024kjf}.

After chiral extrapolation and artifact subtraction, the resulting renormalization factors are converted to the $\overline{\rm MS}$ scheme and evolved from $\mu_0$ to the reference scale $\bar{\mu} = 2$ GeV, using an intermediate Renormalization Group Invariant (RGI) scheme~\cite{Gockeler:2010yr} defined in continuum perturbation theory, 
\begin{align}
(Z_{A, ns(s)}^{\mu \neq \nu} (\bar{\mu}))^{\overline{\rm MS}} &= C_{AD}^{\overline{\rm MS}, {\rm RI}'} (\bar{\mu},\mu_0) \, (Z_{A, ns(s)}^{\mu \neq \nu} (\mu_0))^{{\rm RI}'}, \\
(Z_{A, ns(s)}^{\mu = \nu} (\bar{\mu}))^{\overline{\rm MS}} &= C_{AD}^{\overline{\rm MS}, {\rm RI}'} (\bar{\mu},\mu_0) \, (Z_{A, ns(s)}^{\mu = \nu} (\mu_0))^{{\rm RI}'},
     \label{eq:Conv}
\end{align}
where
\begin{equation}
C_{AD}^{\overline{\rm MS}, {\rm RI}'} (\bar{\mu},\mu_0) = \frac{\Delta Z_{AD}^{{\rm RGI}, {\rm RI}'} (\mu_0)}{\Delta Z_{AD}^{{\rm RGI}, \overline{\rm MS}}(\bar{\mu})}
\end{equation}
is independent of the $H(4)$ representations. The quantity $\Delta Z_{AD}^{{\rm RGI}, {\mathcal S}}(\mu)$ is defined in terms of the $\beta$-function and the anomalous dimension $\gamma^S_{AD}$ of the operator $\mathcal{O}^{\mu\nu}_A$ in the scheme $\mathcal{S}$, as follows
\begin{align}
    \Delta Z_{AD}^{{\rm RGI}, S}(\mu) =& \left(2 \beta_0 \, \frac{(g^S (\mu))^2}{16 \pi^2}\right)^{-\gamma_{AD,0}/(2 \beta_0)} \, \times \nonumber \\
    & \exp \left[ \int_0^{g^S(\mu)} dg' \left(\frac{\gamma^S_{AD} (g')}{\beta^S (g')} + \frac{\gamma_{AD,0}}{\beta_0 \, g'}\right) \right],
\end{align}
where $\beta_0$ and $\gamma_{AD,0}$ are the leading-order terms in the perturbative expansion of $\beta^S$ and $\gamma^S_{AD}$ over the coupling constant $g^S(\mu)$. The nonsinglet anomalous dimension coincides with that of vector one-derivative operator $\gamma^S_{qq}$ given in Refs.~\cite{Gracey:2003mr,Alexandrou:2026oks} up to four loops. Also, the singlet anomalous dimension coincides with the nonsinglet one, since there are no pure singlet contributions~\cite{Blumlein:2021ryt}. 

To eliminate any residual dependence on the initial RI$'$-MOM scale $\mu_0$ resulting from discretization or other systematic effects, we perform  a linear fit in $\mu_0^2$. We employ several fit ranges within $12 \leq \mu_0^2 \leq 40$ GeV$^2$. The extrapolated values at $\mu_0 = 0$ from all fits are combined using model averaging based on  AIC~\cite{Jay:2020jkz}. Momenta with $\mu_0^2 < 12$ GeV$^2$ are excluded from the analysis, as they suffer from significant hadronic contamination and the perturbative evolution is not reliable in this low-momentum region. Fig.~\ref{fig:Zfactors} displays the extrapolation to $\mu_0 \rightarrow 0$ for all renormalization factors. The plots contain data with and without subtracting one-loop artifacts in order to illustrate the benefit of our subtraction method. We find that the subtraction procedure improves significantly the data, especially for the larger lattice spacings, leading to a smaller slope and thus to smaller dependence on the initial scale.

The final values for the four renormalization factors in the $\overline{\rm MS}$ scheme at 2 GeV and for each lattice-spacing ensemble, are provided in Table~\ref{tab:Zfactors}.
\begin{table}[!ht]
\begin{center}
 \caption{Renormalization factors in the $\overline{\rm MS}$ scheme at 2 GeV for the B, C, D and E ensembles. The numbers in parentheses are the total errors, obtained by adding the statistical and systematic uncertainties in quadrature. The systematic uncertainty is determined from the AIC procedure.}
  \begin{tabular}{lllll}
  \hline
  \hline
\ & \qquad B & \qquad C & \qquad D & \qquad E \\
\hline
\ $Z_{A, ns}^{\mu\neq\nu}$ & \ 1.1149(13) \ & \ 1.1471(5)\ & \ 1.1813(6) \ & \ 1.2107(2) \\
\ $Z_{A, ns}^{\mu=\nu}$ & \ 1.1359(19) \ & \ 1.1665(5) \ & \ 1.2002(5)\ & \ 1.2265(4) \\
\ $Z_{A, s}^{\mu\neq\nu}$ & \ 1.1154(27) \ & \ 1.1493(23) \ & \ 1.1862(37)\ & \ 1.2075(28) \\
\ $Z_{A, s}^{\mu=\nu}$ & \ 1.1347(21) \ & \ 1.1688(27) \ & \ 1.2014(35) \ & \ 1.2303(30) \\
\hline
\hline
  \end{tabular}
  \label{tab:Zfactors}
  \end{center}
\end{table}


\section{Continuum extrapolation}\label{sec:results}
\subsection{Zero Momentum Transfer} \label{sec:zero_momentum_transfer} 

\begin{figure}[!ht]
    \centering

    \includegraphics[width=0.98\linewidth]{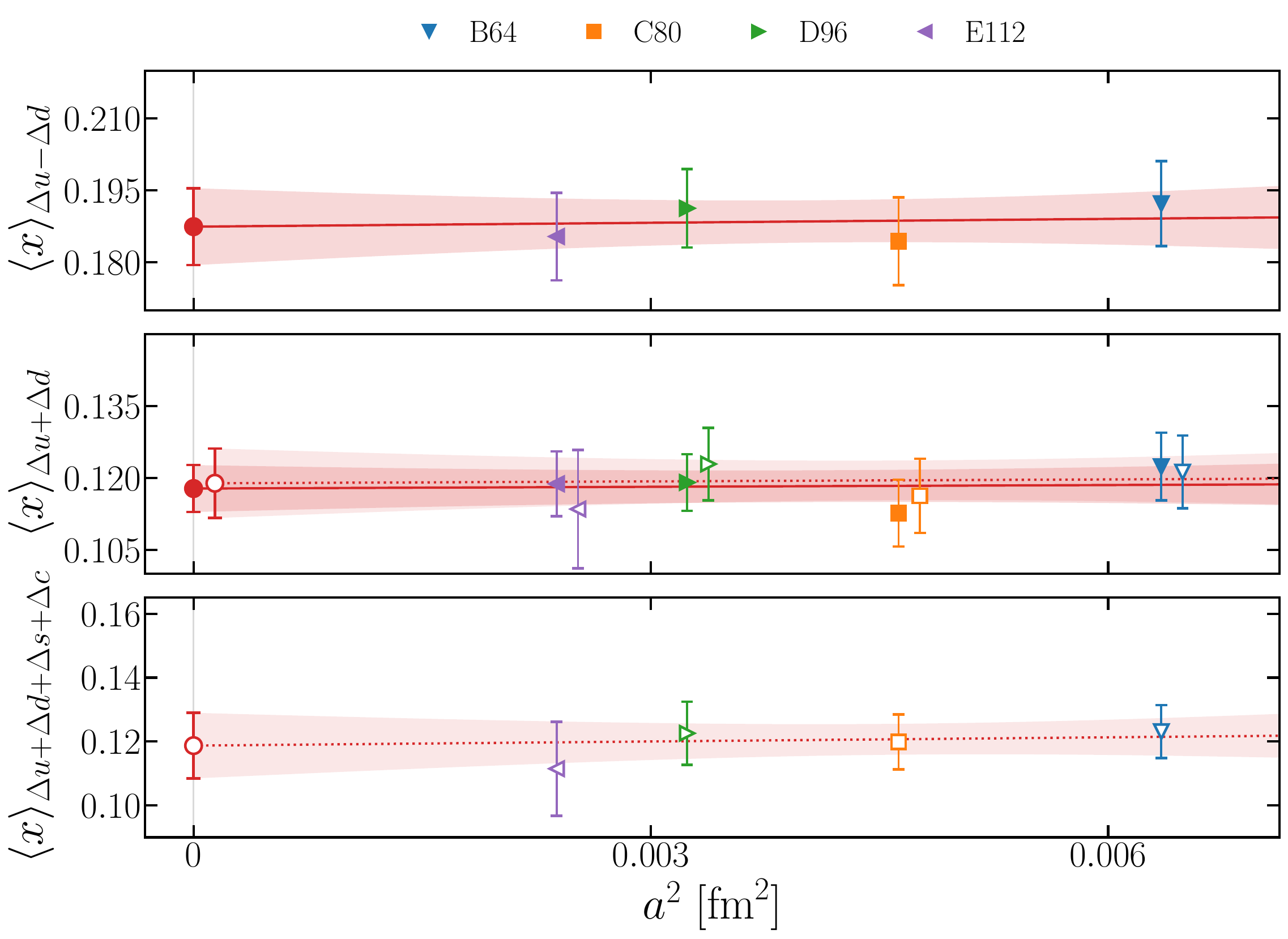}
    \vspace{0.4cm}

    \includegraphics[width=0.98\linewidth]{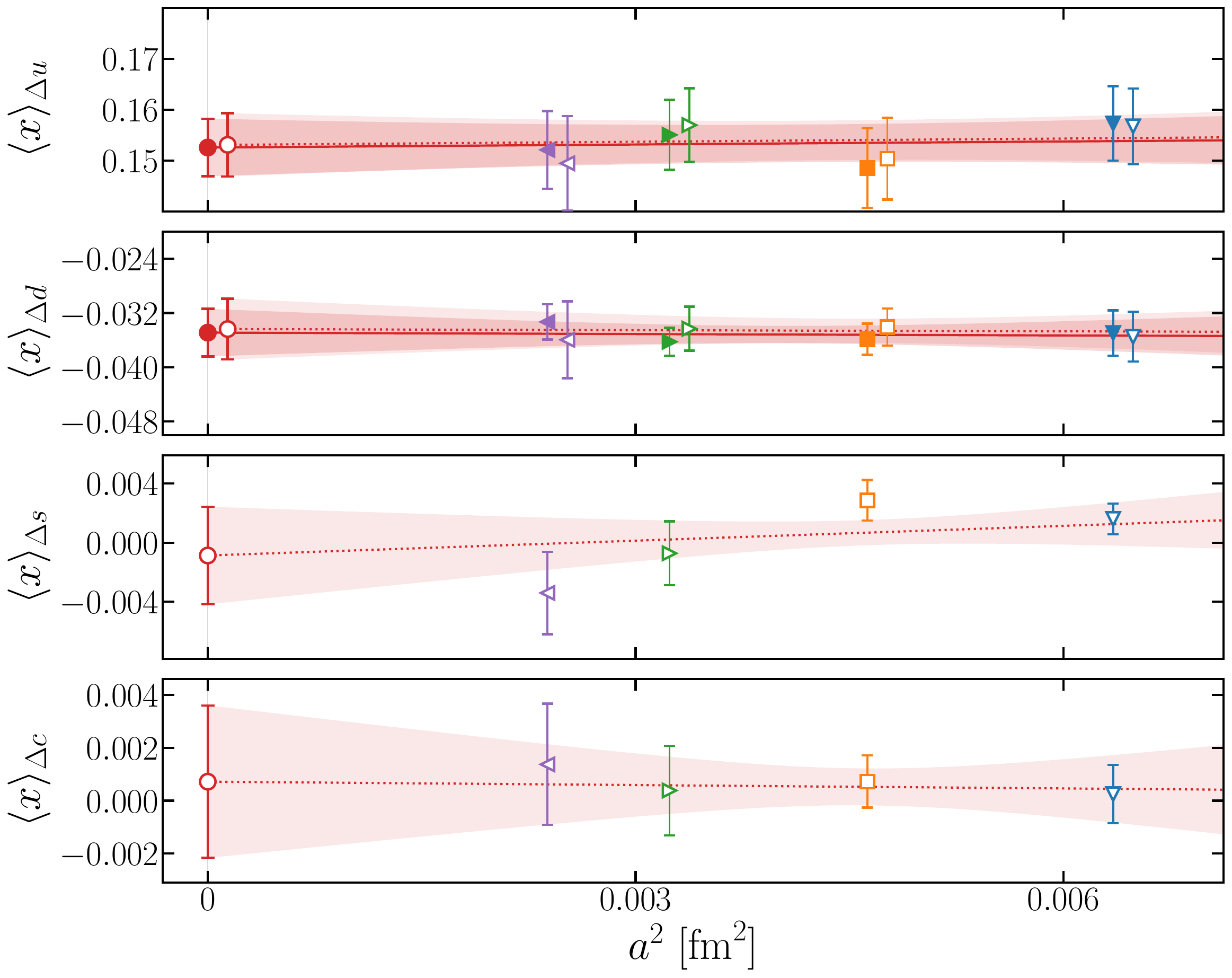}

    \caption{From top to bottom, we show results for the isovector, isoscalar, singlet, up, down, strange and charm helicity moments, respectively.  Results for the B64, C80, D96 and E112 ensembles are represented by blue downward triangles, orange squares, green rightward triangles, and purple leftward triangles, respectively. Filled symbols show only connected contributions, and open symbols include the disconnected contributions. Continuum results are obtained by AIC model-averaging of the linear and constant fits. The filled (open) red circles show the continuum limit when disconnected contributions are excluded (included).}
    \label{fig:combined_conn}
\end{figure}

Using the renormalization factors of Table~\ref{tab:Zfactors}, we convert the bare moments to the $\overline{\mathrm{MS}}$ scheme at $\mu=2$~GeV. We renormalize the nonsinglet combinations $u-d$, $u+d-2s$, and $u+d+s-3c$ with $Z_{\rm ns}$ and the singlet combination $u+d+s+c$ with $Z_{\rm s}$. The renormalized moments of the light isoscalar combination $u+d$ and of the individual quark flavors are then obtained as linear combinations of the renormalized singlet and nonsinglet moments. We take the continuum limit separately for each flavor combination and for each individual quark flavor. Since the disconnected strange and charm contributions are consistent with zero, the octet and 15-plet combinations $u+d-2s$ and $u+d+s-3c$ are compatible with $u+d$ within uncertainties. We therefore show only $u-d$, $u+d$, and $u+d+s+c$, together with the individual quark flavors, in Fig.~\ref{fig:combined_conn}.

For each quantity, we perform two continuum extrapolations including all four ensembles. Namely, we perform a fit linear in $a^2$, which accounts for leading cutoff effects. If cutoff effects are mild, resulting in a slope consistent with zero, we also allow for a constant fit. The results per ensemble are shown in Fig.~\ref{fig:combined_conn}, and indeed show mild cutoff effects, which justifies a constant fit. We combine the linear in $a^2$ and constant fits using the Akaike information criterion described in Sec.~\ref{sec:model_average}. The resulting continuum values are shown in  Fig.~\ref{fig:combined_conn}, where we also show the results when only the connected contributions are kept. As can be seen, including the disconnected contributions increases the uncertainties, while the central values remain unchanged.

\subsection{Finite Momentum Transfer}\label{sec:finite_momentum_transfer}

\begin{figure}[t]
    \centering

    \includegraphics[width=0.49\textwidth]{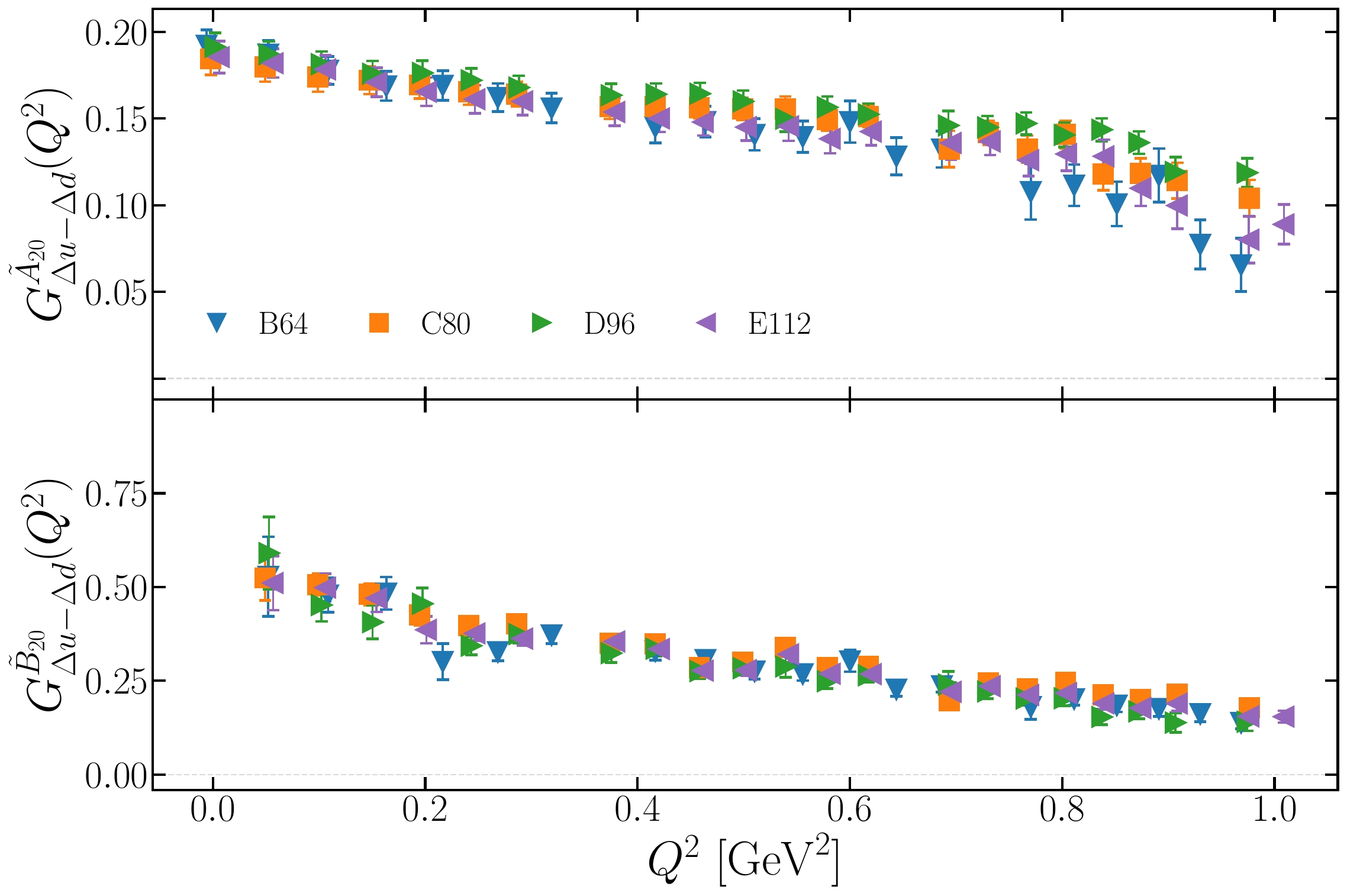}
    \vspace{0.3cm}
    \includegraphics[width=0.49\textwidth]{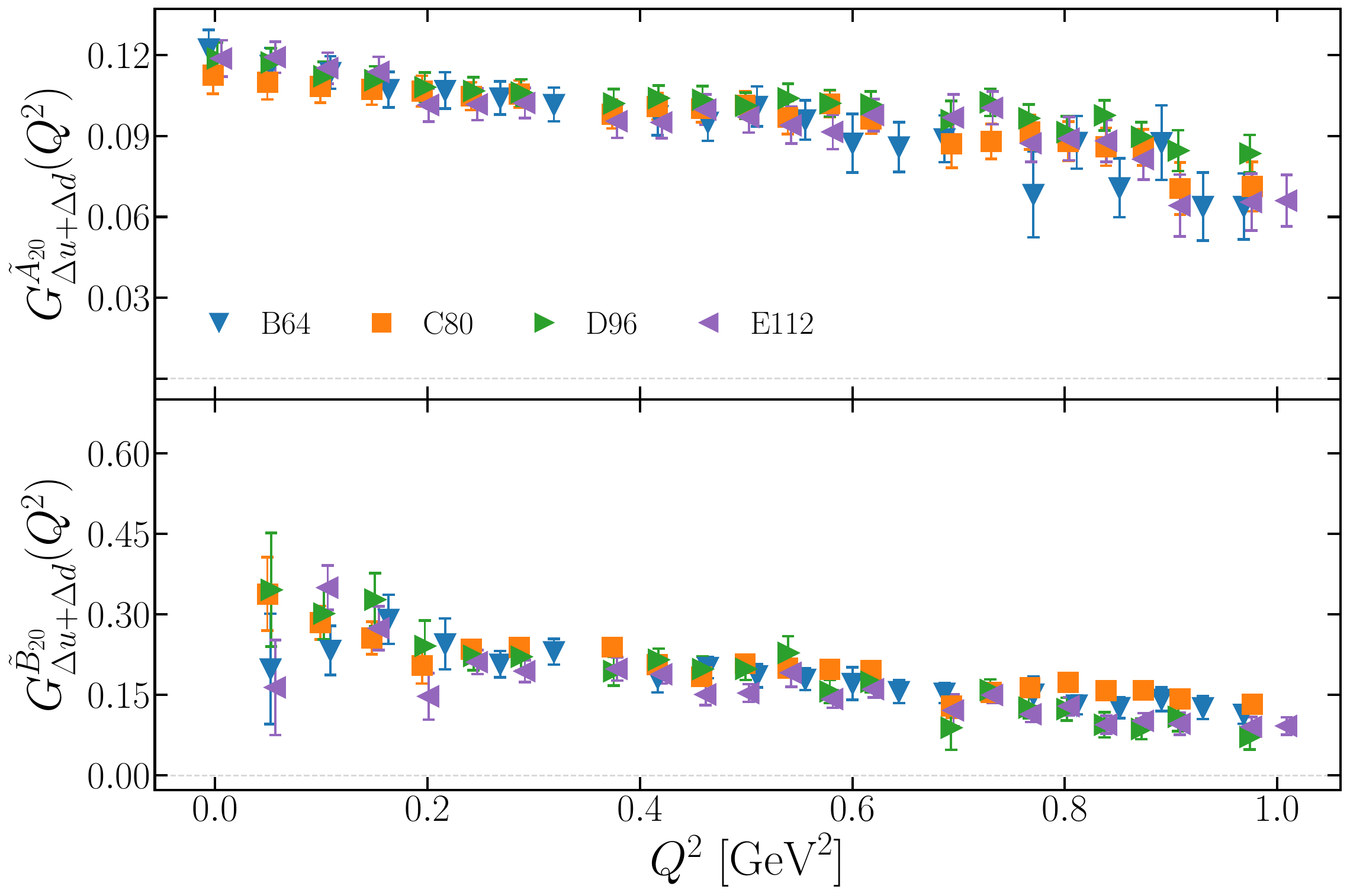}
    \caption{Results for the isovector (top two panels) and isoscalar (lower two panels) $\tilde{A}_{20}(Q^2)$ and $\tilde{B}_{20}(Q^2)$ GFFs as a function of $Q^2$. Each ensemble is denoted by the same color and symbol used in Fig.~\ref{fig:combined_conn}.}
    \label{fig:Q2_func}
\end{figure}
In Fig.~\ref{fig:Q2_func} we show results for  the renormalized connected GFFs as a function of $Q^2$ for the isovector and isoscalar channels.
We analyze the $Q^2-$dependence of the extracted GFFs, $\Tilde{A}_{20}(Q^2)$, and $\Tilde{B}_{20}(Q^2)$, using both the standard dipole fitting form and the model-independent $z-$expansion~\cite{Hill:2010yb}. To perform the continuum extrapolation $a^2\rightarrow0$, we follow two approaches for each fitting Ansatz. In the \textit{two-step approach}, we perform the $ Q^2$-dependence fits to each ensemble separately, and subsequently take the continuum limit of the fitted parameters. In the \textit{one-step approach}, we perform a simultaneous global fit across all ensembles by either introducing an $ a^2$-dependent term to incorporate the cutoff effects or with no $a^2$-dependent term,  if cutoff effects are mild. In both approaches, we perform model averaging over the linear in \(a^2\) and constant continuum extrapolation models using the Akaike information criterion, as described in Sec.~\ref{sec:model_average}. In both approaches, the fits to $\tilde{A}_{20}(Q^2)$ take into account the correlations at different $Q^2$ within each ensemble, using the covariance matrix estimated via jackknife resampling. For $\tilde{B}_{20}(Q^2)$, we perform uncorrelated fits since, with noisier data, the covariance matrix becomes ill-defined and the resulting fits show instabilities. 

\subsubsection{Dipole fit} 

The dipole form is given by
\begin{equation}    
    G(Q^2)=\frac{G(0)}{\left(1+\frac{Q^2}{M^2}\right)^2},    
    \label{eq:dipole}
\end{equation}where $G(0)$ and the dipole mass $M$ are fit parameters, and the radius is given by $\langle r^2\rangle=12/M^2$. While $\tilde{A}_{20}(0)$ can also be extracted directly from the forward matrix element, $\tilde{B}_{20}(0)$ is not accessible at $Q^2=0$ and is obtained by extrapolation.

For the one-step approach, we introduce $ a^2$-dependent terms in the fitting parameters  $G(0)$ and $\langle r^2\rangle$ to incorporate cut-off effects. 
\begin{equation}
    G(0,a^2) = G(0,0)+c_0a^2; \quad \langle r^2 \rangle(a^2) = \langle r^2 \rangle_0 + c_1 a^2
    \label{eq:cut-off}
\end{equation}
Substituting  into Eq.~(\ref{eq:dipole}) and keeping terms up to $\mathcal{O}(a^2)$, we obtain,

\begin{equation}
    G(Q^2,a^2) = \frac{G(0,0)}{D_0^2(Q^2)} + a^2\left[\frac{c_0}{D_0^2(Q^2)} - \frac{G(0,0)\,c_1\,Q^2}{6\,D_0^3(Q^2)}\right],
    \label{eq:dipole_a2}
\end{equation}
where, $D_0(Q^2) = 1+\frac{Q^2}{12}\langle r^2\rangle_0$.
The forward matrix element and the radius in the continuum limit are given by the fit parameters $G(0,0)$ and $\langle r^2\rangle_0$.

\begin{table}[t]
  \caption{Continuum results of the dipole parameters $G(0)$ and $\langle r^2\rangle$ with fitting with $Q^2_{\max}=0.6$ and $0.8~\text{GeV}^2$, using the two-step (upper part) and one-step (lower part) procedures. The GFFs entering the fits are extracted from two-state fits for $\tilde{A}_{20}(Q^2)$ and from simultaneous plateau fits for $\tilde{B}_{20}(Q^2)$. For each $Q^2_{\max}$, the $\chi^2/\text{dof}$ of the linear-in-$a^2$ and constant fits are given separately. For the two-step procedure, $\chi^2/\text{dof}$ refers to the continuum extrapolation of the fit parameters.}
  \label{tab:qcut_syst_dipole}
  \begin{ruledtabular}
  \begin{tabular}{llcccc}
  GFF & $Q^2_{\max}$ & $G(0,0)$ & $\langle r^2\rangle_0$ & \multicolumn{2}{c}{$\chi^2/\text{dof}$}\\
  \cline{5-6}
   & [GeV$^2$] &  & [fm$^2$] & linear & constant\\
  \hline
  \multicolumn{6}{c}{\rule{0pt}{2.6ex}\textit{two-step}}\\
  \hline
  \multirow{2}{*}{${\tilde{A}_{20}:\Delta u-\Delta d}$} & \rule{0pt}{2.8ex}0.60 & 0.1878(75) & 0.095(17) & 0.37 & 0.28\\
   & 0.80 & 0.1887(75) & 0.092(19) & 0.13 & 0.12\\
  \multirow{2}{*}{${\tilde{B}_{20}:\Delta u-\Delta d}$} & \rule{0pt}{2.8ex}0.60 & 0.548(39) & 0.345(51) & 0.29 & 0.20\\
   & 0.80 & 0.550(37) & 0.346(44) & 0.27 & 0.21\\
  \multirow{2}{*}{${\tilde{A}_{20}:\Delta u+\Delta d}$} & \rule{0pt}{2.8ex}0.60 & 0.1197(56) & 0.082(23) & 0.67 & 0.49\\
   & 0.80 & 0.1221(57) & 0.077(20) & 0.79 & 0.60\\
  \multirow{2}{*}{${\tilde{B}_{20}:\Delta u+\Delta d}$} & \rule{0pt}{2.8ex}0.60 & 0.310(49) & 0.33(15) & 0.06 & 0.18\\
   & 0.80 & 0.310(38) & 0.31(10) & 0.31 & 0.24\\
  \hline
  \multicolumn{6}{c}{\rule{0pt}{2.6ex}\textit{one-step}}\\
  \hline
  \multirow{2}{*}{${\tilde{A}_{20}:\Delta u-\Delta d}$} & \rule{0pt}{2.8ex}0.60 & 0.1896(62) & 0.1007(75) & 0.49 & 0.48\\
   & 0.80 & 0.1903(63) & 0.1008(76) & 0.46 & 0.46\\
  \multirow{2}{*}{${\tilde{B}_{20}:\Delta u-\Delta d}$} & \rule{0pt}{2.8ex}0.60 & 0.547(40) & 0.341(50) & 1.49 & 1.46\\
   & 0.80 & 0.549(40) & 0.345(45) & 1.43 & 1.42\\
  \multirow{2}{*}{${\tilde{A}_{20}:\Delta u+\Delta d}$} & \rule{0pt}{2.8ex}0.60 & 0.1193(43) & 0.081(11) & 0.67 & 0.65\\
   & 0.80 & 0.1213(45) & 0.079(15) & 0.73 & 0.71\\
  \multirow{2}{*}{${\tilde{B}_{20}:\Delta u+\Delta d}$} & \rule{0pt}{2.8ex}0.60 & 0.268(38) & 0.246(44) & 1.12 & 1.23\\
   & 0.80 & 0.266(38) & 0.273(35) & 1.11 & 1.26\\
  \end{tabular}
  \end{ruledtabular}
\end{table}

For each GFF, we carry out the fits for the one-step and two-step approaches using two values of the largest momentum transfer $Q^2_{\text{max}}$ included in the fit, namely we take $Q^2_\text{max}=0.6$ and $0.8\gev^2$. In Table~\ref{tab:qcut_syst_dipole}, we summarize the results for $G(0,0)$ and $\langle r^2\rangle_0$ from the continuum extrapolations following the one-step and two-step approaches for each $Q^2_{\text{max}}$, including the reduced chi-squared of the linear and constant fits.

\begin{figure}[!ht]
    \centering

    \includegraphics[width=0.49\textwidth]{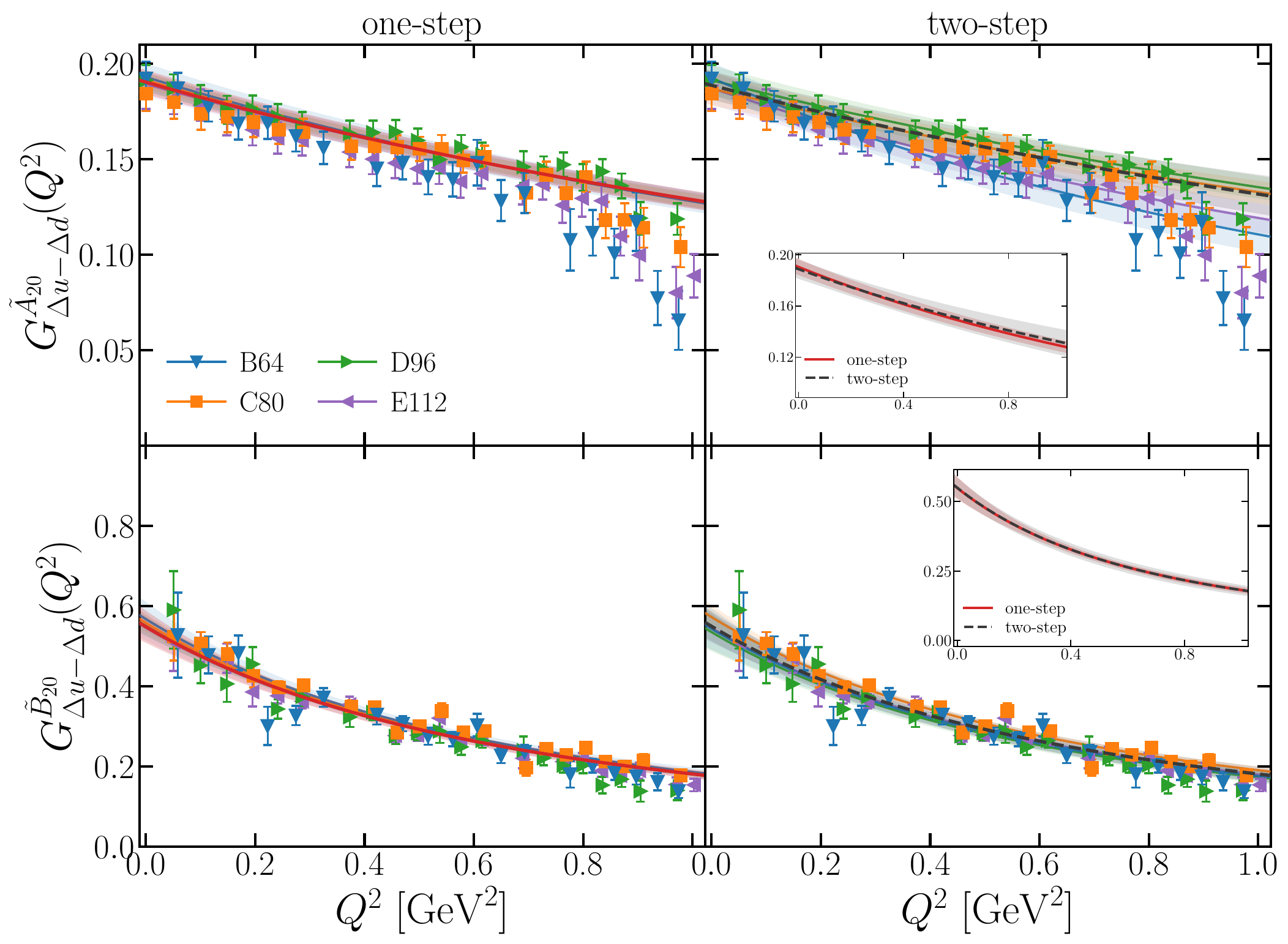}
    \vspace{0.3cm}
    \includegraphics[width=0.49\textwidth]{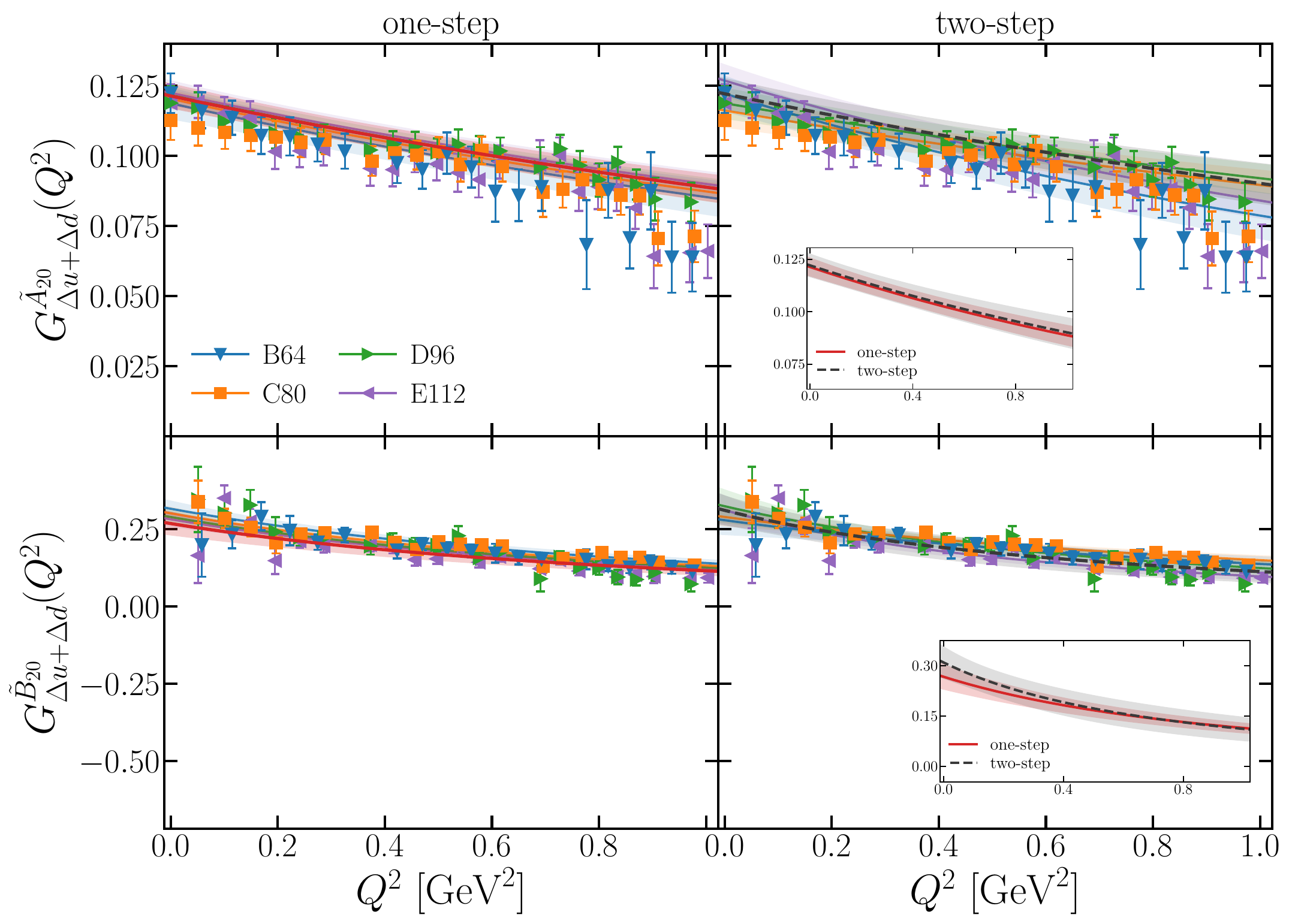}
    \caption{Top two panels: Dipole fits to the isovector GFFs $\tilde{A}_{20}(Q^2)$ (first row) and $\tilde{B}_{20}(Q^2)$ (second row) using the one-step (first column) and two-step (second column) approaches. The blue, orange, green and purple curves and bands show the fits for the B64, C80, D96, and E112 ensembles, respectively. The red and grey curves and bands show the continuum limit obtained from the one-step and two-step approaches, respectively. The insets compare the continuum results of the two approaches. Bottom two panels: Same as top, but for the isoscalar GFFs.}
    \label{fig:dipole_fit}
\end{figure}

In Fig.~\ref{fig:dipole_fit}, we compare the dipole fits obtained from the one- and two-step approaches. In the continuum limit, the $Q^2$-dependence from the one- and two-step approaches yields consistent results. The one-step approach has smaller uncertainties due to the global fit to all ensembles. The fits to each ensemble,
from both approaches, are shown separately together with the data in
Appendix~\ref{app:D}.

In Figs.~\ref{fig:comparsion_method_dipole} and \ref{fig:comparsion_radius_dipole}, we compare the results for $G(0)$ and $\langle r^2\rangle$ obtained from the one- and two-step fitting approaches for each ensemble and in the continuum limit. Both approaches yield consistent results. 

\begin{figure}[!ht]
    \centering
    \includegraphics[width=\linewidth]{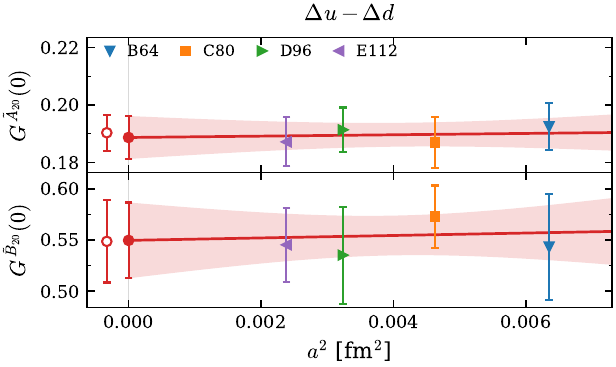}
    \vspace{0.3cm}
    \includegraphics[width=\linewidth]{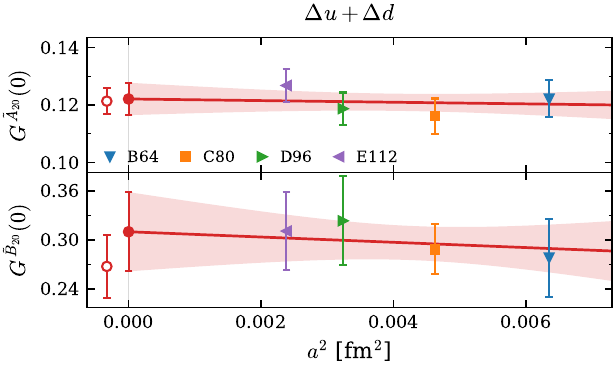}
    \caption{Top: Continuum extrapolation of $G(0)$ when fits are done with $Q^2_\text{max}=0.8\,\gev^2$ in the isovector channel. The data points are obtained using dipole fits to the B64 (blue downward-pointing triangle), C80 (orange square), D96 (green rightward-pointing triangle), and E112 (purple leftward-pointing triangle) ensembles. The continuum extrapolation is shown by the red band, yielding the two-step approach result at $a^2=0$ (red filled circle). The results from the one-step approach are shown $a^2=0$ as open symbols slightly shifted horizontally for clarity. Bottom: Same as the top, but for the isoscalar channel with only connected contributions at $Q^2_\text{max}=0.8, 0.6 \gev^2$ for $\tilde{A}_{20}$, and $\tilde{B}_{20}$ respectively.}
    \label{fig:comparsion_method_dipole}
\end{figure}

\begin{figure}[!ht]
    \centering
    \includegraphics[width=\linewidth]{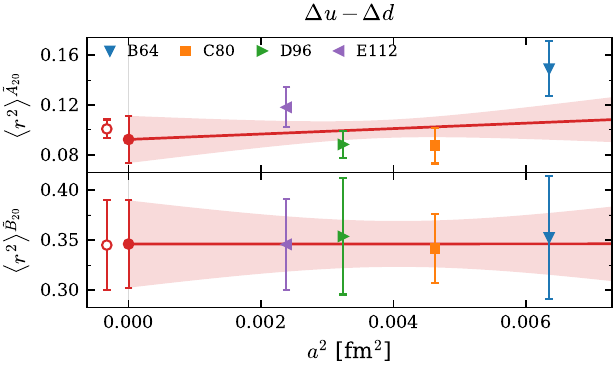}
    \vspace{0.3cm}
    \includegraphics[width=\linewidth]{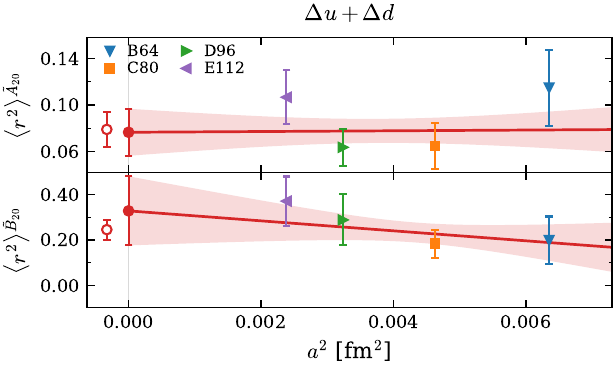}
    \caption{Top: Continuum extrapolation of $\langle r^2\rangle$ when fits are done using $Q^2_\text{max}=0.8\,\gev^2$ in the isovector channel using the  dipole Ansatz. The notation is the same as in Fig.~\ref{fig:comparsion_method_dipole}. Bottom: Same as top but for the isoscalar with $Q^2_{\rm{max}}=0.6 \gev^2$ for isoscalar $\tilde{B}_{20}$.}
    \label{fig:comparsion_radius_dipole}
\end{figure}

\subsubsection{\texorpdfstring{$z-$}{z}expansion}
The model independent $z-$expansion is given by~\cite{Hill:2010yb}
\begin{equation}
    G(Q^2) = \sum_{k=0}^{k_{\text{max}}}a_k z^k(Q^2),
\end{equation}
where $a_k$ are the fitting parameters and $z(Q^2)$ is defined as
\begin{equation}
    z(Q^2) = \frac{\sqrt{\tcut+Q^2}-\sqrt{\tcut +t_0}}{\sqrt{\tcut+Q^2}+\sqrt{\tcut +t_0}},
\end{equation}
where $t_{\rm cut}$ is the lowest multi-pion production threshold allowed by the quantum numbers of the operator, namely $t_{\rm cut}=(4m_\pi)^2$ for the isovector and $(3m_\pi)^2$ for the isoscalar channel. The parameter $t_0$ can be chosen arbitrarily from $\left(-\tcut, \infty\right)$. We set $t_0=0$ for simplicity. $a_0$ and the slope at $Q^2=0$ of the $z-$expansion correspond  to the dipole fit parameters $G(0)$ and the dipole mass $M$  via 
\begin{equation}
    G(0) = a_0, \quad M = \sqrt{-\frac{8a_0\tcut}{a_1}}.
\end{equation}
These relations allow us to compare the results of the two fitting Ans\"atze. 

As in the dipole analysis, we implement the one-step approach by introducing an $a^2$ dependence in the coefficients. The $a^2$-dependent coefficients are given as
\begin{equation}
    a_k(a^2) = a_{k,0} +a^2 a_{k,2}
    \label{eq:cont_zexp}
\end{equation}
with the $z-$expansion given by
\begin{equation}
    G(Q^2,a^2) = \sum_{k=0}^{k_{\text{max}}}a_k(a^2)z^k(Q^2)
    \label{eq:dipole-to-z}
\end{equation}
Since the GFFs vanish as $Q^2\to\infty$, which corresponds to $z\to1$, we impose the constraint $\sum_{k=0}^{k_{\max}} a_k = 0$ by fixing the highest-order coefficient to
\begin{equation}
    a_{k_{\text{max}}} = -\sum_{k=0}^{k_{\text{max}}-1} a_k.
    \label{eq:sum_rule}
\end{equation}
Thus the fit is performed over only $k_\text{max}$ free parameters with the $a_{k_{\text{max}}}$  being fixed from the sum rule of Eq.~(\ref{eq:sum_rule}). We apply Gaussian priors to constrain the higher-order coefficients of the $z-$expansion. Since $a_0$ and $a_1$ relate directly to the value and the slope at $Q^2=0$, they remain unconstrained. The higher-order coefficients $(k\geq2)$ are weakly constrained by our limited $Q^2\leq 1$ range, but are bounded by analyticity~\cite{Hill:2010yb}. We impose these bounds through zero-centred Gaussian priors~\cite{Meyer:2016oeg,Alexandrou:2023qbg} with width decreasing as $1/k$, and wider prior widths for the cutoff term $a_{k,2}$ so that cutoff effects are not artificially suppressed. This ensures the convergence of the $z-$expansion and suppresses any unphysical oscillations. Specifically, we use the following Gaussian priors:
\begin{equation}
    a_{k,0}\thicksim \mathcal{N} (0,w/k), \quad a_{k,2}\thicksim \mathcal{N}(0,20w/k), \quad \text{for}\, k\geq 2,
\end{equation}
where $w\leq5$ is the prior width, and $a_{k,0}$, and $a_{k,2}$ are defined in Eq.~(\ref{eq:cont_zexp}). We vary the width $w$ along with $k_\text{max}$.

\begin{figure}
    \centering
    \includegraphics[width=\linewidth]{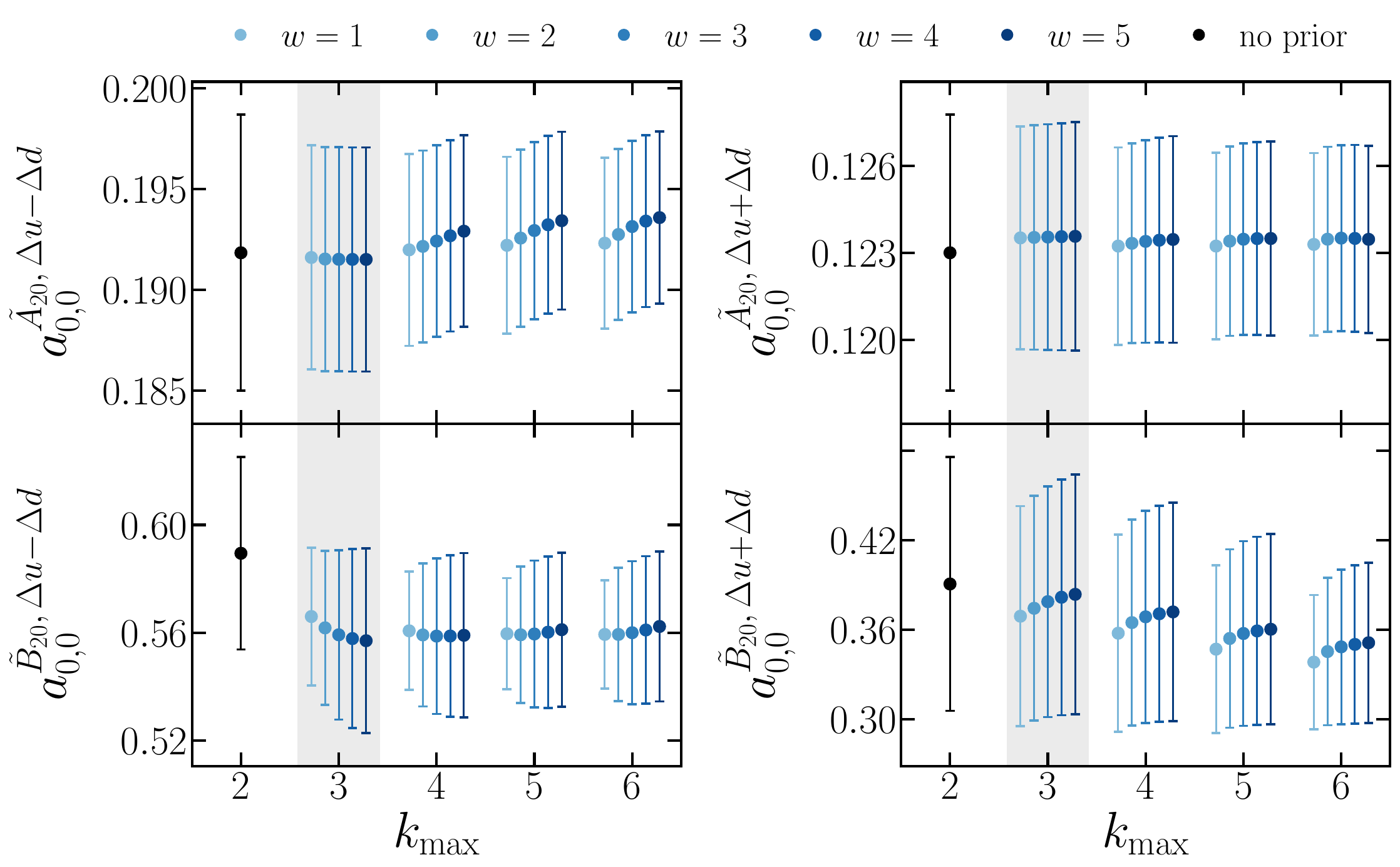}
    \caption{Convergence of $a_{0,0}$ from the one-step $z$-expansion fits as a function of $k_{\max}$. For each $k_{\max}\geq3$, the blue points show the results for the prior widths $w=1,\ldots,5$, with lighter shades for smaller $w$. For $k_{\max}=2$, no priors are applied.}
    \label{fig:convergence_zexp}
\end{figure}

\begin{figure}[!ht]
    \centering
    \includegraphics[width=\linewidth]{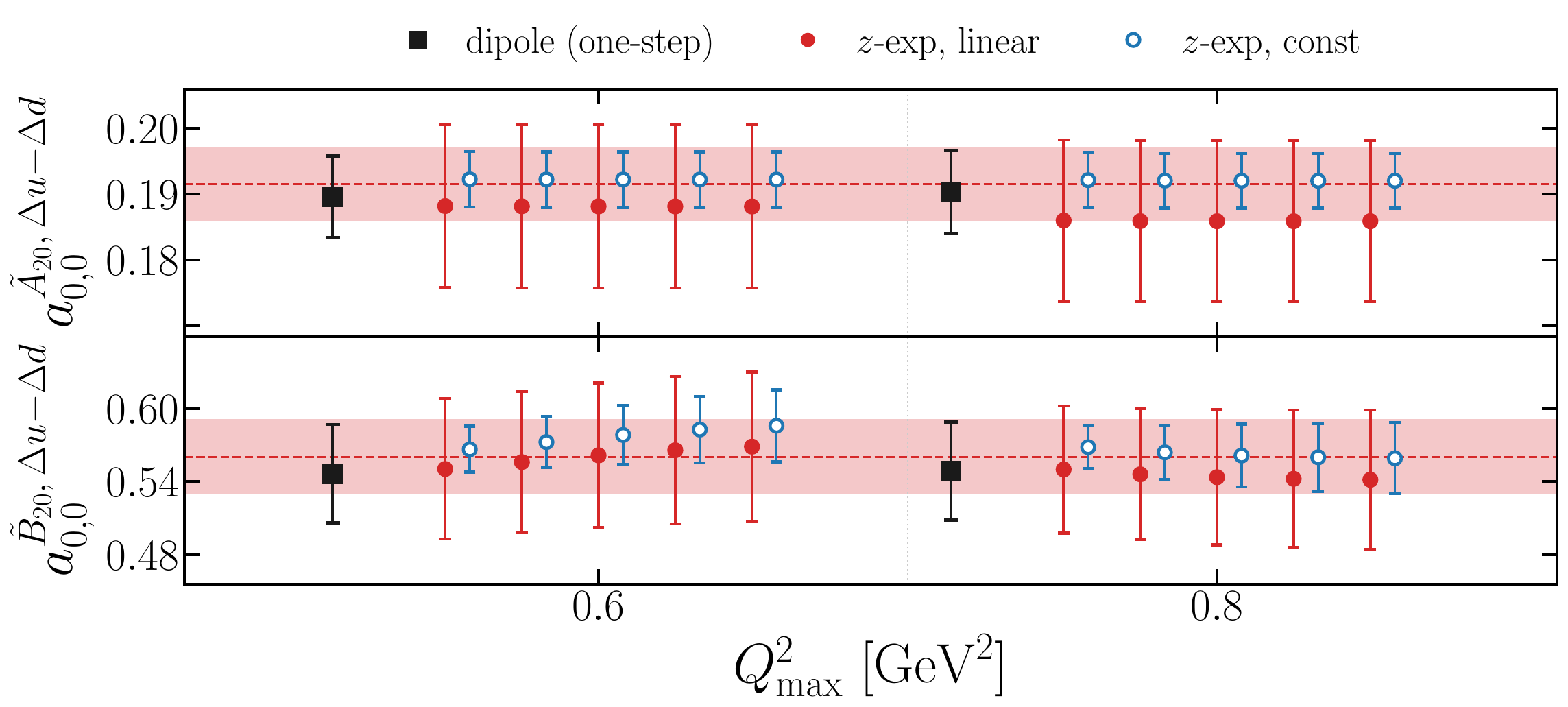}
    \vspace{0.3cm}
    \includegraphics[width=\linewidth]{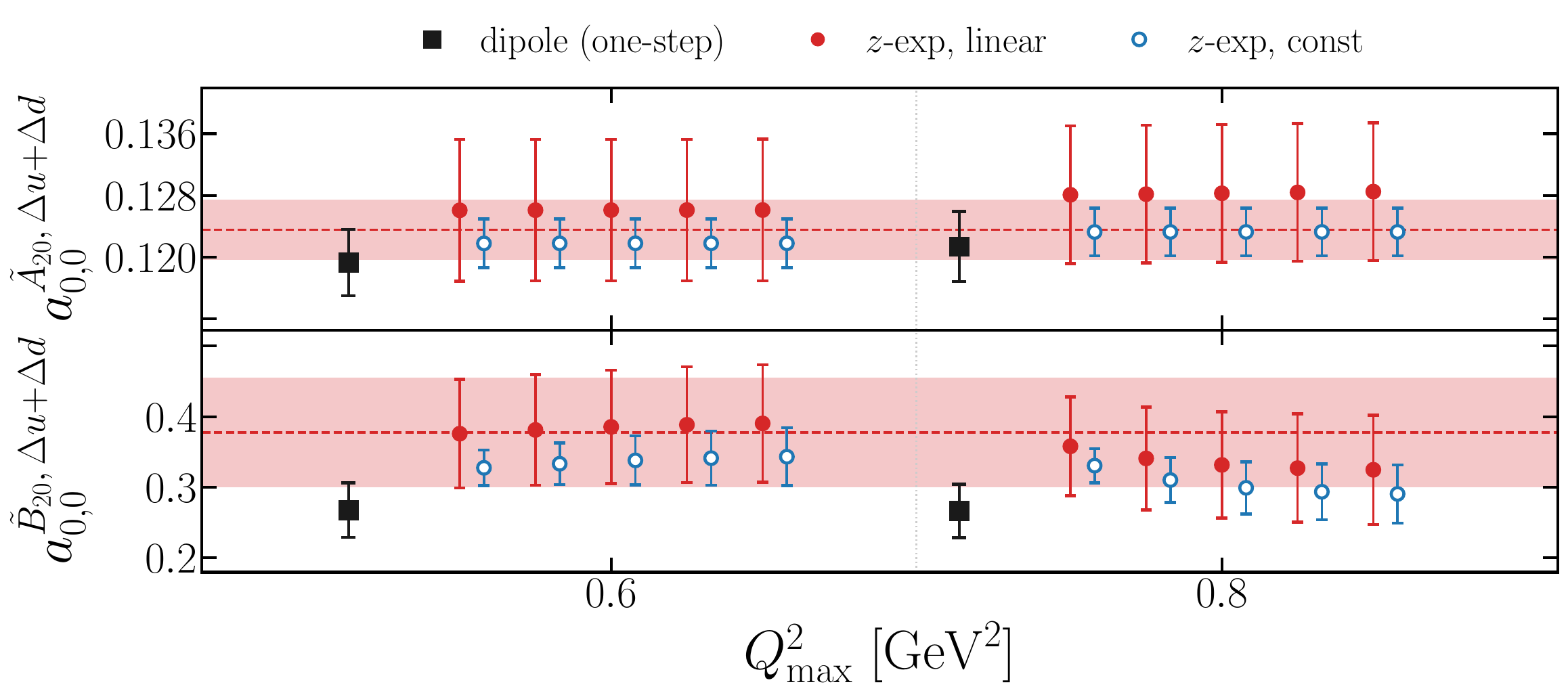}
    \caption{Results for $a_{0,0}$ in the continuum limit in the isovector (top) and isoscalar (bottom) channels for $Q^2_{\text{max}}=0.6$~GeV$^2$ and 0.8~GeV$^2$ using $k_\text{max}=3$. For each value of $Q^2_\text{max}$, five points are shown corresponding to prior widths $w\in\left[1,5\right]$ from left to right. The red filled circles denote fits when $ a^2$-dependent terms are included in the parameter, while the blue open circles represent fits with no $a^2$-dependent terms. The black squares indicate the result from the one-step approach of the dipole fits with the statistical error at the two values of $Q^2_\text{max}=0.6$~GeV$^2$ and $0.8$~GeV$^2$. The red band shows the model-averaged result for $Q^2_\text{max}=0.8\gev^2$ ($0.6\gev^2$ for isoscalar $\tilde{B}_{20}$) over the linear in $a^2$ and constant extrapolations of the parameters for the one-step approach.}
    \label{fig:stability_zexp}
\end{figure}

\begin{figure}[!ht]
    \centering
    \includegraphics[width=\linewidth]{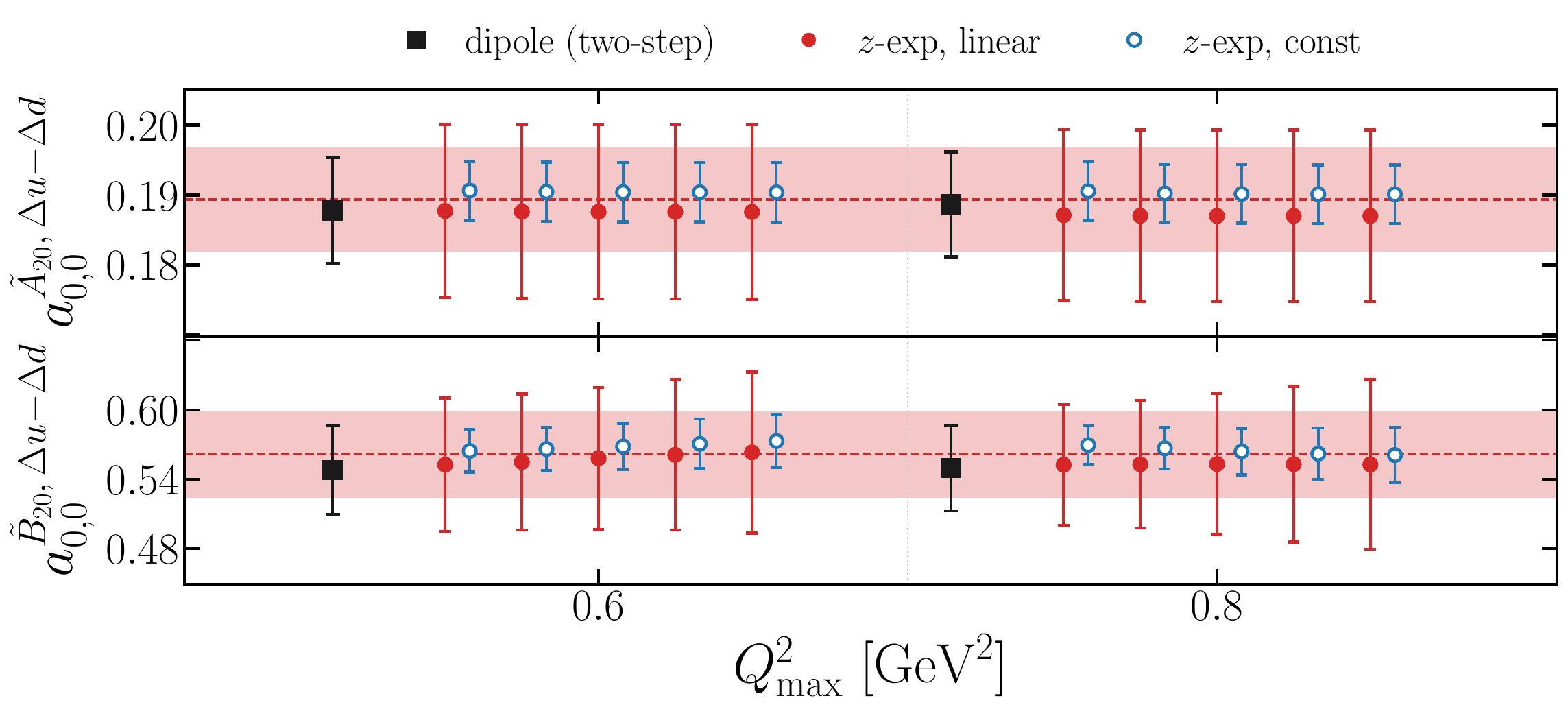}
    \vspace{0.3cm}
    \includegraphics[width=\linewidth]{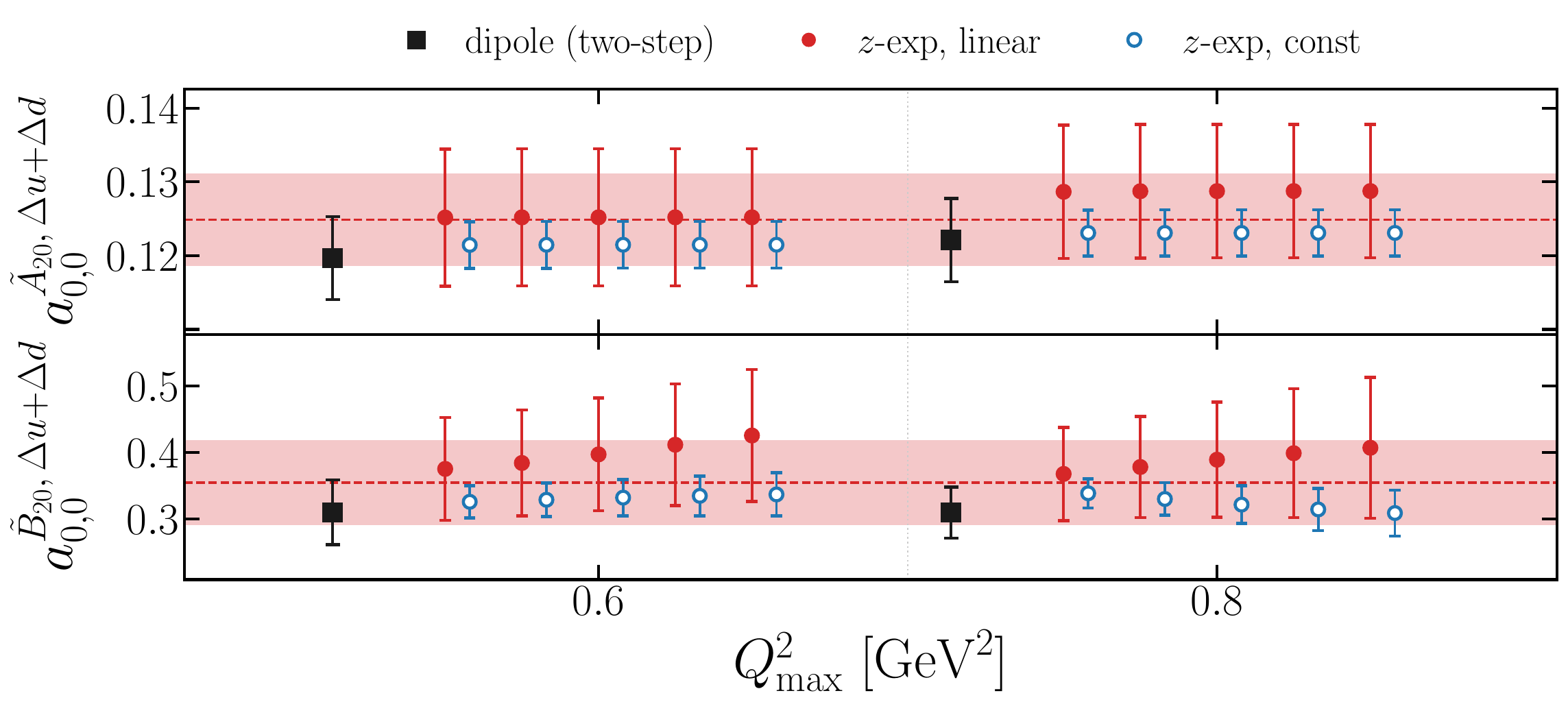}
    \caption{Same as Fig.~\ref{fig:stability_zexp} but for the two-step approach}
    \label{fig:stability_zexp_two_step}
\end{figure}

\begin{figure}[!ht]
    \centering

    \includegraphics[width=0.49\textwidth]{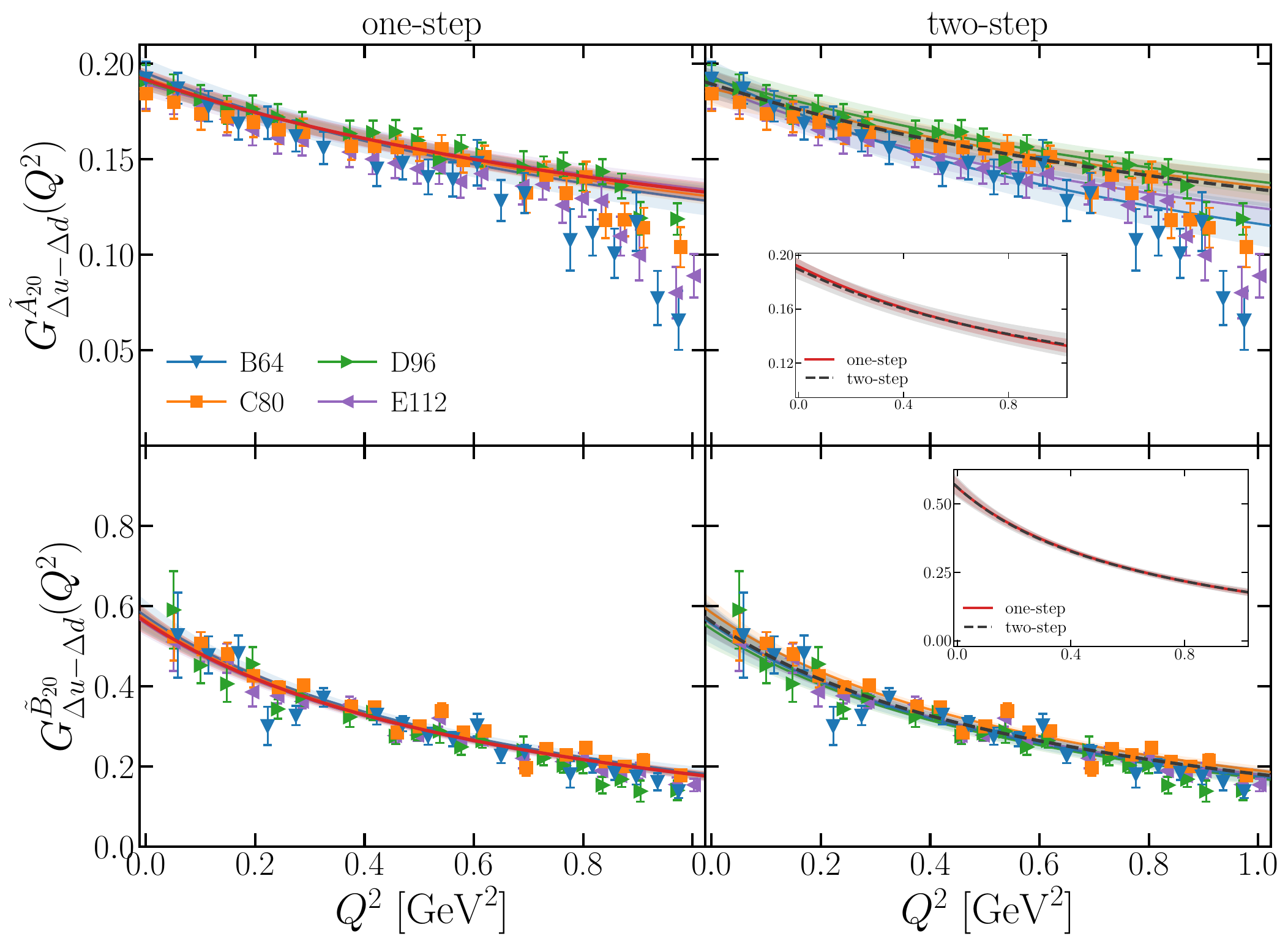}
    \vspace{0.3cm}
    \includegraphics[width=0.49\textwidth]{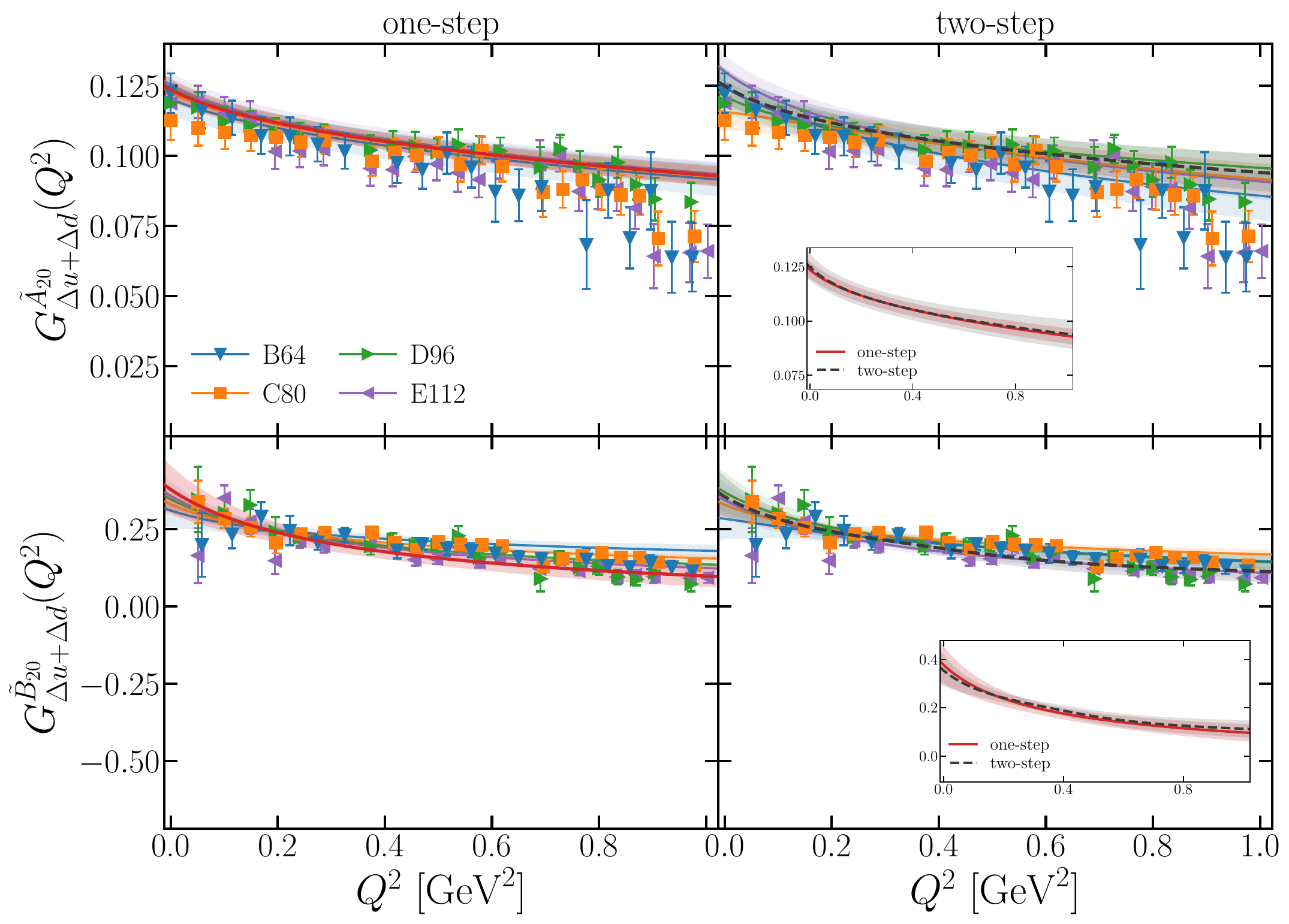}
    \caption{Same as Fig.~\ref{fig:dipole_fit} but using the $z-$expansion with $k_\text{max}=3$.}
    \label{fig:zexp_fit}
\end{figure}

We perform the fit as a function of the prior width $w$ and $k_\text{max}$. In Fig.~\ref{fig:convergence_zexp}, we show the dependence of $a_{0,0}$ on $k_\text{max}$. We observe convergence for $k_\text{max}\geq3$ across all GFFs in both isovector and isoscalar channels. Fixing $k_\text{max}=3$, we vary the prior width over $w\in\left[1,5\right]$. In Fig.~\ref{fig:stability_zexp}, we show the continuum extrapolated value of $a_0$  as a function of $w$ and $Q^2_\text{max}=0.6$~GeV$^2$ and  $0.8\gev^2$, the largest value of $Q^2$ included in the one-step fit. We show the convergence when using a linear in  $a^2$ extrapolation to the continuum limit of the z-expansion parameters as well as when we fit to a constant assuming negligible $a^2$ terms.  The extracted values remain consistent across all prior widths. We also include the result from the one-step dipole approach for comparison to the $z-$expansion fit. As can be seen, the results are stable as we vary the width of the priors. The fits where we allow for $a^2$-dependence yield larger statistical errors as expected, but they are consistent among them.

\begin{figure}[!ht]
    \centering
    \includegraphics[width=\linewidth]{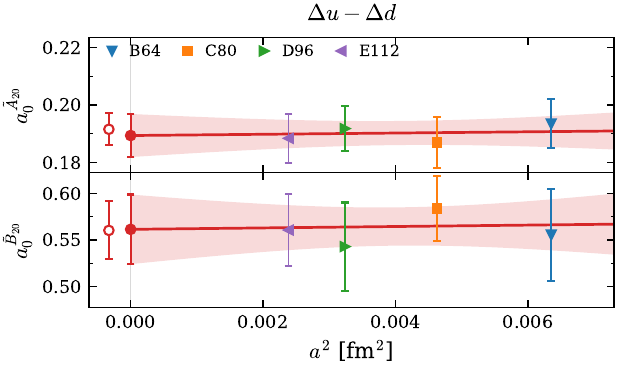}
    \vspace{0.3cm}
    \includegraphics[width=\linewidth]{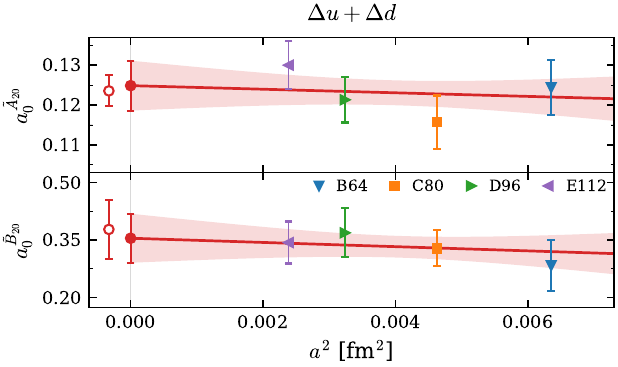}
    \caption{Top: Continuum extrapolation of $a_0$ in the isovector channel from $z$-expansion fits with $Q^2_{\max}=0.8\gev^2$ to the B64 (blue downward-pointing triangles), C80 (orange squares), D96 (green rightward-pointing triangles), and E112 (purple leftward-pointing triangles) ensembles. The red band shows the continuum extrapolation, and the red filled circle the resulting two-step value at $a^2=0$. The open symbols, shifted horizontally for clarity, show the one-step results from the $z$-expansion. Bottom: Same as top, but for the isoscalar channel, including only connected contributions with $\tilde{B}_{20}$ at $Q^2_{\rm max}=0.6 \gev^2$.}
    \label{fig:comparsion_method_zexp}
\end{figure}

\begin{figure}[!ht]
    \centering
    \includegraphics[width=\linewidth]{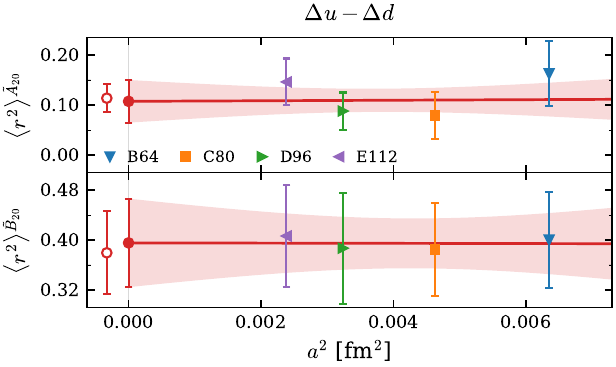}
    \vspace{0.3cm}
    \includegraphics[width=\linewidth]{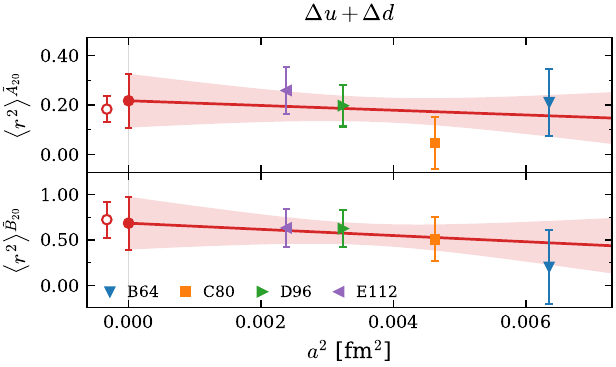}
    \caption{Top: Continuum extrapolation of the $\langle r^2\rangle$ at $Q^2_\text{max}=0.8\,\gev^2$ in the isovector channel using $z-$expansion. The notation is the same as in Fig.~\ref{fig:comparsion_method_zexp}. Bottom: Same as top but for the isoscalar with $\tilde{B}_{20}$ at $Q^2_{\rm max}=0.6 \gev^2$}
    \label{fig:comparsion_radius_zexp}
\end{figure}

\begin{figure}
    \centering
    \includegraphics[width=\linewidth]{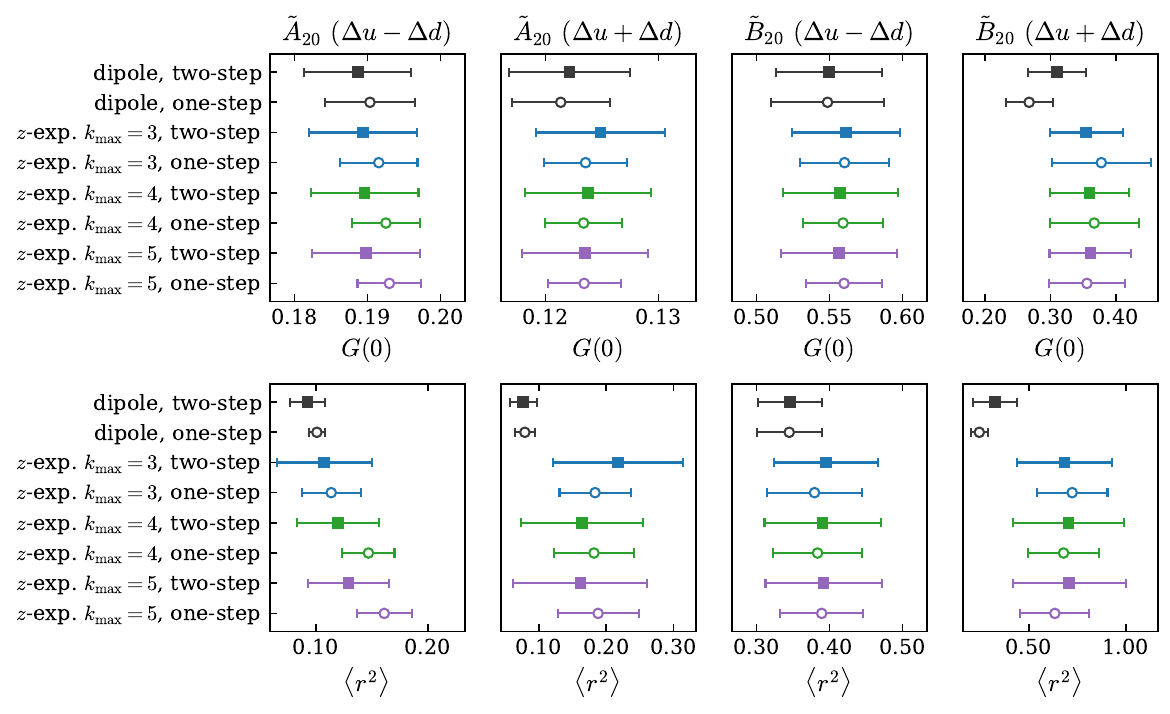}
    \caption{Continuum results for the moments (top) and the radii $\langle r^2\rangle$ (bottom) of $\tilde{A}_{20}(Q^2)$ and $\tilde{B}_{20}$ in the isovector and isoscalar channels. Each row corresponds to one of the parametrizations of the $Q^2$ dependence, the dipole or the $z$-expansion with $k_\text{max}=3,4,5$, each with the two-step (filled squares) and the one-step (open circles) procedure.}
    \label{fig:compare_methods}
\end{figure}

 \begin{table}[tbp]
  \caption{Same as Table~\ref{tab:qcut_syst_dipole} but for the $z$-expansion.} 
  \label{tab:qcut_syst_zexp}
  \begin{ruledtabular}
  \begin{tabular}{llcccc}
  GFF & $Q^2_{\max}$ & $a(0,0)$ & $\langle r^2\rangle_0$ & \multicolumn{2}{c}{$\chi^2/\text{dof}$}\\
  \cline{5-6}
   & [GeV$^2$] &  & [fm$^2$] & linear & constant\\
  \hline
  \multicolumn{6}{c}{\rule{0pt}{2.6ex}\textit{two-step}}\\
  \hline
  \multirow{2}{*}{${\tilde{A}_{20}:\Delta u-\Delta d}$} & \rule{0pt}{2.8ex}0.60 & 0.1897(76) & 0.134(42) & 0.36 & 0.26\\
   & 0.80 & 0.1894(75) & 0.107(43) & 0.15 & 0.12\\
  \multirow{2}{*}{${\tilde{B}_{20}:\Delta u-\Delta d}$} & \rule{0pt}{2.8ex}0.60 & 0.566(38) & 0.423(60) & 0.37 & 0.25\\
   & 0.80 & 0.561(37) & 0.395(71) & 0.26 & 0.19\\
  \multirow{2}{*}{${\tilde{A}_{20}:\Delta u+\Delta d}$} & \rule{0pt}{2.8ex}0.60 & 0.1225(59) & 0.220(90) & 0.63 & 0.48\\
   & 0.80 & 0.1249(63) & 0.22(11) & 1.12 & 0.90\\
  \multirow{2}{*}{${\tilde{B}_{20}:\Delta u+\Delta d}$} & \rule{0pt}{2.8ex}0.60 & 0.355(64) & 0.69(29) & 0.13 & 0.30\\
   & 0.80 & 0.345(66) & 0.64(42) & 0.12 & 0.29\\
  \hline
  \multicolumn{6}{c}{\rule{0pt}{2.6ex}\textit{one-step}}\\
  \hline
  \multirow{2}{*}{${\tilde{A}_{20}:\Delta u-\Delta d}$} & \rule{0pt}{2.8ex}0.60 & 0.1919(53) & 0.144(26) & 0.44 & 0.43\\
   & 0.80 & 0.1915(56) & 0.114(28) & 0.47 & 0.46\\
  \multirow{2}{*}{${\tilde{B}_{20}:\Delta u-\Delta d}$} & \rule{0pt}{2.8ex}0.60 & 0.576(31) & 0.456(67) & 1.53 & 1.46\\
   & 0.80 & 0.560(31) & 0.380(66) & 1.48 & 1.44\\
  \multirow{2}{*}{${\tilde{A}_{20}:\Delta u+\Delta d}$} & \rule{0pt}{2.8ex}0.60 & 0.1220(39) & 0.209(52) & 0.53 & 0.51\\
   & 0.80 & 0.1235(39) & 0.183(54) & 0.67 & 0.64\\
  \multirow{2}{*}{${\tilde{B}_{20}:\Delta u+\Delta d}$} & \rule{0pt}{2.8ex}0.60 & 0.378(77) & 0.72(20) & 1.08 & 1.23\\
   & 0.80 & 0.334(75) & 0.39(28) & 1.11 & 1.29\\
  \end{tabular}
  \end{ruledtabular}
\end{table}

We also perform the two-step analysis, fitting each ensemble with $k_{\max}=3$ and Gaussian priors of width $w$, and subsequently extrapolating the fit parameters to the continuum limit. Fig.~\ref{fig:stability_zexp_two_step} shows the corresponding stability analysis, where the continuum results remain consistent across all prior widths. 

In Fig.~\ref{fig:zexp_fit},  the GFFs are shown as a function of $Q^2$ obtained from the one- and two-step approaches. As for the dipole fits, the $Q^2$ dependence in the continuum limit is consistent between the two approaches. We also show the corresponding fits for each ensemble in Appendix~\ref{app:D}. In Fig.~\ref{fig:comparsion_method_zexp}, and \ref{fig:comparsion_radius_zexp}, we show the continuum extrapolation of $a_0$ and $\langle r^2 \rangle$ in the two-step approach, using the matrix elements from the two-state fits for $\tilde{A}_{20}$ and from the simultaneous plateau fit for $\tilde{B}_{20}$, together with the one-step results from the $z$-expansion. All methods yield consistent continuum values. Table~\ref{tab:qcut_syst_zexp} summarizes the continuum values of $a_0$ and $\langle r^2\rangle_0$ for the one- and two-step procedures, together with the $\chi^2/\text{dof}$ of the one-step fits and of the continuum extrapolations in the two-step approach. Since the one- and two-step procedures give consistent results for both parametrizations, in what follows we take the one-step approach as our reference analysis.

In Fig.~\ref{fig:compare_methods} we compare the $Q^2=0$ values of the GFFs and radii determined from the one- and two-step dipole and $z$-expansion fits, the latter with $k_\text{max}=3,4,5$, of which $k_\text{max}=3$ is our preferred choice. The GFFs at $Q^2=0$, given by $G(0)$ are robust: for all four GFFs the dipole and $z$-expansion results, from either procedure and for every $k_\text{max}$, agree within uncertainties. The radii are more sensitive to the parametrization. For the isovector $\tilde{A}^{\Delta u-\Delta d}_{20}(Q^2)$ and $\tilde{B}_{20}^{\Delta u-\Delta d}(Q^2)$, the radii from $z$-expansion with $k_\text{max}=3$ are consistent with the dipole radii. For the isoscalar $\tilde{A}^{\Delta u+\Delta d}_{20}(Q^2)$ and $\tilde{B}^{\Delta u+\Delta d}_{20}(Q^2)$, the dipole fits give precise results that tend to be smaller as compared to the results of the $z$-expansion, which, however, have larger uncertainties.   Taking into account the larger uncertainties, the results are compatible within one to two standard deviations.

\subsection{Systematic Uncertainties}\label{sec:syst}

\begin{figure*}[t]
        \centering
        \includegraphics[width=\textwidth]{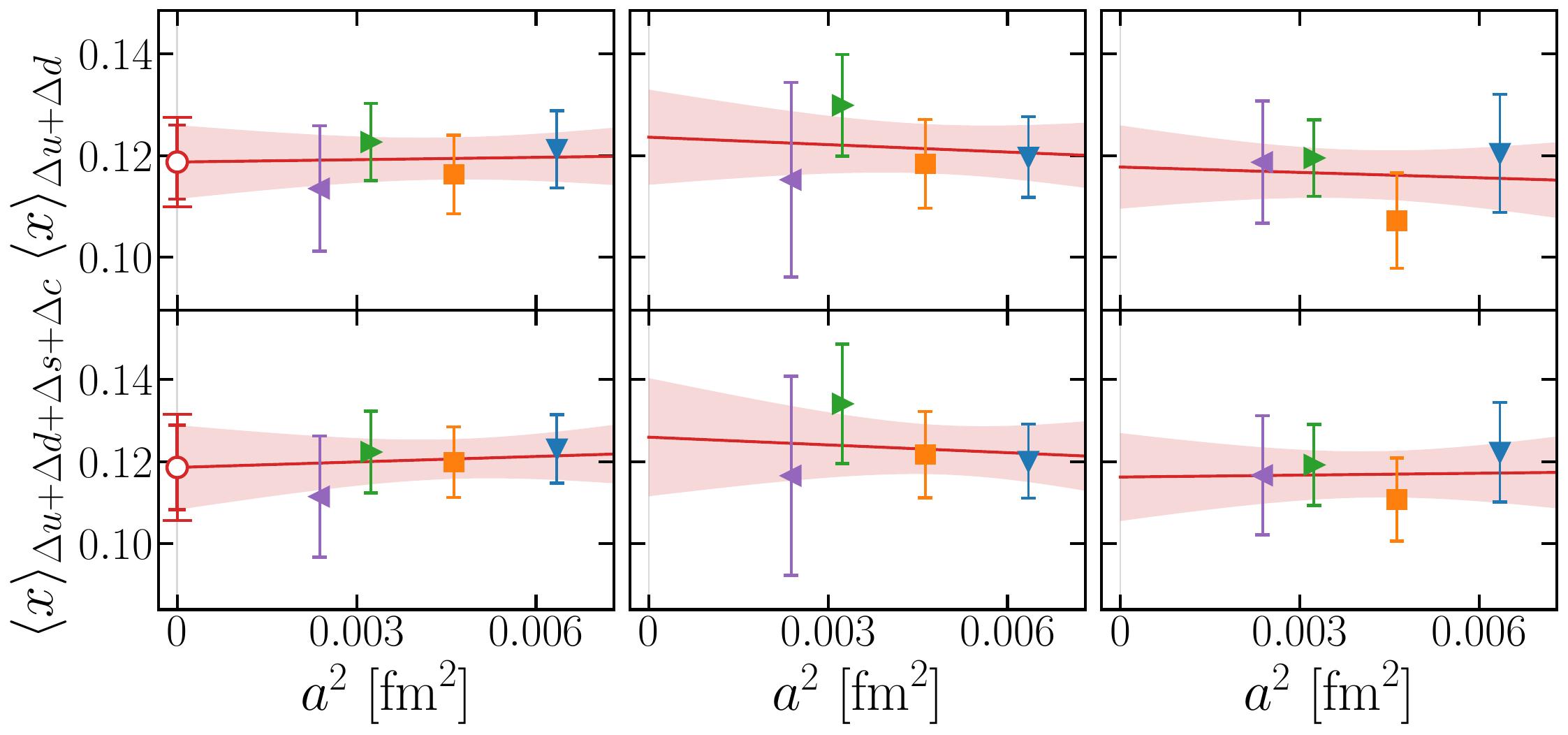}
        \caption{Results on the isoscalar (top) and singlet (bottom) moments per ensemble and the resulting continuum limit (red line and band) when using two-state fits to extract the ground-state matrix element (left) and two-state summation (right) for the connected contributions with simultaneous fits to all values of $t_s\geq t_s^{\rm low}$. The middle panel shows results when the two-state fit is used for the connected contributions, while for the disconnected contributions we perform separate fits to each $t_s\geq t_s^{\rm low}$ and then take their weighted average. The open red circle in the left panel gives the continuum limit for the reference analysis with the systematic uncertainty (outer error bars) when the matrix elements are extracted using the analysis of the middle and right panels all added in quadrature.}
        \label{fig:syst_forward_singlet}
    \end{figure*}

\begin{figure}[!ht]
        \centering
        \includegraphics[width=\linewidth]{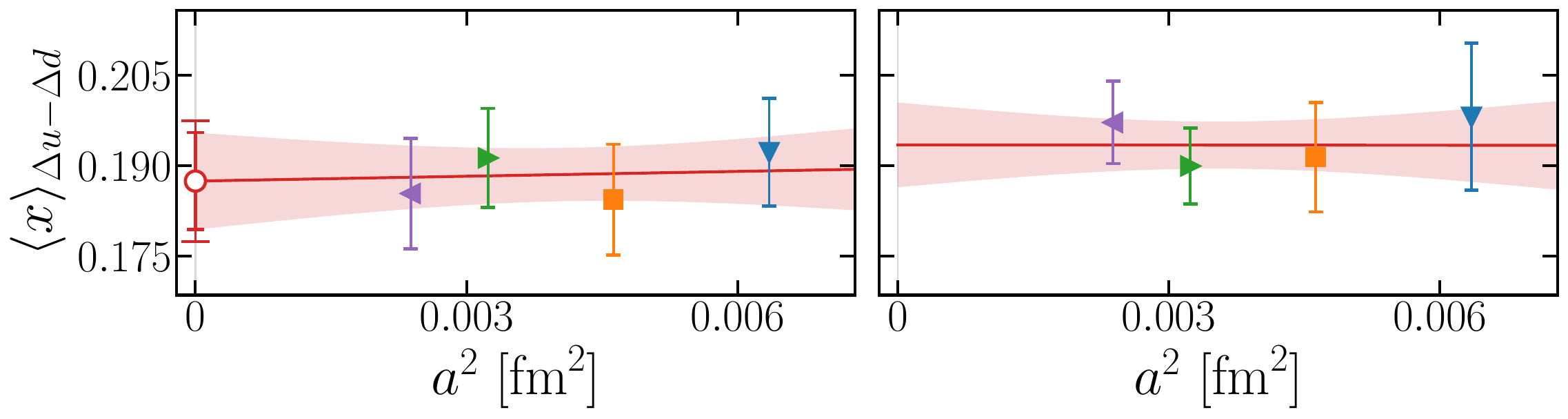}
        \caption{Results on isovector moments per ensemble and in the continuum limit (red line and band) when using two-state fit (left)  and two-state summation (right) methods. The value at $a=0$, shown in the left panel with the open circle, is the statistical error arising from the two-state fits (inner error bar)   as well as the total uncertainty (outer error band) obtained after adding the systematic uncertainty arising from the absolute difference of the continuum-extrapolated values when using the two-state fit and two-state summation value, added in quadrature.}
        \label{fig:syst_forward_isovector}
    \end{figure}

    \begin{figure*}[t]
        \centering
        \includegraphics[width=\textwidth]{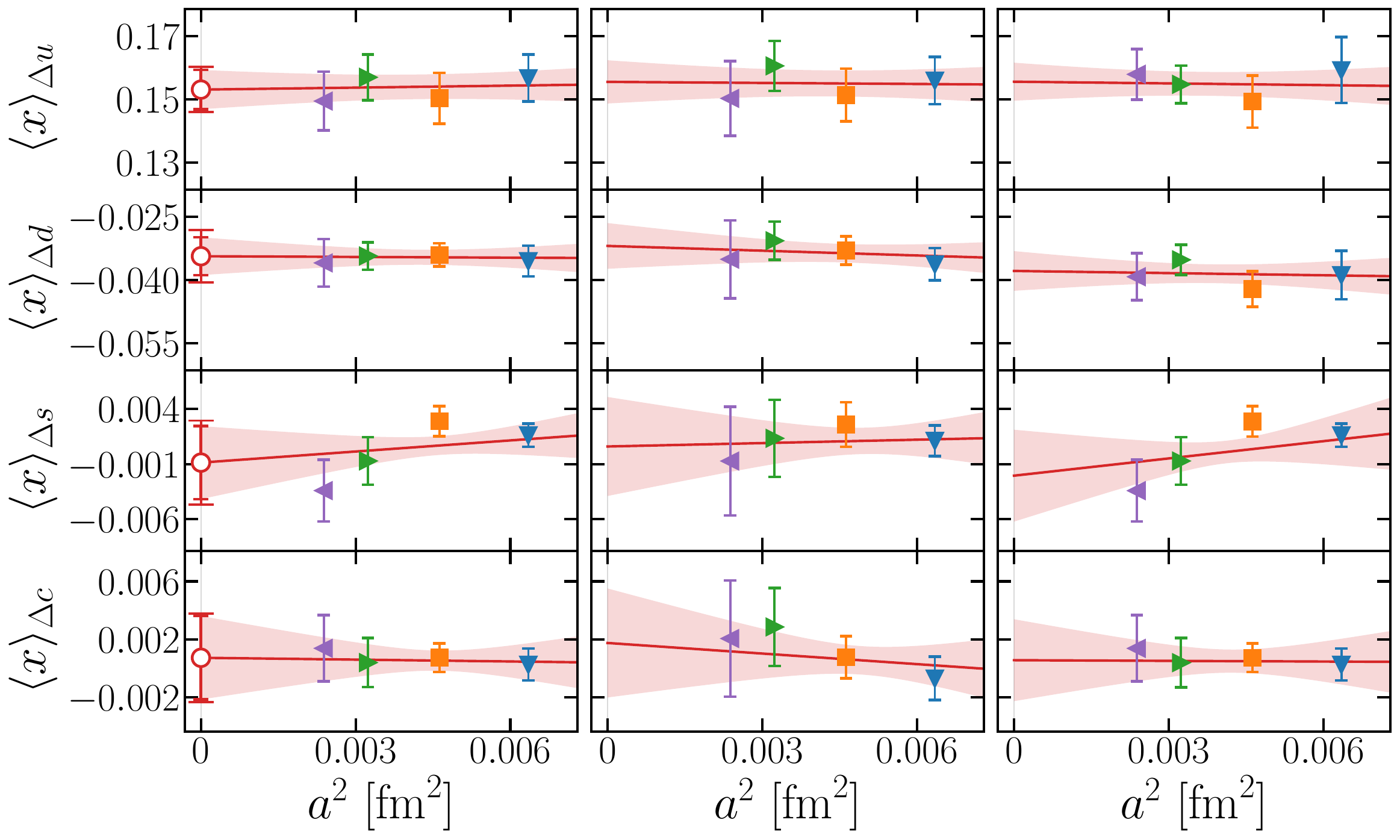}
        \caption{From top to bottom, we show results for the up, down, strange and charm quarks per ensemble and in the continuum limit. The notation is the same as that  Fig.~\ref{fig:syst_forward_singlet}.}
        \label{fig:syst_forward_flavours}
    \end{figure*}

\begin{figure}[!ht]
    \includegraphics[width=\linewidth]{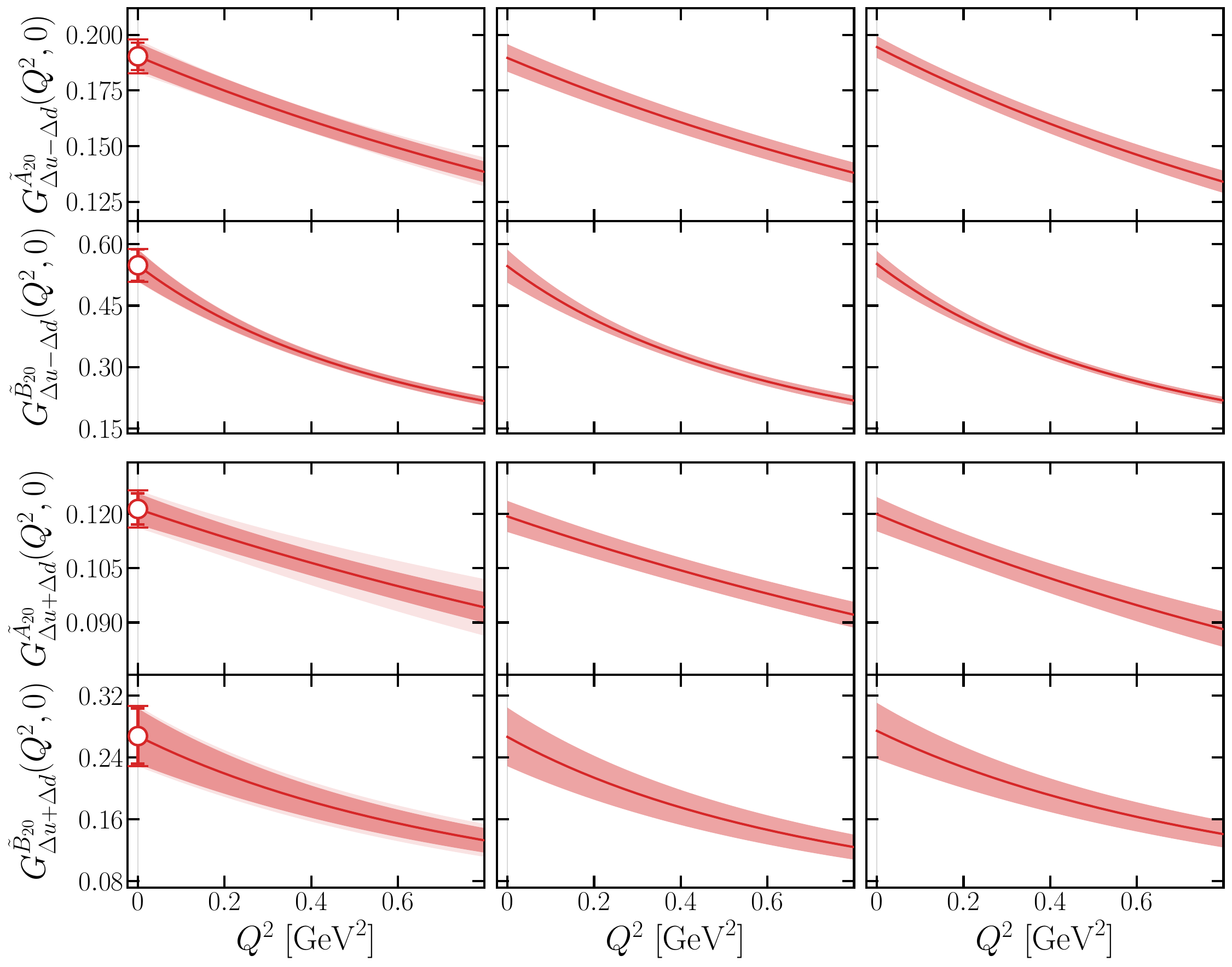}
    \caption{Continuum results ($a=0$) of the one-step dipole fit for $\tilde{A}_{20}(Q^2)$ and
    $\tilde{B}_{20}(Q^2)$ versus $Q^2$. The top two rows show the isovector and the bottom two rows the isoscalar channel. Left column: the reference analysis, with $\tilde{A}_{20}$ from the two-state fit and $\tilde{B}_{20}$ from the plateau fit, and $Q^2_{\max}=0.8\gev^2$ ($0.6\gev^2$ for the isoscalar $\tilde{B}_{20}(Q^2)$). The dark band is the statistical error and the light band the total error combining the statistical and systematic error. Middle column: the same analysis with
    $Q^2_{\max}=0.6\gev^2$ ($0.8\gev^2$ for the isoscalar $\tilde{B}_{20}(Q^2)$). Right column: the excited-state alternative at the reference $Q^2_{\max}$, namely the two-state summation method for $\tilde{A}_{20}(Q^2)$ and, for $\tilde{B}_{20}(Q^2)$, the weighted average of plateau fits. The open circles show the resulting $G(0,0)$ with statistical (inner) and total (outer) error bars.}
    \label{fig:dipole_syst}
\end{figure}

\begin{figure}[!ht]
    \includegraphics[width=\linewidth]{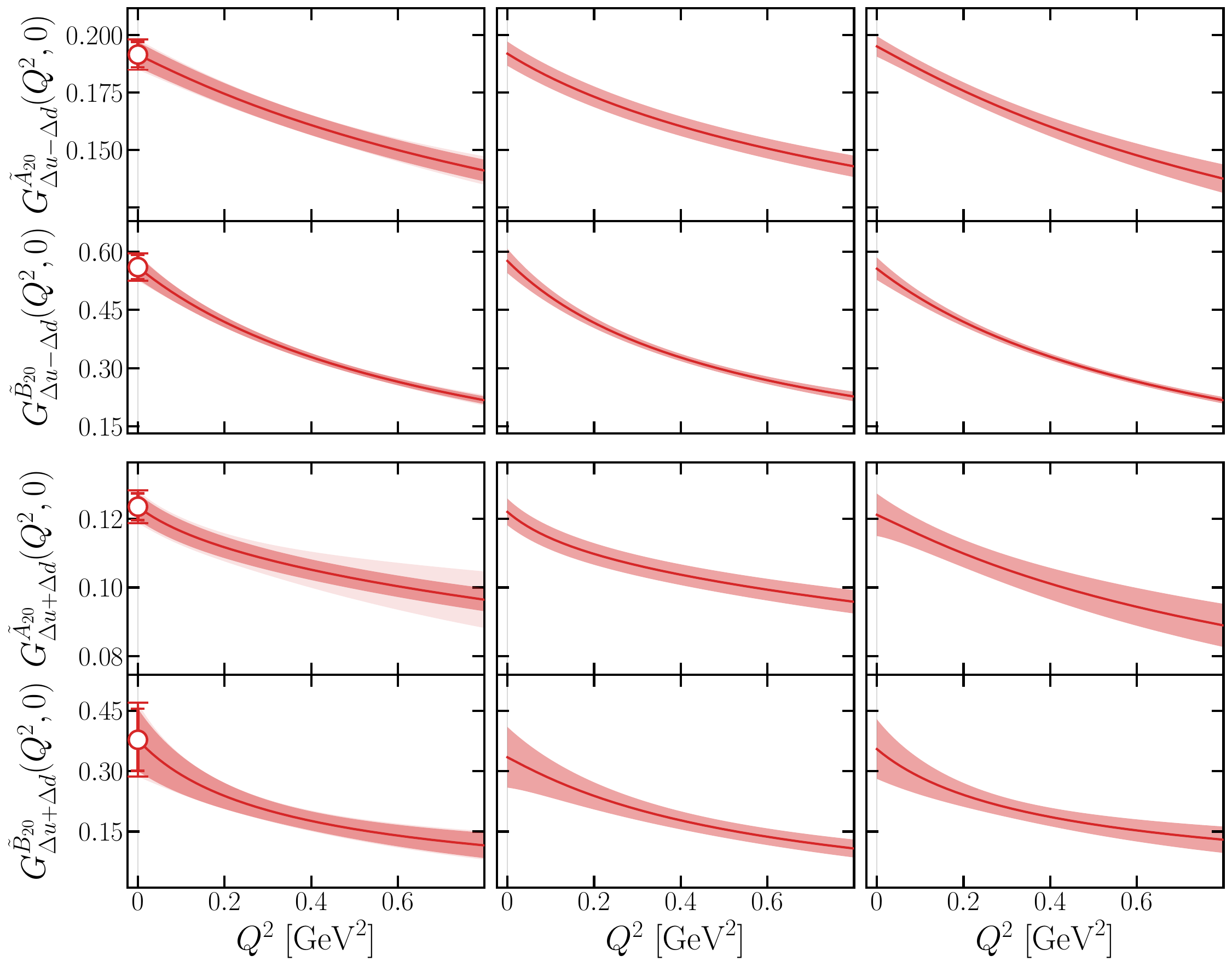}
    \caption{Same as Fig.~\ref{fig:dipole_syst} but for $z-$expansion.}
    \label{fig:zexp_syst}
\end{figure}

\begin{figure}[!ht]
    \centering
    \includegraphics[width=\linewidth]{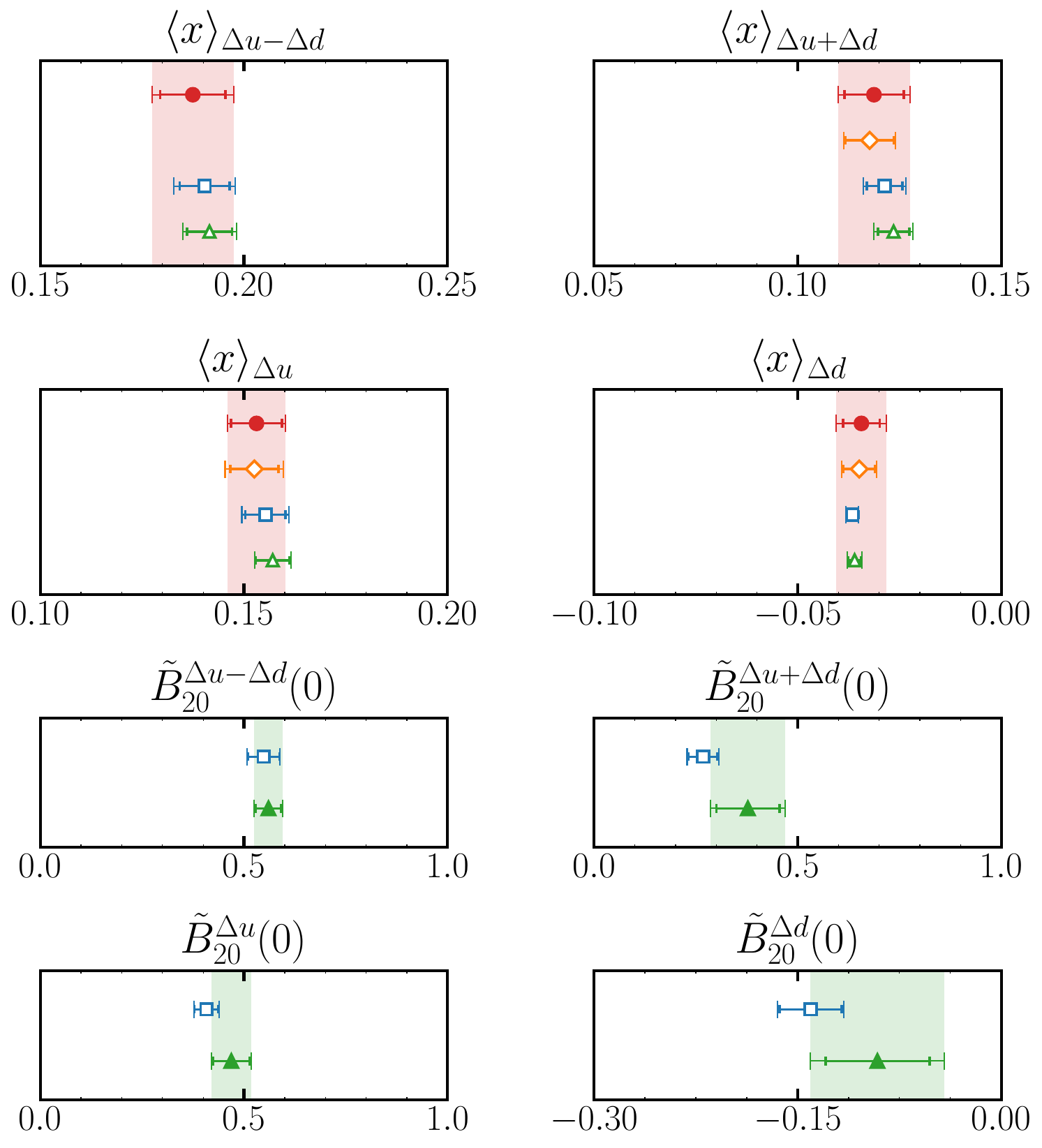}
    \caption{Comparison of the results extracted from three different approaches explained in the text: the forward matrix element (red filled circles), the dipole fit (blue open squares), and the $z$-expansion (green triangles). The orange diamonds show the forward matrix element including only connected contributions. The filled symbols and the band show selected final values.}
    \label{fig:method_comparsion}
\end{figure}

We consider systematic uncertainties arising from the excited state analysis and the fit ranges used to fit the  $Q^2$-dependence. We will take as our reference analysis at $Q^2=0$ the one where the two-state fits are used for extracting the connected contributions to the matrix element per ensemble and the simultaneous plateau fits for $t_s\geq t_s^{\rm low}$ for the disconnected.  For finite $Q^2$, we do not include disconnected contributions and, thus, the only systematic comes from the excited state analysis of the connected, where we take as our reference analysis for determining $\tilde{A}_{20}(Q^2)$ two-state fits,  and for determining  $\tilde{B}_{20}(Q^2)$the simultaneous plateau fits. The $Q^2$ dependence of all GFFs is then fitted to $Q^2_\text{max}=0.8\gev^2$ using either the dipole or the $z-$expansion Ansatz, except for the isoscalar $\tilde{B}_{20}(Q^2)$, for which we use $Q^2_\text{max}=0.6\gev^2$ due to the very noisy data for large $Q^2$ values. For the continuum limit, we adopt the one-step approach, as our preferred procedure.
In the following, we explain how the systematic errors are determined by considering the values at the continuum limit when varying the analysis compared to the reference analysis.

\begin{enumerate}
    \item \textbf{Excited State Analysis}: For computing the uncertainty due to the excited state analysis for connected ratios, we consider the values obtained from the two-state fits and those when the two-state summation method is used for $\tilde{A}_{20}(Q^2)$.

    For the $\tilde{B}_{20}(Q^2)$ and the disconnected contributions, we compute the uncertainty by performing a constant fit to each $t_s\geq t_s^{\rm low}$ separately and take the weighted average of the resulting values, and compare it to the one obtained by performing a correlated constant fit to all selected $t_s\geq t_s^{\rm low}$ simultaneously. Keeping everything else of the analysis fixed, we then perform the continuum extrapolation. The resulting forward matrix elements are shown in Figs.~\ref{fig:syst_forward_isovector}, \ref{fig:syst_forward_singlet} and \ref{fig:syst_forward_flavours}.  

    \item \textbf{$Q^2_{\text{max}}$-dependence:} For computing the uncertainties due to the $Q^2$ fits, we repeat the dipole and $z$-expansion fits taking $Q^2_{\rm max}=0.6$~GeV$^2$ instead of $0.8$~GeV$^2$, keeping everything else fixed. For the isoscalar $\tilde{B}_{20}$, whose reference analysis uses $Q^2_{\max}=0.6$~GeV$^2$, we instead repeat the fits with $Q^2_{\max}=0.8$~GeV$^2$. We take the absolute difference in the resulting values as the systematic uncertainty due to the fit range. 
     
\end{enumerate}
 In Figs.~\ref{fig:dipole_syst} and \ref{fig:zexp_syst}, we compare the continuum results of the reference analysis, obtained with the one-step procedure, with those from the two variations described above, i.e.\ the alternative excited-state analysis and the alternative fit range $Q^2_{\max}$, for the dipole form and the $z$-expansion, respectively. The final systematic uncertainty is obtained by adding in quadrature the absolute shifts in the mean values between the reference analysis and the two variations. Each variation is performed by changing one analysis choice at a time while keeping all other choices fixed.

\begin{table*}[!ht]
  \centering
  \caption{Helicity moments $\langle x\rangle_{\Delta q}=\tilde{A}_{20}(0)$ and $\tilde{B}_{20}(0)$ for each ensemble and in the continuum limit. $\langle x\rangle_{\Delta q}$ is obtained from the forward matrix element, while $\tilde{B}_{20}(0)$, which is not accessible at $Q^2=0$, is obtained from the one-step $z$-expansion fit. The first error is statistical which includes the AIC model-averaged uncertainty of the continuum extrapolation, and the second is systematic. For $\langle x\rangle_{\Delta q}$, the systematic error accounts for excited-state effects and the treatment of the disconnected contributions; for $\tilde{B}_{20}(0)$, it accounts for excited-state effects and the choice of $Q^2_{\max}$, as explained in Sec.~\ref{sec:syst}.}
  \label{tab:final_combined}
  \begin{ruledtabular}
  \begin{tabular}{lccccc}
   & B64 & C80 & D96 & E112 & $a\to0$\\
  \hline
  \multicolumn{6}{c}{\rule{0pt}{2.6ex}\textit{Forward matrix element}}\\
 \hline
  $\langle x\rangle_{\Delta u-\Delta d}$ & 0.1922(89)(59) & 0.1844(92)(70) & 0.1913(82)(13) & 0.185(9)(12) & 0.1874(80)(60)\\
  $\langle x\rangle_{\Delta u+\Delta d}$ & 0.1212(76)(17) & 0.1163(77)(93) & 0.1227(76)(79) & 0.114(12)(5) & 0.1187(73)(50)\\
  $\langle x\rangle_{\Delta u}$ & 0.1567(74)(27) & 0.1503(80)(15) & 0.1570(72)(43) & 0.1494(93)(85) & 0.1531(62)(35)\\
  $\langle x\rangle_{\Delta d}$ & $-$0.0355(37)(34) & $-$0.0341(27)(81) & $-$0.0343(32)(37) & $-$0.0359(57)(34) & $-$0.0344(45)(43)\\
  $\langle x\rangle_{\Delta s}$ & 0.0016(10)(5) & 0.0029(14)(3) & $-$0.0007(22)(21) & $-$0.0034(28)(27) & $-$0.0009(33)(19)\\
  $\langle x\rangle_{\Delta c}$ & 0.0003(11)(10) & 0.00073(99)(3) & 0.0004(17)(25) & 0.0014(23)(7) & 0.0007(29)(10)\\
  \hline
  \multicolumn{6}{c}{\rule{0pt}{2.6ex}\textit{$z$-expansion, one-step}}\\
  \hline
  \rule{0pt}{2.8ex}$\tilde{B}_{20}^{\Delta u-\Delta d}(0)$ & 0.564(27)(16) & 0.563(25)(16) & 0.562(25)(16) & 0.562(26)(16) & 0.560(31)(16)\\
  \rule{0pt}{2.8ex}$\tilde{B}_{20}^{\Delta u+\Delta d}(0)$ & 0.313(52)(23) & 0.331(36)(30) & 0.345(38)(36) & 0.354(45)(39) & 0.378(77)(49)\\
  \rule{0pt}{2.8ex}$\tilde{B}_{20}^{\Delta u}(0)$ & 0.439(32)(10) & 0.447(24)(12) & 0.454(25)(14) & 0.458(29)(15) & 0.469(45)(19)\\
  \rule{0pt}{2.8ex}$\tilde{B}_{20}^{\Delta d}(0)$ & $-$0.125(26)(17) & $-$0.116(20)(21) & $-$0.109(20)(24) & $-$0.104(23)(26) & $-$0.091(38)(31)\\
  \end{tabular}
  \end{ruledtabular}
\end{table*}

\begin{table}[tbp]
  \centering
  \caption{Continuum results for the radii $\langle r^2\rangle$ [fm$^2$] of the helicity GFFs from the one-step $z$-expansion fit. The $Q^2$ dependence is fitted up to $Q^2_{\max}=0.8$~GeV$^2$, except for $\tilde{B}_{20}^{\Delta u+\Delta d}(Q^2)$, for which $Q^2_{\max}=0.6$~GeV$^2$. The first error is statistical, including the spread over the model average in the form of the $a^2$ dependence and the second is systematic.}
  \label{tab:final_radius}
  \begin{ruledtabular}
  \begin{tabular}{lcc}
  $\langle r^2\rangle$ [fm$^2$] & $\Delta u-\Delta d$ & $\Delta u+\Delta d$\\
  \hline
  \rule{0pt}{2.6ex}$\tilde{A}_{20}$ & 0.114(28)(32) & 0.183(54)(79)\\
  \rule{0pt}{2.6ex}$\tilde{B}_{20}$ & 0.380(66)(78) & 0.72(20)(36)\\
  \end{tabular}
  \end{ruledtabular}
\end{table}

\section{Results}\label{sec:final_results}
We compare the results extracted directly from the forward matrix element (ME) giving $\tilde{A}_{20}(0)$, to those extracted after fitting the $Q^2$-dependence of $\tilde{A}_{20}(Q^2)$ using the dipole form and the z-expansion.
This comparison is shown in Fig.~\ref{fig:method_comparsion}. We observe that extracting the helicity isovector moment by fitting the $Q^2$-dependence either with the dipole or the z-expansion gives  values consistent with the one extracted from the forward ME, with comparable errors.

For the isoscalar, we take into account disconnected contributions for the forward ME, which result in an increase in error. As in the isovector case,  neglecting disconnected contributions, one obtains an error comparable to either extracting the moment from the forward ME or from fitting the $Q^2$-dependence of $\tilde{A}_{20}(Q^2)$ for which   disconnected contributions are not included. Adding disconnected contributions does not affect the  central values.   This is due to the fact that the disconnected contributions are found to be consistent with zero within our statistical uncertainties. This is consistent with the fact that sea quark and antiquark contributions subtract for the second helicity moments. Nevertheless,  we take as our final values the ones that include the disconnected contributions, namely the ones determined from the forward matrix element. For consistency, we also take for the isovector the value extracted from the forward matrix element. In Fig.~\ref{fig:method_comparsion}, we also show $\tilde{B}_{20}(0)$ extracted from the dipole and z-expansion fits, which are again consistent.

For our final values, for the extrapolated value of  $\tilde{B}_{20}(0)$, and the radii of the GFFs, we choose the results when using the z-expansion, which is model independent and have more conservative errors.
 Our final values are collected in Tables~\ref{tab:final_combined}-\ref{tab:final_radius}.

\section{Summary and conclusions} \label{sec:conclusion}
We compute, for the first time,  the second moments of the polarized nucleon parton distribution function in the isovector and isoscalar channels, taking the continuum limit using only gauge ensembles simulated at physical pion masses. Both connected and disconnected quark contributions are computed for the forward matrix elements. We find that, within our statistical uncertainties, the light, strange and charm quark disconnected contributions are consistent with zero. This justifies phenomenological analyses that set sea quark strange and charm contributions to zero.  Including disconnected contributions in our final results at $Q^2=0$  does not change the mean value of the isoscalar and singlet moments but leads to larger statistical errors. The generalized form factors are also computed in the continuum limit as a function of $Q^2$ neglecting disconnected contributions.  Fitting the $Q^2$-dependence to either the dipole form or using the z-expansion yields consistent results for $G(0)$, while the radii are sensitive to the fitting ansatz, and thus we use the latter for determining our final values since the $z$-expansion is model-independent.

The helicity moments extracted directly from the forward matrix element are given in Table~\ref{tab:final_combined} for our reference analysis with the systematic error  computed as explained in the previous section. For the isoscalar helicity moment, we give the one which includes the disconnected contributions.
The values of GFFs as a function of $Q^2$ for each ensemble are provided in Appendix~\ref {app:C}.

These results, beyond serving as benchmark values for extracting moments from non-local operators or other approaches, provide robust input for phenomenological analyses. Together with higher moments, they can be used in the reconstruction of parton distribution functions.

\section*{Acknowledgments}
We would like to thank all members of the Extended Twisted Mass Collaboration for a very enjoyable cooperation. C.A., P.J., S.B.,  G.K., Y.L. and G.S.  acknowledge partial support from the projects
Baryon8 (POSTDOC/0524/0001), MuonHVP (EXCELLENCE/0524/0017), $\phi$BSM (CULTURE/AWARD-YR/0524\,B/0002), PulseQCD
(EXCELLENCE/0524/0269), DeNuTra (EXCELLENCE/0524/0455), IMAGE-N
(EXCELLENCE/0524/0459), HyperON (VISION ERC-PATH 2/0524/0001),
StrongILA (EXCELLENCE/0524/0001), RobustSigma (EXCELLENCE/0925/0325) and partonWF (VISION ERC/0525/0010)
co-financed by the European Regional Development Fund and the Republic
of Cyprus through the Research and Innovation Foundation within the framework of the Cohesion Policy Programme ``THALIA 2021-2027''.
C.A. acknowledges partial support from the European Union’s HORIZON MSCA Doctoral Networks programme, under Grant Agreement No. 101072344, project AQTIVATE (Advanced computing, QuanTum algorIthms and data-driVen Approaches for science, Technology and Engineering).
Views and opinions expressed are, however, those of the author(s) only and do not necessarily reflect those of the European Union or the European Research Council Executive Agency (ERCEA). Neither the European Union nor the ERCEA can be held responsible for them.

We acknowledge the Swiss National Supercomputing Centre (CSCS) access to Alps through the Chronos programme under project ID CH15
and access to the LUMI supercomputer through the Chronos programme under project IDs CH17-CSCS-CYP, as well as CINECA and the EuroHPC Joint Undertaking for granting access to the Leonardo Supercomputer. Computing time on Leonardo Booster was allocated through the Extreme Scale Access Call (grant EHPC-EXT-2024E01-027), and additional GPU resources were provided under the INFN-LQCD123 initiative. We also acknowledge the EuroHPC Joint Undertaking for awarding access to the JUPITER Booster at the J\"ulich Supercomputing Centre through the Extreme Scale Access Call (grants EHPC-EXT-2025E01-091 and EHPC-EXT-2025E02-096). 
The authors also acknowledge the Gauss Centre for Supercomputing e.V. (www.gauss-centre.eu) for funding this project by providing computing time through the John von Neumann Institute for Computing (NIC) on the GCS Supercomputers JUWELS~\cite{JUWELS}, JUWELS Booster~\cite{JUWELS-BOOSTER} and JUPITER Booster at the J\"ulich Supercomputing Centre (JSC).

\bibliography{biblio}

\appendix
\onecolumngrid
\section{Expressions for GFFs} \label{app:A}
The following expressions are provided in Euclidean space. $E_N$ is the nucleon energy at three momentum $\vec{q}$, the kinematic factor $\mathcal{K} = \sqrt{2m_N^2/E_N(E_N+m_N)}$ and Latin indices ($k, n$, and $j$) take values $1, 2,$ and 3 with $k\neq j$ while $\rho$ takes values $1,2,3,$ and $4$. 

\begin{equation}
    \Pi_A^{\mu\nu}(\Gamma^0,\vec{q}) = 0
\end{equation}

\begin{equation}
\begin{aligned}
    \Pi_A^{k 0}(\Gamma^n,\vec{q}) =\tilde{A}_{20}\mathcal{K}\left[-i\delta_{n,k}\left(\frac{E_N}{4}+\frac{E_N^2}{8m_N}+\frac{m_N}{8}\right)-i\frac{q_kq_n}{8m_N}\right]+\tilde{B}_{20}\mathcal{K}\left(i\frac{q_kq_nE_N}{8m_N^2}\right) 
\end{aligned}
\end{equation}

\begin{equation}
\begin{aligned}
    \Pi_A^{kj}(\Gamma^n,\vec{q}) =\tilde{A}_{20}\mathcal{K}\left[\delta_{n,k}\left(\frac{q_j}{8}+\frac{q_j E_N}{8m_N}\right) +\delta_{n,j}\left(\frac{q_k}{8}+\frac{q_k E_N}{8m_N}\right)\right]+\tilde{B}_{20}\mathcal{K}\left(-\frac{q_kq_nq_j}{8m_N^2}\right) 
\end{aligned}
\end{equation}
\clearpage

\section{Excited State Analysis for the C80, D96 and E112 ensembles}\label{app:B}

In this appendix, we present the excited-state analysis at finite momentum transfer for the C80,
D96, and E112 ensembles, following the procedure described in Sec.~\ref{sec:excited_state_finite}.
As for the B64 ensemble, Figs.~\ref{fig:isovector_finite_C}--\ref{fig:isoscalar_finite_E} show the
ratios at four representative momentum transfers. For $\tilde{A}_{20}$, the ratios show clear
excited-state contamination on all three ensembles, and we extract the ground-state matrix elements
from two-state fits, using the two-state summation method to estimate the excited-state systematic.
For $\tilde{B}_{20}$, we fit a constant to all ratios with $t_s\geq t_s^{\rm low}$ simultaneously, and take the excited-state
systematic from the weighted average of constant fits at each single
$t_s$. The one-state summation results shown for $\tilde{B}_{20}(Q^2)$ as cross-check.

\medskip\noindent
\begin{minipage}{\textwidth}
  \makeatletter\def\@captype{figure}\makeatother
  \begin{minipage}{0.49\linewidth}
    \includegraphics[width=\linewidth]{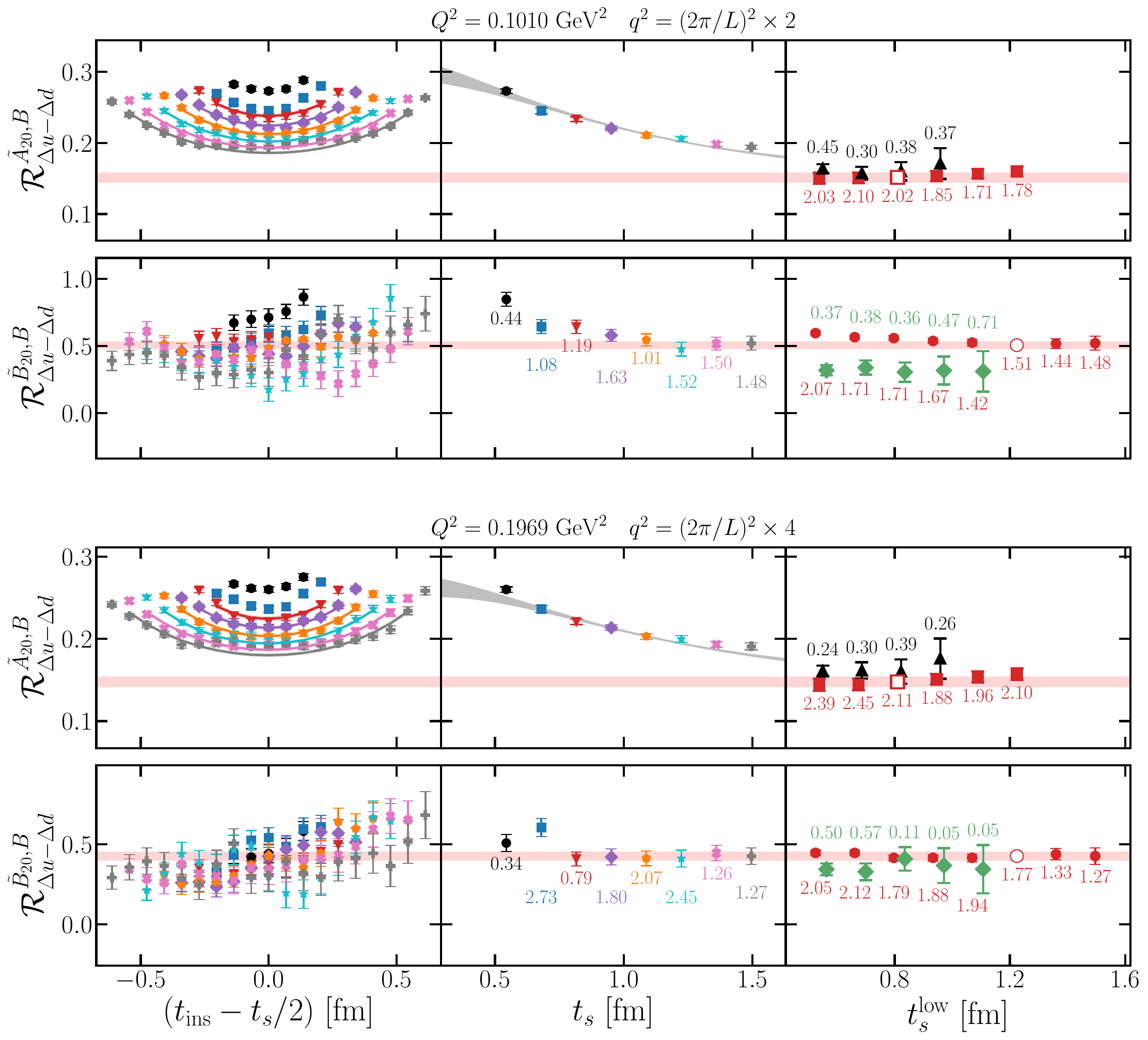}
  \end{minipage}\hfill
  \begin{minipage}{0.49\linewidth}
    \includegraphics[width=\linewidth]{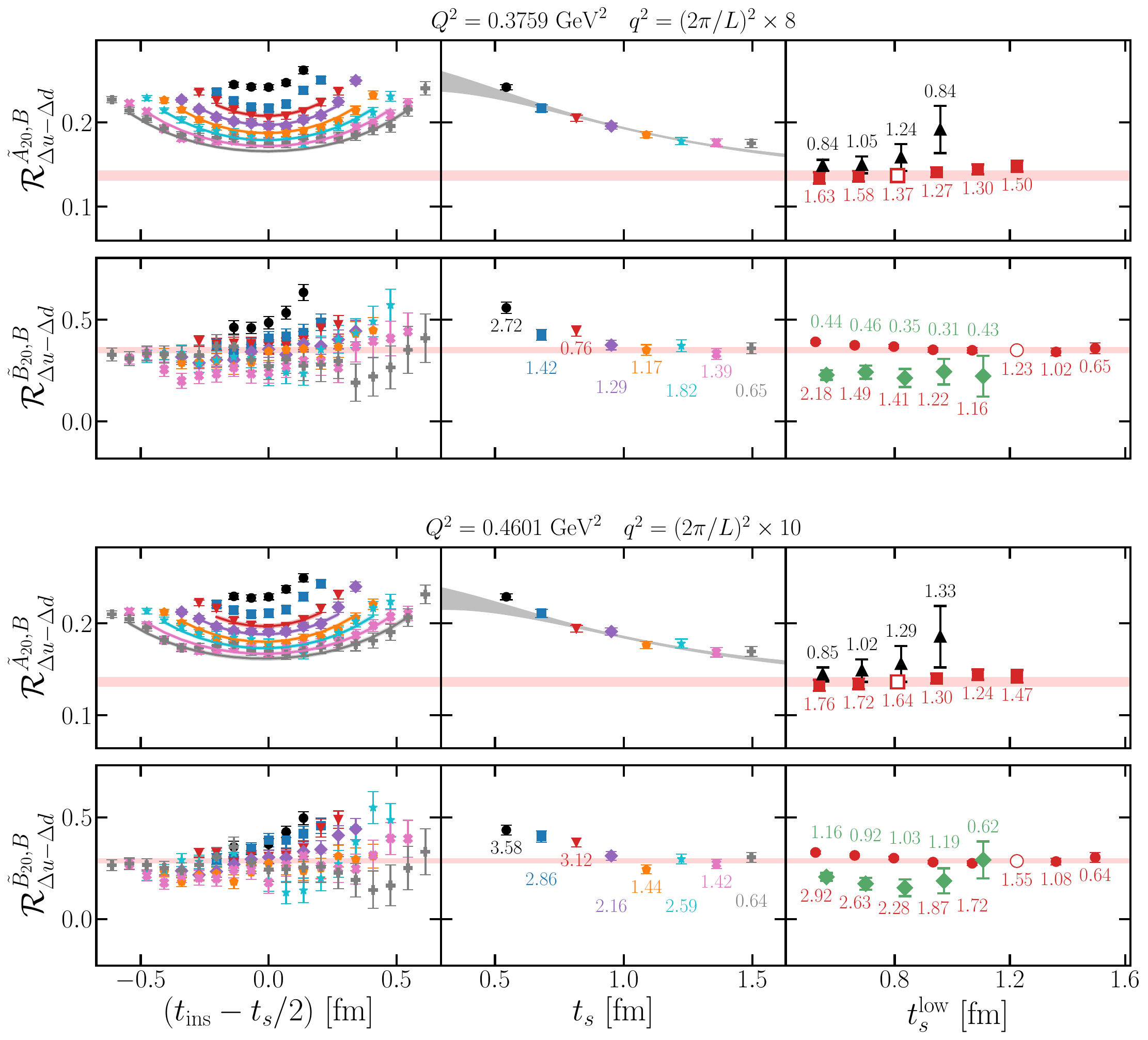}
  \end{minipage}
  \caption{Same as Fig.~\ref{fig:isovector_finite_B}, but for the C80 ensemble.}
  \label{fig:isovector_finite_C}
\end{minipage}
\medskip

\medskip\noindent
\begin{minipage}{\textwidth}
  \makeatletter\def\@captype{figure}\makeatother
  \begin{minipage}{0.49\linewidth}
    \includegraphics[width=\linewidth]{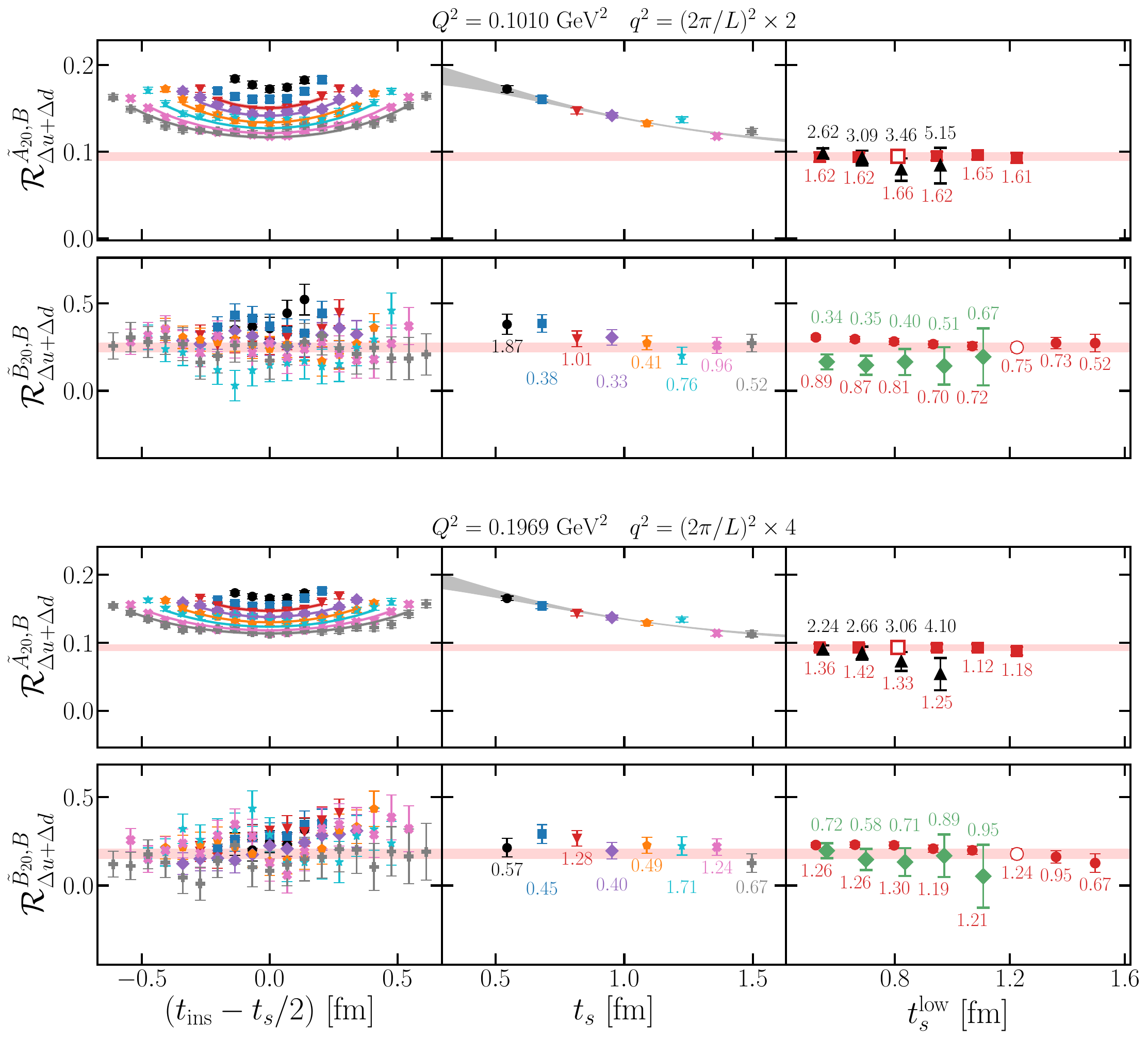}
  \end{minipage}\hfill
  \begin{minipage}{0.49\linewidth}
    \includegraphics[width=\linewidth]{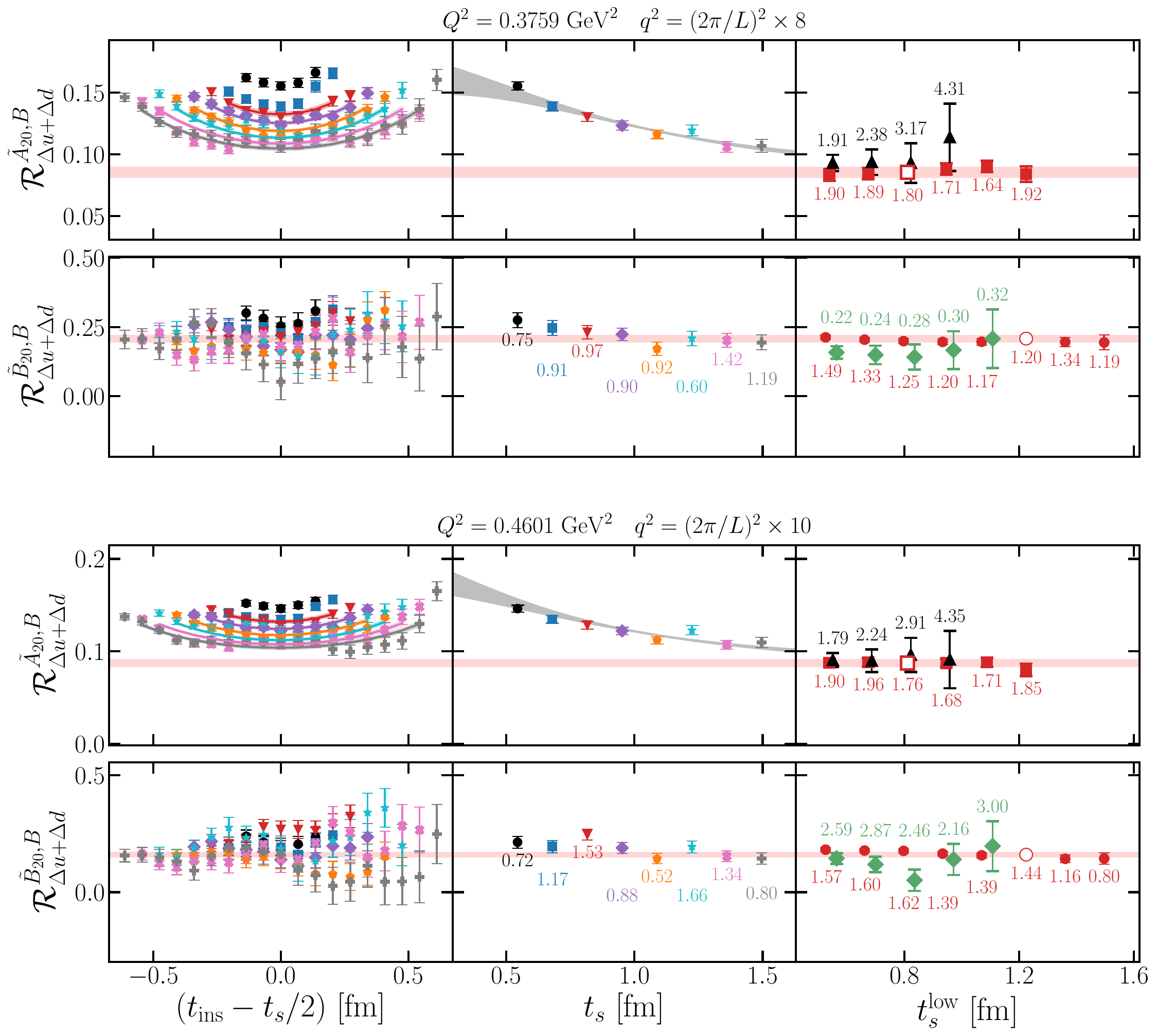}
  \end{minipage}
  \caption{Same as Fig.~\ref{fig:isoscalar_finite_B}, but for the C80 ensemble.}
  \label{fig:isoscalar_finite_C}
\end{minipage}
\medskip

\medskip\noindent
\begin{minipage}{\textwidth}
  \makeatletter\def\@captype{figure}\makeatother
  \begin{minipage}{0.49\linewidth}
    \includegraphics[width=\linewidth]{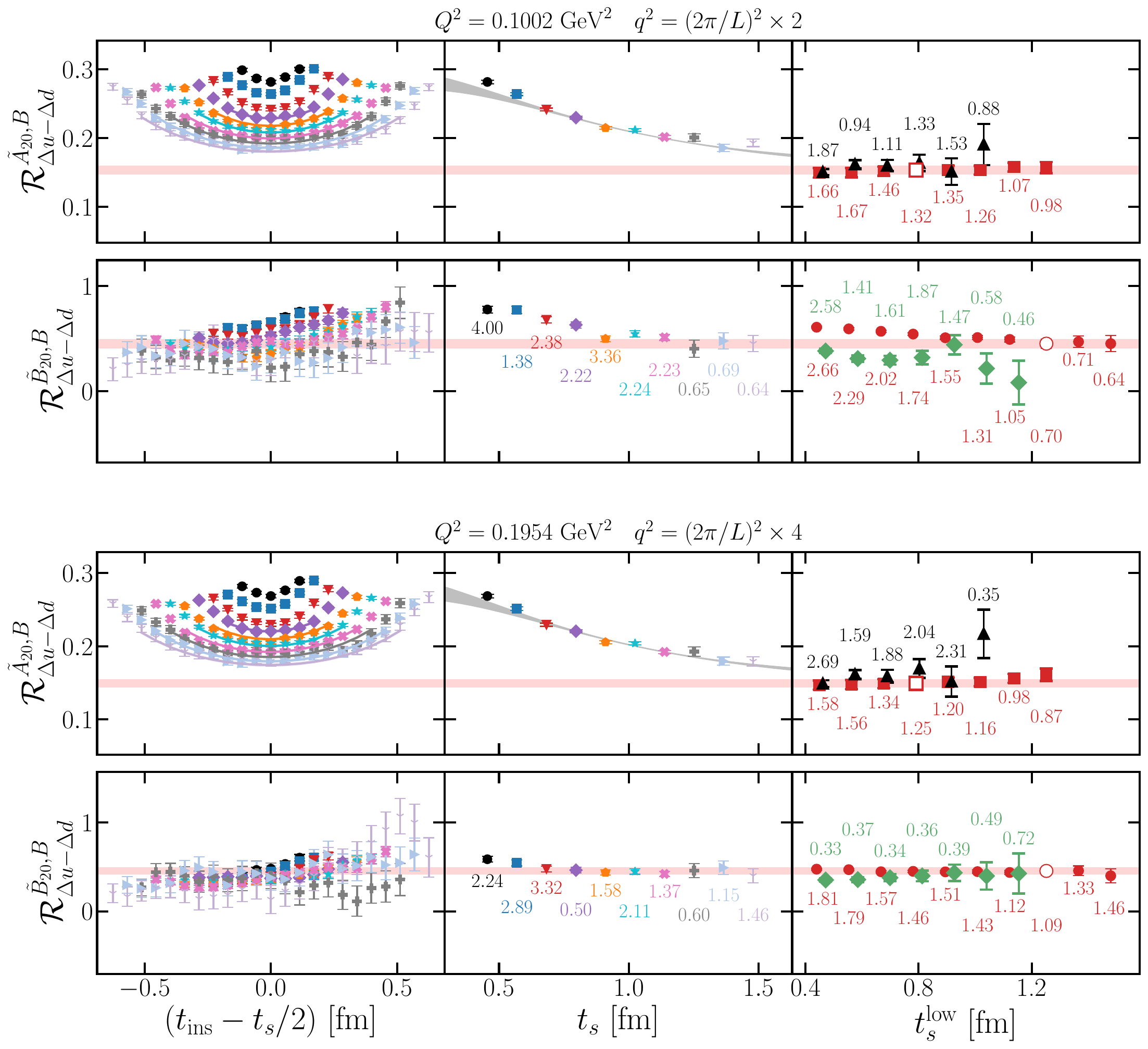}
  \end{minipage}\hfill
  \begin{minipage}{0.49\linewidth}
    \includegraphics[width=\linewidth]{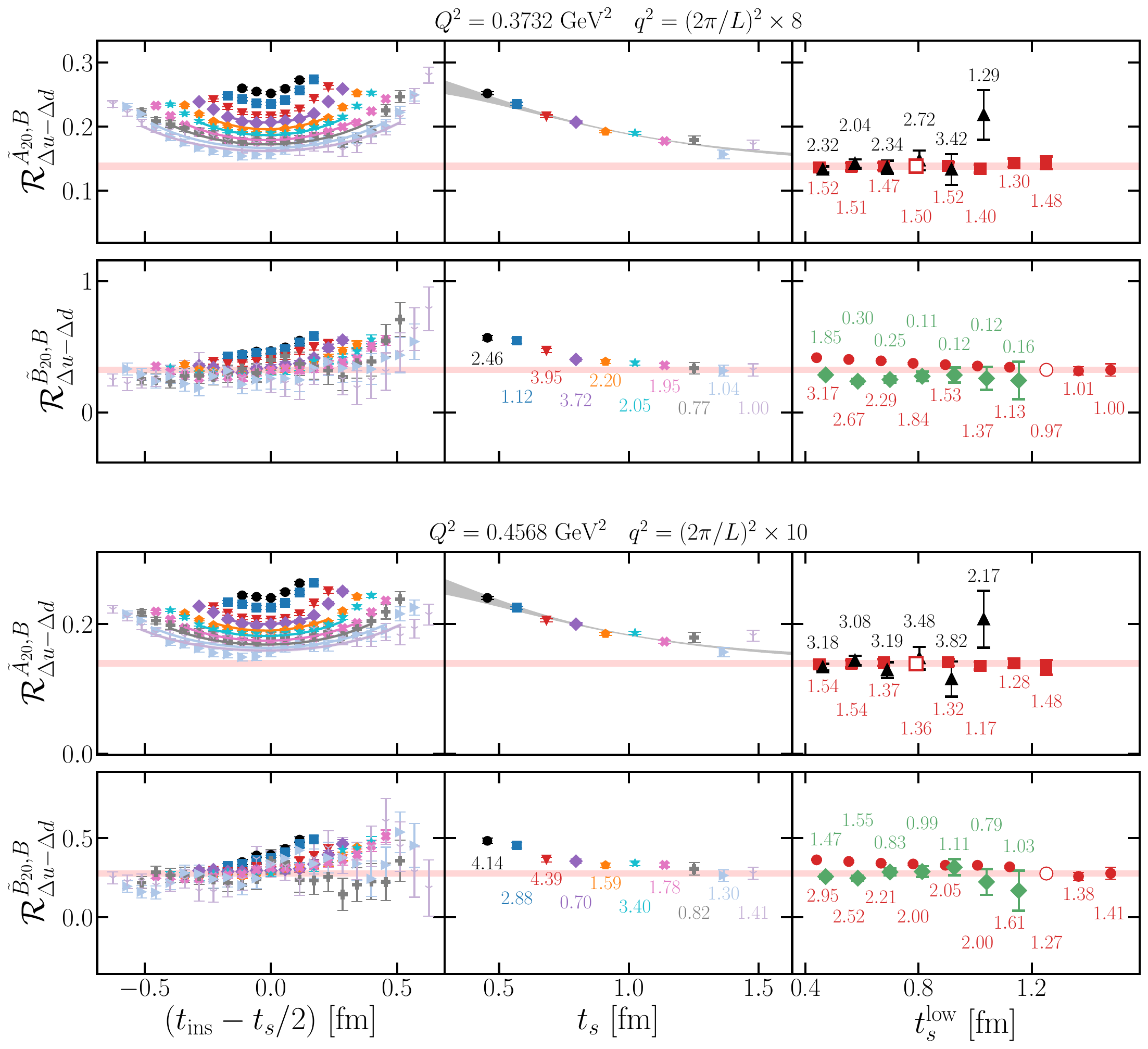}
  \end{minipage}
  \caption{Same as Fig.~\ref{fig:isovector_finite_B}, but for the D96 ensemble.}
  \label{fig:isovector_finite_D}
\end{minipage}
\medskip

\medskip\noindent
\begin{minipage}{\textwidth}
  \makeatletter\def\@captype{figure}\makeatother
  \begin{minipage}{0.49\linewidth}
    \includegraphics[width=\linewidth]{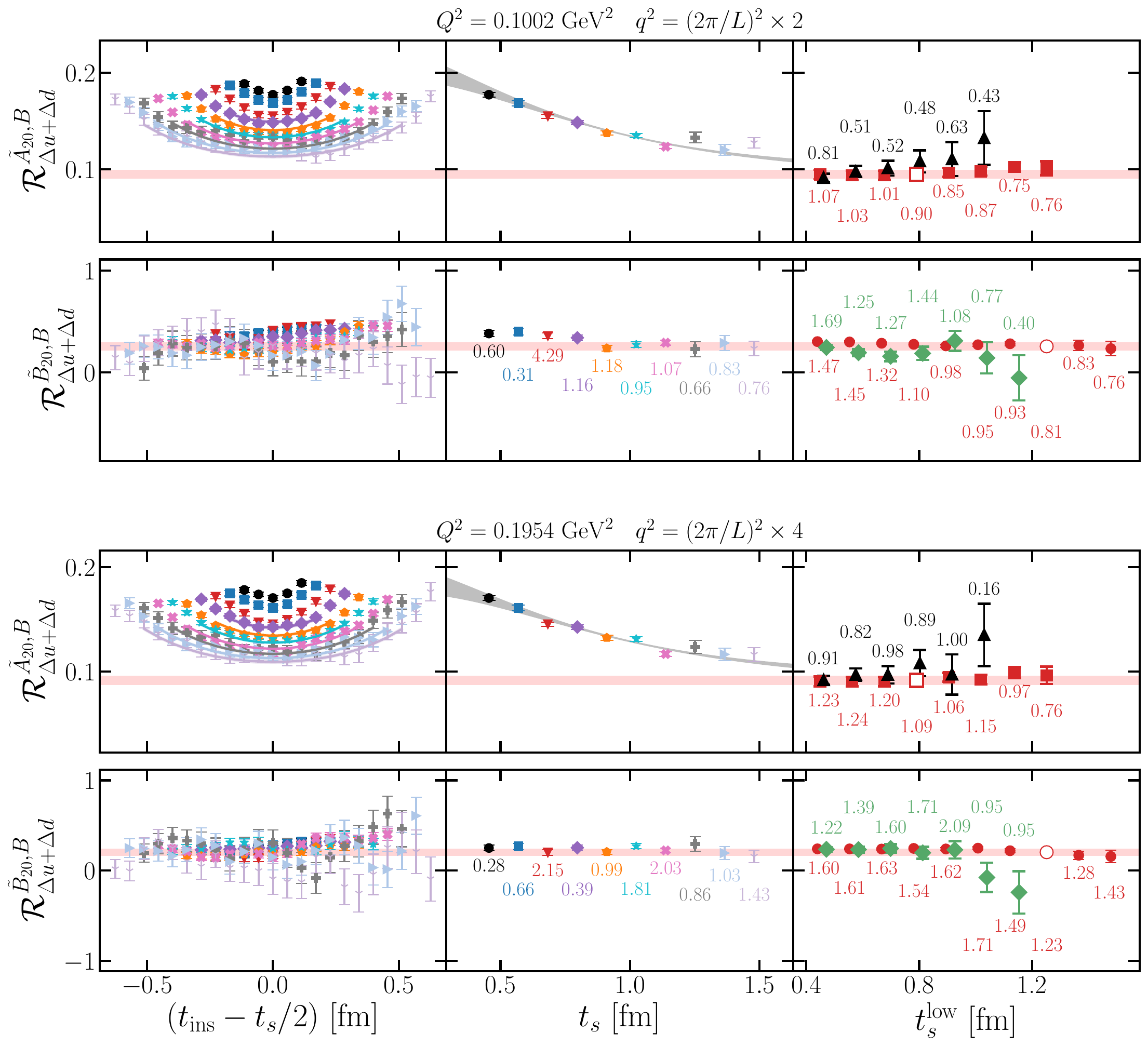}
  \end{minipage}\hfill
  \begin{minipage}{0.49\linewidth}
    \includegraphics[width=\linewidth]{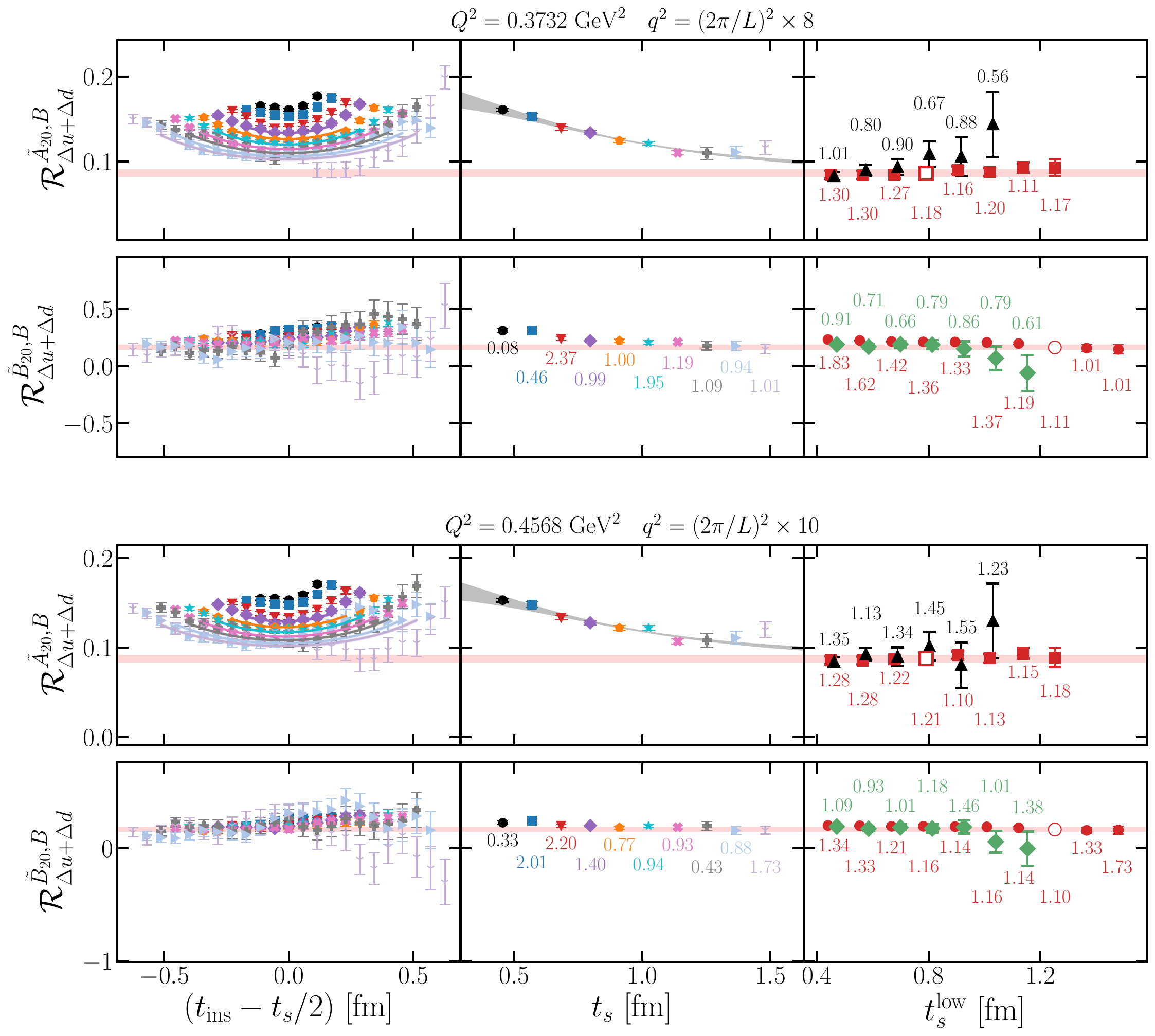}
  \end{minipage}
  \caption{Same as Fig.~\ref{fig:isoscalar_finite_B}, but for the D96 ensemble.}
  \label{fig:isoscalar_finite_D}
\end{minipage}
\medskip

\medskip\noindent
\begin{minipage}{\textwidth}
  \makeatletter\def\@captype{figure}\makeatother
  \begin{minipage}{0.49\linewidth}
    \includegraphics[width=\linewidth]{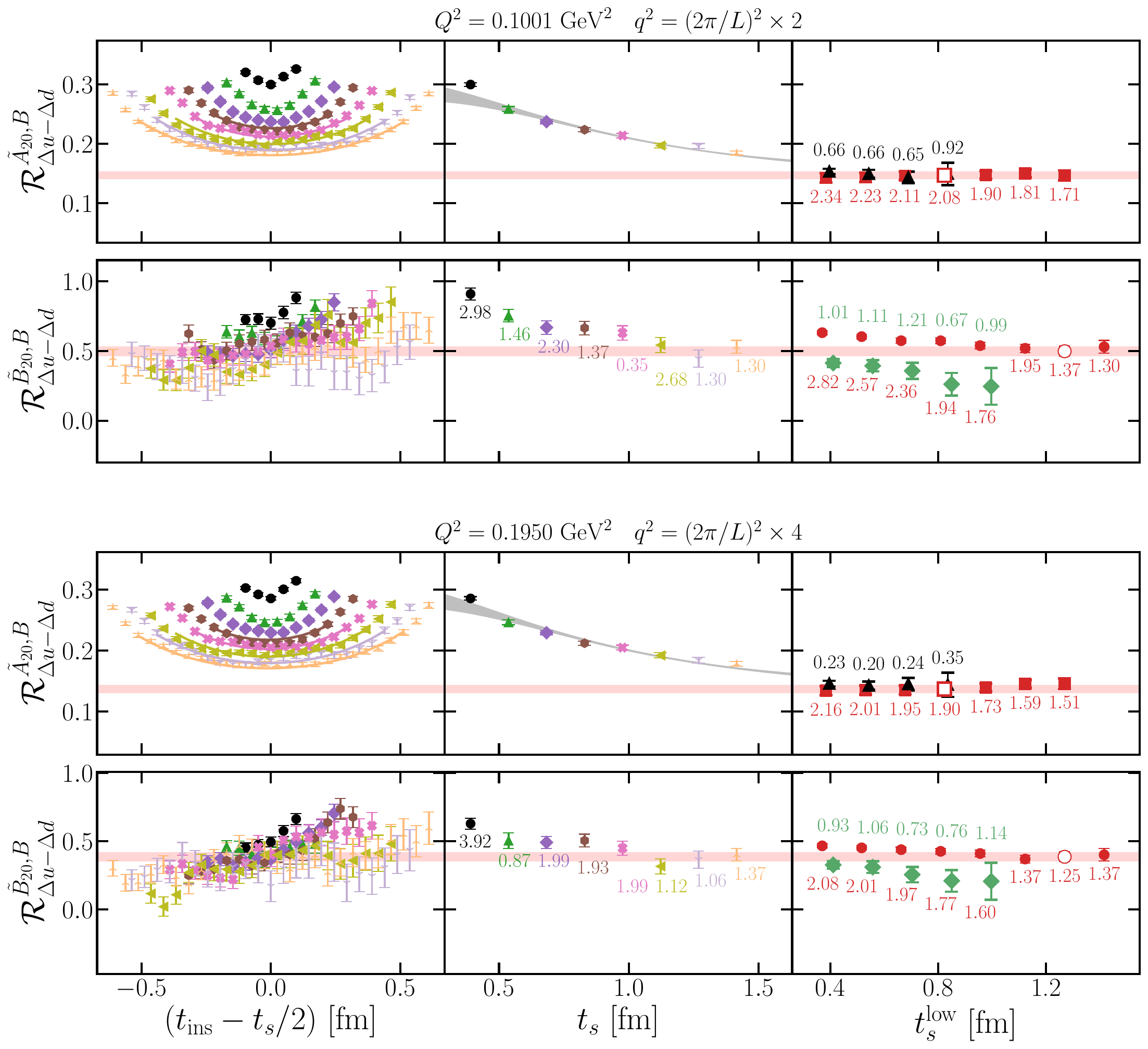}
  \end{minipage}\hfill
  \begin{minipage}{0.49\linewidth}
    \includegraphics[width=\linewidth]{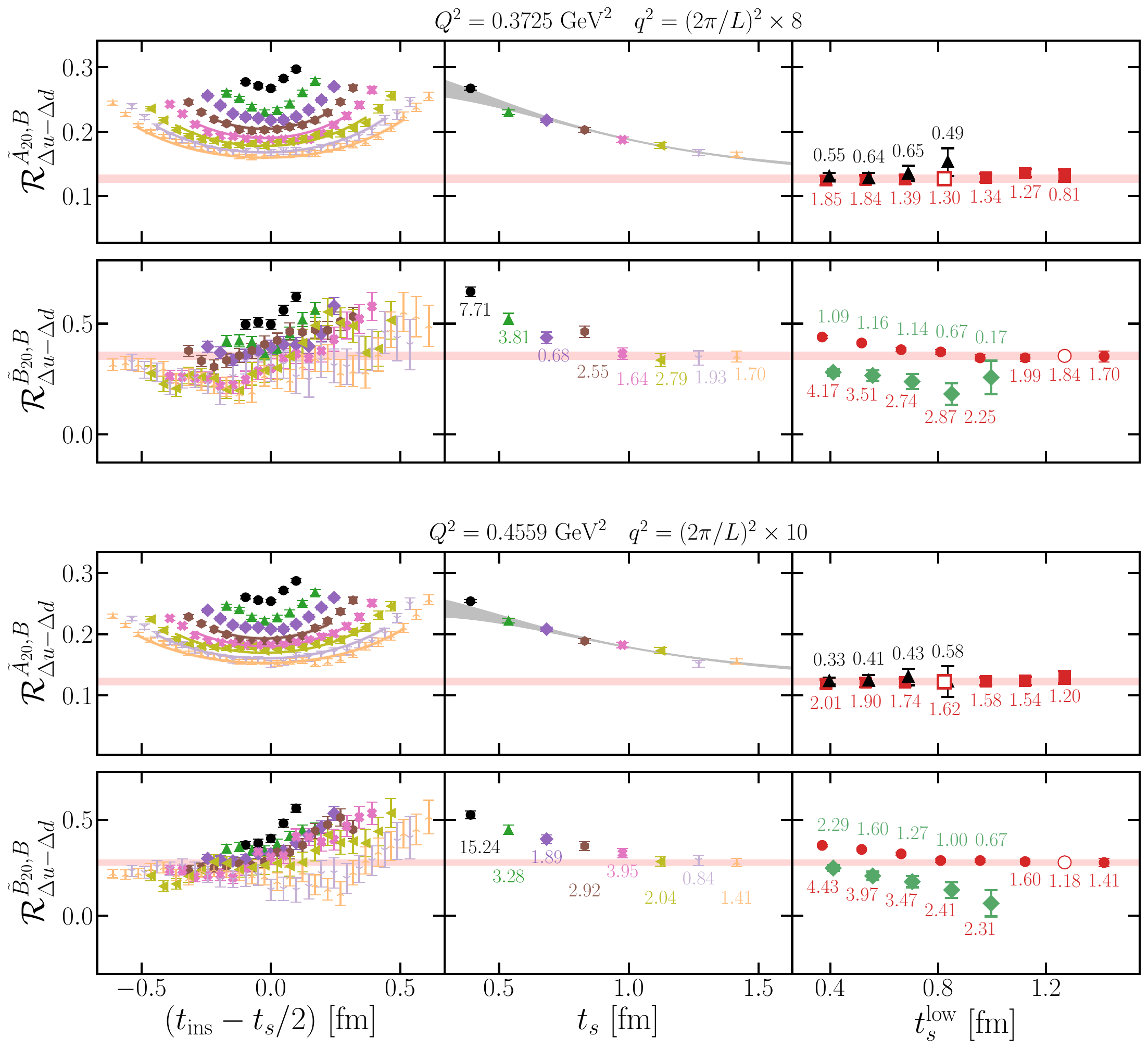}
  \end{minipage}
  \caption{Same as Fig.~\ref{fig:isovector_finite_B}, but for the E112 ensemble.}
  \label{fig:isovector_finite_E}
\end{minipage}
\medskip

\medskip\noindent
\begin{minipage}{\textwidth}
  \makeatletter\def\@captype{figure}\makeatother
  \begin{minipage}{0.49\linewidth}
    \includegraphics[width=\linewidth]{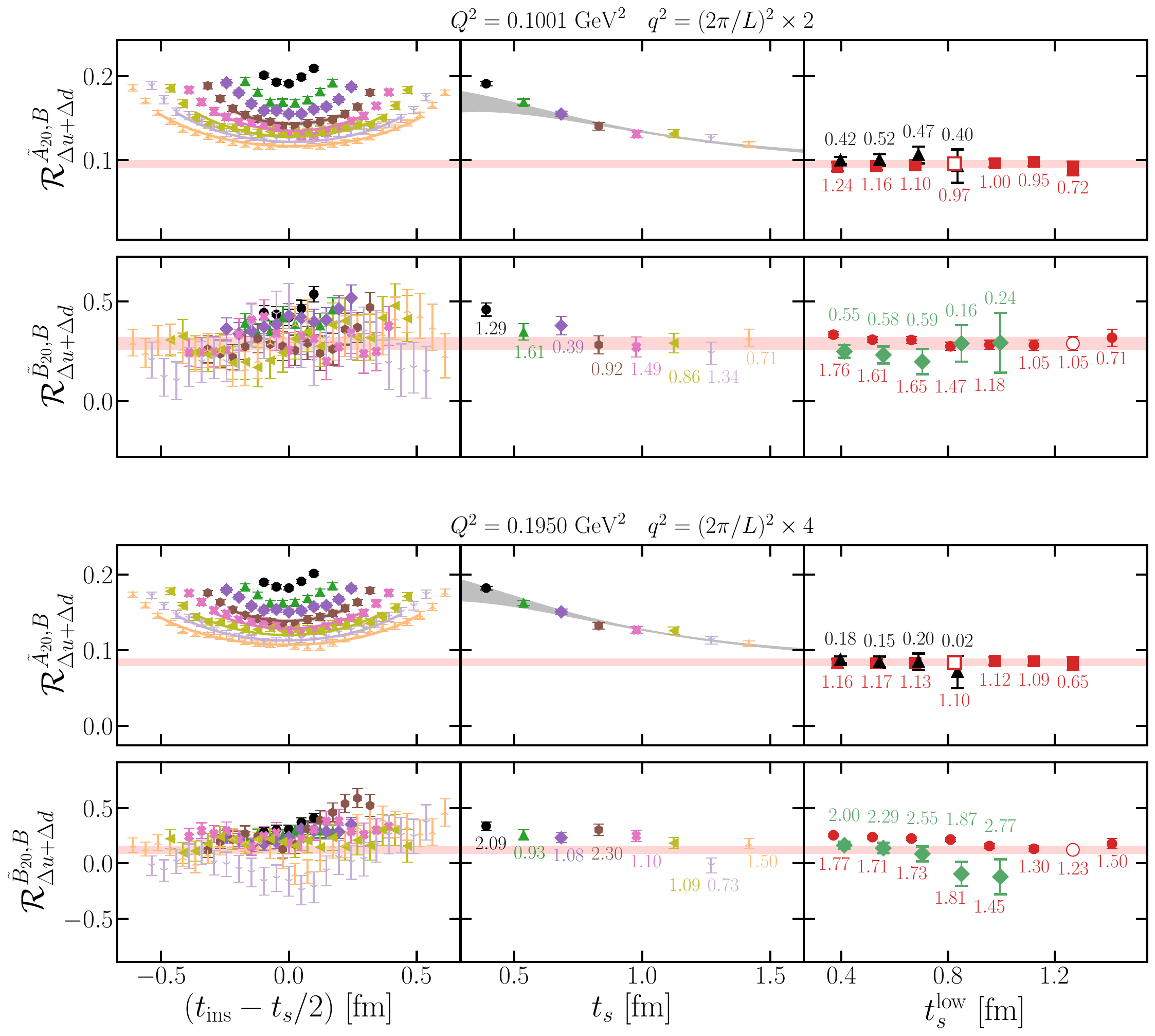}
  \end{minipage}\hfill
  \begin{minipage}{0.49\linewidth}
    \includegraphics[width=\linewidth]{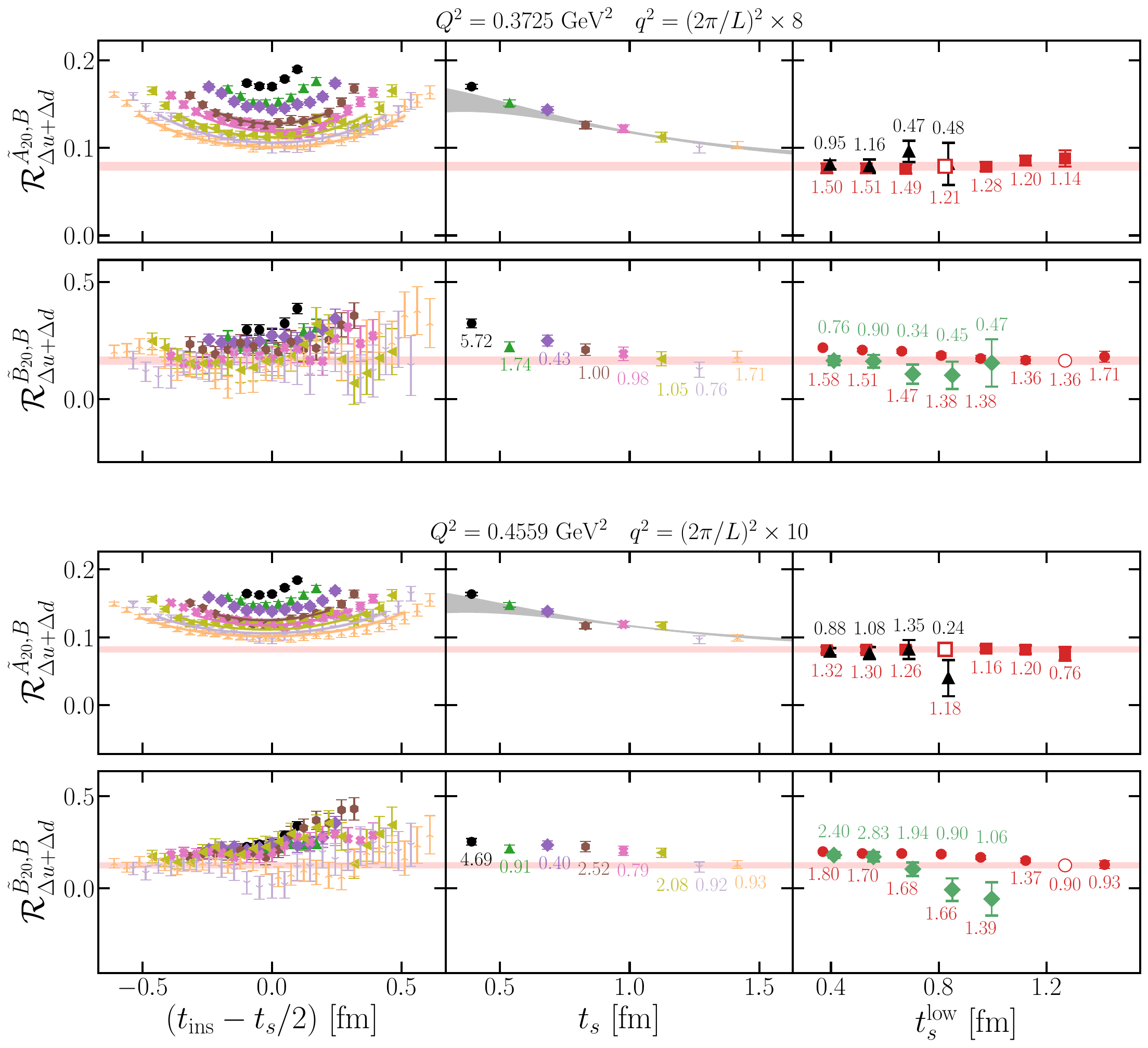}
  \end{minipage}
  \caption{Same as Fig.~\ref{fig:isoscalar_finite_B}, but for the E112 ensemble.}
  \label{fig:isoscalar_finite_E}
\end{minipage}
\medskip

\section{Table of results for GFFs at different \texorpdfstring{$Q^2$}{Q2}} \label{app:C}
In Table.~\ref{tab:gff_continuum}, we provide the results for GFFs $\tilde{A}_{20}(Q^2)$, and $\tilde{B}_{20}(Q^2)$ in the continuum as a function of $Q^2$. We also provide the results for the GFFs for each ensemble in the isovector and isoscalar channels, using the two-state fit method for $\tilde{A}_{20}(Q^2)$ and plateau fit for $\tilde{B}_{20}(Q^2)$. For $\tilde{B}_{20}$ we take the one-step $z-$expansion to report the GFF values at $Q^2=0$. We provide the results for B64 in Table.~\ref{tab:gff_qsq_cB211_072_64}, for C80 in Table.~\ref{tab:gff_qsq_cC211_060_80}, for D96 in Table.~\ref{tab:gff_qsq_cD211_054_96}, and for E112 in Table.~\ref{tab:gff_qsq_cE211_044_112}.

\medskip\noindent
\begin{minipage}{\textwidth}
  \makeatletter\def\@captype{table}\makeatother
  \caption{Values of the helicity GFFs $\tilde{A}_{20}(Q^2)$ and $\tilde{B}_{20}(Q^2)$ in the continuum limit as a function of $Q^2$, for the isovector ($\Delta u-\Delta d$) and the connected isoscalar ($\Delta u+\Delta d$) combinations. We provide values for 21 points uniformly distributed in the range $Q^2\in[0,1]~\mathrm{GeV}^2$. The central values and first errors are obtained from the one-step $z^{3}$-expansion fitted to the 2-state fit and plateau fit data for $\tilde{A}_{20}(Q^2)$, and $\tilde{B}_{20}(Q^2)$, respectively. The first error is statistical and the second error is the systematic error, computed as explained in Sec.~\ref{sec:syst}}
  \label{tab:gff_continuum}
  \begin{ruledtabular}
  \begin{tabular}{ccccc}
   & \multicolumn{2}{c}{Isovector, $\Delta u-\Delta d$} & \multicolumn{2}{c}{Isoscalar, $\Delta u+\Delta d$}\\
  \cline{2-3}\cline{4-5}
  \rule{0pt}{2.6ex}$Q^2$ [GeV$^2$] & $\tilde{A}_{20}(Q^2)$ & $\tilde{B}_{20}(Q^2)$ & $\tilde{A}_{20}(Q^2)$ & $\tilde{B}_{20}(Q^2)$\\
 \hline
  0.00 & 0.1874(80)(60) & 0.560(31)(16) & 0.1187(73)(50) & 0.378(77)(49)\\
  0.05 & 0.1869(52)(31) & 0.518(24)(8) & 0.1194(35)(23) & 0.328(59)(25)\\
  0.10 & 0.1825(50)(27) & 0.481(20)(3) & 0.1164(33)(23) & 0.291(47)(11)\\
  0.15 & 0.1784(48)(22) & 0.448(16)(1) & 0.1138(32)(24) & 0.262(38)(3)\\
  0.20 & 0.1744(47)(18) & 0.419(14)(2) & 0.1117(31)(26) & 0.238(32)(3)\\
  0.25 & 0.1707(46)(14) & 0.393(13)(3) & 0.1098(31)(30) & 0.219(28)(6)\\
  0.30 & 0.1672(45)(10) & 0.369(11)(3) & 0.1081(30)(34) & 0.203(26)(8)\\
  0.35 & 0.1639(44)(8) & 0.348(10)(2) & 0.1066(30)(38) & 0.188(24)(9)\\
  0.40 & 0.1608(44)(9) & 0.3286(98)(14) & 0.1052(30)(43) & 0.176(24)(10)\\
  0.45 & 0.1579(44)(12) & 0.3107(94)(8) & 0.1039(30)(48) & 0.166(24)(11)\\
  0.50 & 0.1551(44)(15) & 0.2943(91)(14) & 0.1026(30)(52) & 0.156(25)(12)\\
  0.55 & 0.1525(44)(20) & 0.2791(89)(26) & 0.1015(31)(57) & 0.147(26)(12)\\
  0.60 & 0.1499(44)(24) & 0.2650(89)(39) & 0.1004(31)(61) & 0.140(27)(13)\\
  0.65 & 0.1476(45)(28) & 0.2518(90)(53) & 0.0993(32)(65) & 0.133(28)(14)\\
  0.70 & 0.1453(46)(32) & 0.2396(92)(67) & 0.0983(32)(68) & 0.127(29)(15)\\
  0.75 & 0.1431(47)(36) & 0.2282(95)(82) & 0.0974(33)(72) & 0.121(30)(15)\\
  0.80 & 0.1410(47)(40) & 0.2174(99)(96) & 0.0965(34)(75) & 0.116(32)(16)\\
  0.85 & 0.1390(48)(44) & 0.207(10)(11) & 0.0956(34)(78) & 0.111(33)(17)\\
  0.90 & 0.1371(49)(47) & 0.198(11)(12) & 0.0947(35)(81) & 0.106(34)(18)\\
  0.95 & 0.1353(50)(50) & 0.189(11)(14) & 0.0939(35)(84) & 0.102(35)(18)\\
  1.00 & 0.1335(51)(54) & 0.181(12)(15) & 0.0931(36)(86) & 0.098(36)(19)\\
  \end{tabular}
  \end{ruledtabular}
\end{minipage}
\medskip
\medskip\noindent
\begin{minipage}{\textwidth}
\makeatletter\def\@captype{table}\makeatother
\begin{minipage}[t]{0.485\textwidth}
  \caption{Helicity GFFs $\tilde{A}_{20}(Q^2)$ and $\tilde{B}_{20}(Q^2)$ for ensemble B64, isovector (top)
and isoscalar (bottom), $\tilde{A}_{20}(Q^2)$ from the two-state fit and $\tilde{B}_{20}(Q^2)$ from the
plateau fit. The isoscalar results are renormalised and include the connected contribution
only. At $Q^2=0$, $\tilde{A}_{20}$ is the forward matrix element and $\tilde{B}_{20}$, which has
no forward value, is the one-step $z$-expansion fit evaluated at the lattice spacing of the
ensemble, as in Table~VIII. Errors are statistical}
  \label{tab:gff_qsq_cB211_072_64}
  \begin{ruledtabular}
  \begin{tabular}{ccc}
  $Q^2$ [GeV$^2$] & $\tilde{A}_{20}(Q^2)$ & $\tilde{B}_{20}(Q^2)$\\
  \hline
  \multicolumn{3}{c}{\rule{0pt}{2.6ex}\textit{Isovector}, $\Delta u-\Delta d$}\\
  \hline
  0.000 & 0.1922(89) & 0.564(27)\\
  0.058 & 0.1871(80) & 0.53(11)\\
  0.115 & 0.1777(80) & 0.478(46)\\
  0.169 & 0.1688(84) & 0.483(43)\\
  0.223 & 0.1690(86) & 0.301(48)\\
  0.274 & 0.1621(81) & 0.327(24)\\
  0.325 & 0.1560(85) & 0.372(23)\\
  0.423 & 0.1452(94) & 0.330(25)\\
  0.470 & 0.1482(88) & 0.307(18)\\
  0.516 & 0.1408(91) & 0.276(21)\\
  0.562 & 0.1395(90) & 0.269(18)\\
  0.606 & 0.148(12) & 0.303(29)\\
  0.650 & 0.128(11) & 0.228(19)\\
  0.693 & 0.132(11) & 0.237(17)\\
  0.776 & 0.108(16) & 0.181(33)\\
  0.817 & 0.112(12) & 0.202(17)\\
  0.857 & 0.101(13) & 0.185(18)\\
  0.897 & 0.117(15) & 0.176(21)\\
  0.936 & 0.077(14) & 0.162(21)\\
  0.975 & 0.066(15) & 0.139(17)\\
  \hline
  \multicolumn{3}{c}{\rule{0pt}{2.6ex}\textit{Isoscalar}, $\Delta u+\Delta d$}\\
  \hline
  0.000 & 0.1223(71) & 0.313(52)\\
  0.058 & 0.1163(64) & 0.20(10)\\
  0.115 & 0.1136(61) & 0.233(46)\\
  0.169 & 0.1072(66) & 0.291(46)\\
  0.223 & 0.1069(68) & 0.245(47)\\
  0.274 & 0.1041(62) & 0.207(25)\\
  0.325 & 0.1017(63) & 0.230(24)\\
  0.423 & 0.0975(72) & 0.181(27)\\
  0.470 & 0.0951(69) & 0.201(20)\\
  0.516 & 0.1010(74) & 0.186(22)\\
  0.562 & 0.0960(73) & 0.179(20)\\
  0.606 & 0.087(11) & 0.171(30)\\
  0.650 & 0.0859(92) & 0.156(22)\\
  0.693 & 0.0890(87) & 0.153(18)\\
  0.776 & 0.068(16) & 0.152(32)\\
  0.817 & 0.0877(98) & 0.131(17)\\
  0.857 & 0.071(11) & 0.126(19)\\
  0.897 & 0.088(14) & 0.142(22)\\
  0.936 & 0.064(13) & 0.126(21)\\
  0.975 & 0.064(12) & 0.114(18)\\
  \end{tabular}
  \end{ruledtabular}
\end{minipage}\hfill
\begin{minipage}[t]{0.485\textwidth}
  \caption{Same as Table.~\ref{tab:gff_qsq_cB211_072_64} but for C80 ensemble}
  \label{tab:gff_qsq_cC211_060_80}
  \begin{ruledtabular}
  \begin{tabular}{ccc}
  $Q^2$ [GeV$^2$] & $\tilde{A}_{20}(Q^2)$ & $\tilde{B}_{20}(Q^2)$\\
  \hline
  \multicolumn{3}{c}{\rule{0pt}{2.6ex}\textit{Isovector}, $\Delta u-\Delta d$}\\
  \hline
  0.000 & 0.1844(92) & 0.563(25)\\
  0.051 & 0.1798(86) & 0.524(60)\\
  0.101 & 0.1738(84) & 0.507(29)\\
  0.150 & 0.1721(80) & 0.480(29)\\
  0.197 & 0.1694(79) & 0.426(29)\\
  0.243 & 0.1653(74) & 0.398(15)\\
  0.288 & 0.1641(70) & 0.402(15)\\
  0.376 & 0.1568(71) & 0.350(15)\\
  0.418 & 0.1569(65) & 0.349(12)\\
  0.460 & 0.1563(63) & 0.285(13)\\
  0.501 & 0.1554(63) & 0.300(12)\\
  0.541 & 0.1555(71) & 0.339(18)\\
  0.581 & 0.1493(64) & 0.286(11)\\
  0.620 & 0.1511(60) & 0.289(10)\\
  0.696 & 0.132(10) & 0.198(20)\\
  0.733 & 0.1418(69) & 0.245(11)\\
  0.769 & 0.1323(78) & 0.229(11)\\
  0.805 & 0.1408(79) & 0.247(13)\\
  0.841 & 0.1181(94) & 0.213(13)\\
  0.876 & 0.1183(87) & 0.200(11)\\
  0.910 & 0.114(10) & 0.215(16)\\
  0.978 & 0.104(11) & 0.178(14)\\
  \hline
  \multicolumn{3}{c}{\rule{0pt}{2.6ex}\textit{Isoscalar}, $\Delta u+\Delta d$}\\
  \hline
  0.000 & 0.1127(70) & 0.331(36)\\
  0.051 & 0.1099(63) & 0.338(68)\\
  0.101 & 0.1084(59) & 0.284(31)\\
  0.150 & 0.1073(57) & 0.256(31)\\
  0.197 & 0.1067(57) & 0.205(33)\\
  0.243 & 0.1048(52) & 0.235(17)\\
  0.288 & 0.1056(50) & 0.238(15)\\
  0.376 & 0.0981(53) & 0.239(16)\\
  0.418 & 0.1010(49) & 0.206(12)\\
  0.460 & 0.1002(51) & 0.184(15)\\
  0.501 & 0.1015(51) & 0.208(13)\\
  0.541 & 0.0969(61) & 0.200(17)\\
  0.581 & 0.1019(49) & 0.198(13)\\
  0.620 & 0.0962(53) & 0.195(11)\\
  0.696 & 0.0871(89) & 0.129(21)\\
  0.733 & 0.0880(65) & 0.155(11)\\
  0.769 & 0.0914(64) & 0.164(12)\\
  0.805 & 0.0880(73) & 0.174(14)\\
  0.841 & 0.0860(70) & 0.158(13)\\
  0.876 & 0.0858(67) & 0.158(12)\\
  0.910 & 0.0705(96) & 0.143(16)\\
  0.978 & 0.0713(92) & 0.132(14)\\
  \end{tabular}
  \end{ruledtabular}
\end{minipage}
\end{minipage}
\medskip
\twocolumngrid

\onecolumngrid
\medskip\noindent
\begin{minipage}{\textwidth}
\makeatletter\def\@captype{table}\makeatother
\begin{minipage}[t]{0.485\textwidth}
  \caption{Same as Table.~\ref{tab:gff_qsq_cB211_072_64} but for D96 ensemble}
  \label{tab:gff_qsq_cD211_054_96}
  \begin{ruledtabular}
  \begin{tabular}{ccc}
  $Q^2$ [GeV$^2$] & $\tilde{A}_{20}(Q^2)$ & $\tilde{B}_{20}(Q^2)$\\
  \hline
  \multicolumn{3}{c}{\rule{0pt}{2.6ex}\textit{Isovector}, $\Delta u-\Delta d$}\\
  \hline
  0.000 & 0.1913(82) & 0.562(25)\\
  0.051 & 0.1870(74) & 0.591(97)\\
  0.100 & 0.1813(74) & 0.452(44)\\
  0.148 & 0.1758(73) & 0.406(45)\\
  0.195 & 0.1763(70) & 0.456(42)\\
  0.241 & 0.1720(69) & 0.343(24)\\
  0.286 & 0.1679(68) & 0.374(23)\\
  0.373 & 0.1634(67) & 0.324(25)\\
  0.415 & 0.1640(63) & 0.335(19)\\
  0.457 & 0.1643(62) & 0.276(20)\\
  0.498 & 0.1599(62) & 0.284(18)\\
  0.537 & 0.1498(74) & 0.288(29)\\
  0.577 & 0.1565(62) & 0.249(19)\\
  0.615 & 0.1524(62) & 0.265(18)\\
  0.691 & 0.1460(83) & 0.240(35)\\
  0.728 & 0.1449(65) & 0.221(19)\\
  0.764 & 0.1471(64) & 0.203(18)\\
  0.800 & 0.1405(70) & 0.203(20)\\
  0.835 & 0.1435(66) & 0.154(21)\\
  0.870 & 0.1360(65) & 0.168(19)\\
  0.905 & 0.1191(85) & 0.139(26)\\
  0.972 & 0.1187(83) & 0.141(24)\\
  \hline
  \multicolumn{3}{c}{\rule{0pt}{2.6ex}\textit{Isoscalar}, $\Delta u+\Delta d$}\\
  \hline
  0.000 & 0.1188(60) & 0.345(38)\\
  0.051 & 0.1173(54) & 0.35(11)\\
  0.100 & 0.1122(53) & 0.301(48)\\
  0.148 & 0.1107(52) & 0.327(49)\\
  0.195 & 0.1081(54) & 0.241(47)\\
  0.241 & 0.1067(51) & 0.223(26)\\
  0.286 & 0.1061(50) & 0.221(26)\\
  0.373 & 0.1021(53) & 0.194(27)\\
  0.415 & 0.1040(48) & 0.215(21)\\
  0.457 & 0.1035(50) & 0.198(23)\\
  0.498 & 0.1012(49) & 0.198(21)\\
  0.537 & 0.1040(55) & 0.228(31)\\
  0.577 & 0.1021(50) & 0.157(22)\\
  0.615 & 0.1017(48) & 0.174(20)\\
  0.691 & 0.0959(72) & 0.089(41)\\
  0.728 & 0.1025(50) & 0.159(20)\\
  0.764 & 0.0966(52) & 0.126(20)\\
  0.800 & 0.0914(59) & 0.124(21)\\
  0.835 & 0.0977(56) & 0.094(23)\\
  0.870 & 0.0897(54) & 0.087(19)\\
  0.905 & 0.0846(76) & 0.109(27)\\
  0.972 & 0.0835(69) & 0.072(24)\\
  \end{tabular}
  \end{ruledtabular}
\end{minipage}\hfill
\begin{minipage}[t]{0.485\textwidth}
  \caption{Same as Table.~\ref{tab:gff_qsq_cB211_072_64} but for E112 ensemble}
  \label{tab:gff_qsq_cE211_044_112}
  \begin{ruledtabular}
  \begin{tabular}{ccc}
  $Q^2$ [GeV$^2$] & $\tilde{A}_{20}(Q^2)$ & $\tilde{B}_{20}(Q^2)$\\
  \hline
  \multicolumn{3}{c}{\rule{0pt}{2.6ex}\textit{Isovector}, $\Delta u-\Delta d$}\\
 \hline
  0.000 & 0.1854(91) & 0.562(26)\\
  0.051 & 0.1819(83) & 0.511(72)\\
  0.100 & 0.1783(82) & 0.499(37)\\
  0.148 & 0.1709(84) & 0.470(36)\\
  0.195 & 0.1654(82) & 0.386(36)\\
  0.241 & 0.1611(81) & 0.376(19)\\
  0.286 & 0.1599(78) & 0.362(18)\\
  0.372 & 0.1537(80) & 0.355(19)\\
  0.415 & 0.1500(78) & 0.335(15)\\
  0.456 & 0.1480(78) & 0.277(17)\\
  0.496 & 0.1450(77) & 0.278(14)\\
  0.536 & 0.1455(85) & 0.321(21)\\
  0.575 & 0.1383(84) & 0.269(15)\\
  0.614 & 0.1424(78) & 0.268(14)\\
  0.689 & 0.1359(96) & 0.221(25)\\
  0.726 & 0.1368(79) & 0.236(13)\\
  0.762 & 0.1259(93) & 0.212(14)\\
  0.798 & 0.1295(97) & 0.217(16)\\
  0.833 & 0.1282(95) & 0.190(15)\\
  0.868 & 0.110(10) & 0.177(14)\\
  0.902 & 0.100(13) & 0.189(20)\\
  0.970 & 0.080(13) & 0.155(18)\\
  1.003 & 0.089(11) & 0.154(16)\\
  \hline
  \multicolumn{3}{c}{\rule{0pt}{2.6ex}\textit{Isoscalar}, $\Delta u+\Delta d$}\\
  \hline
  0.000 & 0.1188(68) & 0.354(45)\\
  0.051 & 0.1193(58) & 0.164(88)\\
  0.100 & 0.1152(58) & 0.350(41)\\
  0.148 & 0.1138(56) & 0.274(41)\\
  0.195 & 0.1015(62) & 0.147(43)\\
  0.241 & 0.1017(59) & 0.211(22)\\
  0.286 & 0.1023(56) & 0.194(20)\\
  0.372 & 0.0955(62) & 0.198(22)\\
  0.415 & 0.0951(59) & 0.188(17)\\
  0.456 & 0.0998(57) & 0.151(20)\\
  0.496 & 0.0971(58) & 0.153(17)\\
  0.536 & 0.0940(68) & 0.191(26)\\
  0.575 & 0.0915(64) & 0.142(16)\\
  0.614 & 0.0978(59) & 0.161(15)\\
  0.689 & 0.0968(87) & 0.121(30)\\
  0.726 & 0.1004(61) & 0.150(15)\\
  0.762 & 0.0873(69) & 0.114(15)\\
  0.798 & 0.0890(81) & 0.129(17)\\
  0.833 & 0.0882(78) & 0.095(16)\\
  0.868 & 0.0814(75) & 0.102(14)\\
  0.902 & 0.064(11) & 0.096(21)\\
  0.970 & 0.065(11) & 0.091(18)\\
  1.003 & 0.0660(96) & 0.092(16)\\
  \end{tabular}
  \end{ruledtabular}
\end{minipage}
\end{minipage}
\medskip

\onecolumngrid
\section{Per Ensemble Fit}\label{app:D}

In this appendix we show the fits to the $Q^2$ dependence of the helicity GFFs on
each ensemble. Fig.~\ref{fig:perens_fits} shows $\tilde{A}_{20}(Q^2)$ and
$\tilde{B}_{20}(Q^2)$ in the isovector and isoscalar channels, with the dipole and
the $z$-expansion ($k_{\max}=3$) fits using one and two-step approaches.

\begin{center}
\begin{minipage}{\textwidth}
  \makeatletter\def\@captype{figure}\makeatother
  \centering
  \begin{minipage}[t]{0.495\textwidth}
    \centering
    \textbf{Dipole}\\[2pt]
    \includegraphics[width=\linewidth]{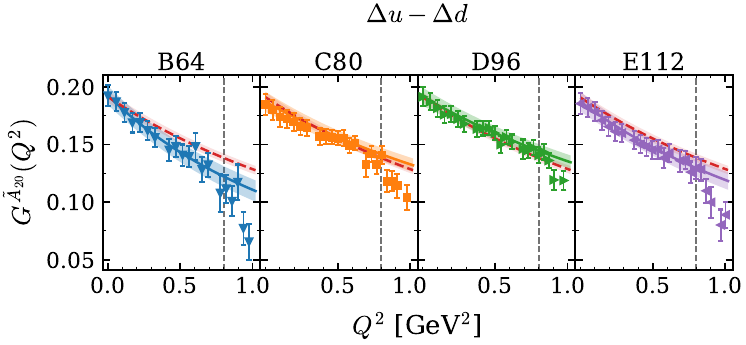}\\[4pt]
    \includegraphics[width=\linewidth]{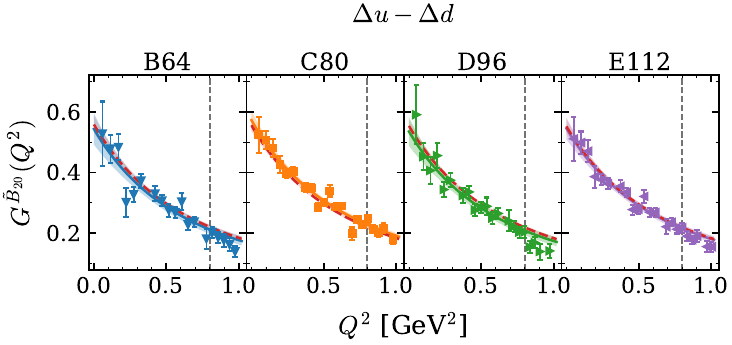}\\[4pt]
    \includegraphics[width=\linewidth]{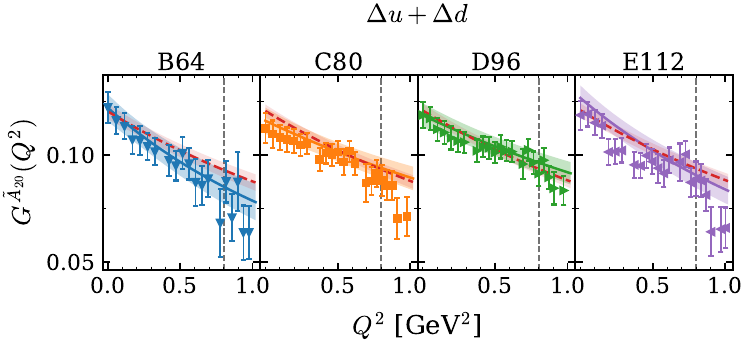}\\[4pt]
    \includegraphics[width=\linewidth]{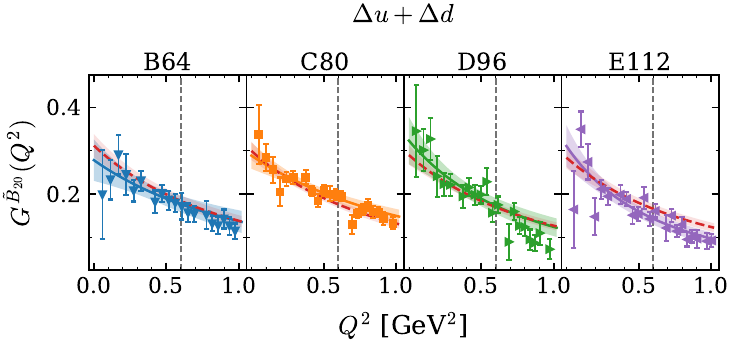}
  \end{minipage}\hfill
  \begin{minipage}[t]{0.495\textwidth}
    \centering
    \textbf{$z$-expansion}\\[2pt]
    \includegraphics[width=\linewidth]{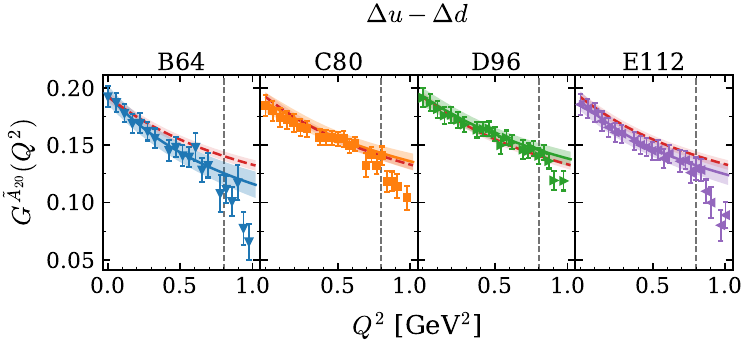}\\[4pt]
    \includegraphics[width=\linewidth]{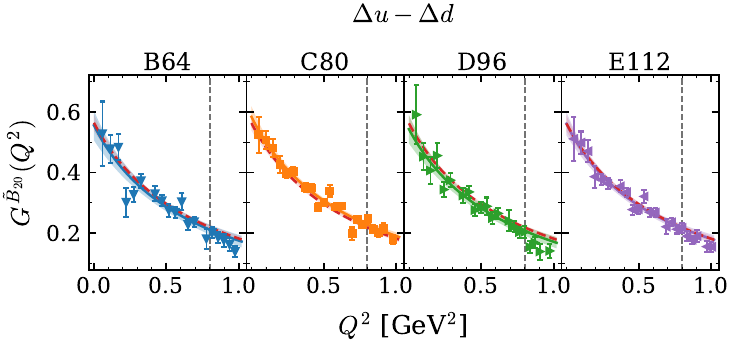}\\[4pt]
    \includegraphics[width=\linewidth]{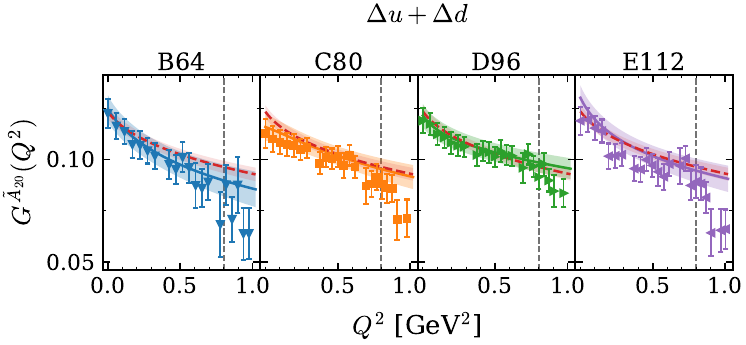}\\[4pt]
    \includegraphics[width=\linewidth]{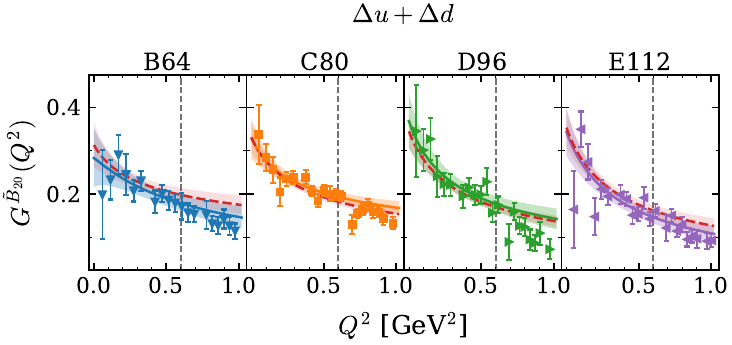}
  \end{minipage}
  \caption{Fits to the $Q^2$ dependence of the helicity GFFs on each ensemble,
  with the dipole (left) and the $z$-expansion with $k_{\max}=3$ (right). From top
  to bottom: isovector $\tilde{A}_{20}(Q^2)$, isovector $\tilde{B}_{20}(Q^2)$, isoscalar
  $\tilde{A}_{20}(Q^2)$ and isoscalar $\tilde{B}_{20}(Q^2)$; the isoscalar form factors
  include only the connected contribution. Coloured bands: fit to the ensemble
  alone; red dashed bands: one-step fit
  evaluated at the lattice spacing of the ensemble. The fits include the data up
  to the dashed vertical line, $Q^2_{\max}=0.8$~GeV$^2$, or $0.6$~GeV$^2$ for the
  isoscalar $\tilde{B}_{20}$.}
  \label{fig:perens_fits}
\end{minipage}
\end{center}
\twocolumngrid
\end{document}